\documentclass[a4paper,11pt]{article}
\pdfoutput=1

\usepackage[compat=1.1.0]{tikz-feynman}
\usepackage[dvipsnames]{xcolor}

\newlength{\fsep}

\usepackage{multirow}
\usepackage{soul}

\usepackage{jheppub} 

\usepackage{subcaption}

\allowdisplaybreaks

\usepackage[T1]{fontenc} 
\usepackage{slashed}
\usepackage{cleveref}

\title{\boldmath 
ALP-meson phenomenology: mixing, decays and scattering amplitudes
}

\newcommand{\ct}{\cos\theta_{\eta\eta^\prime}}
\newcommand{\stt}{\sin\theta_{\eta\eta^\prime}}
\newcommand{\pieta}{\theta_{\pi\eta}}
\newcommand{\pietap}{\theta_{\pi\eta^\prime}}

\author[a,b,1]{Noé Duarte-González,\note{Corresponding author.}}
\author[a,b]{Rafel Escribano,}
\author[c]{Pablo Sánchez-Puertas}

\affiliation[a]{Grup de F\'{i}sica Te\`{o}rica, 
Departament de F\'{i}sica, Universitat Aut\`{o}noma de Barcelona,
\\08193 Bellaterra (Barcelona), Spain}
\affiliation[b]{Institut de F\'{i}sica d'Altes Energies (IFAE) and 
The Barcelona Institute of Science and Technology (BIST),
Campus UAB, 08193 Bellaterra (Barcelona), Spain}
\affiliation[c]{Departamento de Física Atómica, Molecular y Nuclear, 
Universidad de Granada,
\\Av.~de la Fuentenueva s/n, Granada, E-18071, Spain}

\emailAdd{nduarte@ifae.es}
\emailAdd{rescriba@ifae.es}
\emailAdd{pablosanchez@ugr.es}

\abstract{
Axion-like particles (ALPs) with masses below the GeV scale interact with the lightest pseudoscalar mesons, so their couplings can be probed in $\eta$ and $\eta'$ decays and through meson scattering in the early Universe. We study these interactions at leading order in large-$N_c$ chiral perturbation theory, for an ALP with arbitrary mass and arbitrary couplings to the light degrees of freedom of the Standard Model, including linear isospin-breaking effects, which are relevant in some scenarios. We first obtain the kinetic and mass mixing of the ALP with the $\pi^0$, $\eta$ and $\eta'$ mesons. As a byproduct, we also provide the ALP mass at $\mathcal{O}(F^2/f_a^2)$. Our main result is a complete parametrization of all four-body amplitudes involving pseudoscalar mesons and one to four ALPs, with explicit expressions of the corresponding coefficients at arbitrary masses, as well as in the $SU(3)$ and $SU(2)$ limits. As an example of use, we provide leading order results for ALP decays into two photons, two leptons and three pions, as well as ALP-mediated decays $\eta^{(\prime)}\to\pi\pi\gamma\gamma$, $\eta^{(\prime)}\to\pi\pi\ell^+\ell^-$ and $\eta'\to5\pi$. We also give compact expressions for ALP production in pion and kaon scattering when the $\eta'$ decouples. This framework applies for general ALP masses and couplings and consistently incorporates isospin breaking to both mixing and amplitudes.
}

\begin{document} 
\maketitle
\flushbottom

\section  {Introduction}
\label{sec:intro}

The strong CP problem is one of the most puzzling aspects of the Standard Model (SM). Its most elegant and extended solution, the Peccei-Quinn mechanism~\cite{Peccei:1977hh,Peccei:1977ur}, predicts a light pseudoscalar, the QCD axion~\cite{Weinberg:1977ma,Wilczek:1977pj}, a pseudo-Nambu-Goldstone boson whose couplings and mass is determined by its decay constant, $f_a$. More general light pseudoscalars appear in many extensions of the SM, such as string compactifications. 
In contrast to the QCD axion, in these scenarios the axion mass and couplings are not related by symmetry and can therefore vary independently. Such particles are commonly referred to as axion-like particles (ALPs)~\cite{Gori:2026dfk}.

This has motivated intense theoretical activity in recent years. The strong CP problem opens a window into many formal aspects of gauge theories, and decades after its discovery it is still being analyzed from an effective field theory point of view~\cite{Sannino:2026wgx}. The simple original picture of the QCD axion as a very light pseudoscalar, typically in the $\mu$eV--meV range, is also being revisited: GeV-scale axions have been proposed by breaking the Peccei-Quinn symmetry below $\Lambda_{\rm{QCD}}$~\cite{Murayama:2026ioh}, although this scenario is challenged by the isospin breaking it induces in the pion masses and in pion scattering~\cite{DiLuzio:2026poh}. Recent studies have even considered ALPs with masses above their decay constant, motivated by the fact that this is also the case for the light pseudoscalar mesons~\cite{Zamoro:2026ily}. Precision cosmology has also renewed the interest in these pseudoscalars, since early-Universe observations probe a wide range of ALP masses and lifetimes~\cite{DEramo:2026mfk}, see also ref.~\cite{Barbieri:2026ewj}.

At energies below below the GeV scale, ALPs interact with the lightest pseudoscalar mesons, in processes which are naturally described within chiral perturbation theory ($\chi$PT) \cite{Georgi:1986df,Gasser:1984gg}, or its large-$N_c$ version~\cite{Kaiser:2000gs} if the $\eta'$ meson is to be consistently included. The resulting interactions between ALPs and the lightest pseudoscalar mesons are relevant in two main contexts: searches at meson factories via certain decays, and the cosmology of the early Universe.

In this article, our interest lies in two main aspects. On the one hand, there is growing interest in probing ALPs directly in meson decays, specially using the $\eta$ and $\eta'$~\cite{Gan:2020aco}, since many of their strong and electromagnetic decays are forbidden at leading order, and a new Physics contribution can compete with the SM rates. The leading CP conserving decay involving ALPs is $\eta^{(\prime)}\to\pi\pi a$, which is the analogue of $\eta^{(\prime)}\to3\pi$, although it does not require isospin breaking, and it gives access to ALP masses up to $M_{\eta^{(\prime)}}-2M_\pi$. The subsequent decays $a\to\gamma\gamma$, $\ell^+\ell^-$ and, for $m_a>3M_\pi$, $a\to3\pi$ lead to the $\pi\pi\gamma\gamma$, $\pi\pi\ell^+\ell^-$ and five-pion final states that tables~1 and~2 of ref.~\cite{Gan:2020aco} list as probes of ALPs. Several of these channels have only been bounded, while others, such as $\eta'\to\pi\pi\gamma\gamma$ and $\eta^{(\prime)}\to\pi^0\pi^0\ell^+\ell^-$, have not been studied at all. Regarding current and future experiments, BESIII has measured $\eta^{(\prime)}\to\pi^+\pi^-\ell^+\ell^-$ and searched for $\eta^{(\prime)}\to\pi^+\pi^-a$ with $a\to e^+e^-$~\cite{BESIII:2024awu,BESIII:2025cky}. A similar search in $\eta$ decays is under way at HADES~\cite{Zielinski:2026lqa}, and the Jefferson Lab Eta Factory is expected to collect about $10^9$ tagged $\eta$ and $\eta'$ mesons with strongly suppressed backgrounds in neutral final states~\cite{Somov:2024jiy}. Apart from that, REDTOP~\cite{REDTOP:2022slw}, a proposed $\eta/\eta'$ factory, aims at samples of $\mathcal{O}(10^{14})$ $\eta$ and $\mathcal{O}(10^{12})$ $\eta'$ mesons, about five orders of magnitude more $\eta$ mesons than collected so far. This great amount of experimental searches motivates our analysis of $\eta^{(\prime)}\to\pi\pi X$, with $X=\gamma\gamma$, $\ell^+\ell^-$ and $3\pi$, for arbitrary ALP masses and couplings.

On the other hand, scattering with mesons produces and thermalises ALPs in the early Universe. The reaction $\pi\pi\leftrightarrow\pi a$ plays a central role in the hot-dark-matter bound on the QCD axion mass~\cite{Notari:2022ffe}; reactions with kaons, of the type $K\pi\leftrightarrow Ka$, can also be important~\cite{Badziak:2024}. A detailed analysis of these reactions, including all the effects that contribute to them, is therefore required: while the latter are Boltzmann-suppressed, they may compete in scenarios where the former process is, for instance, isospin-breaking supressed.

In summary, the interest in the interactions between ALPs and mesons below the GeV scale is increasing, both from the phenomenological and the experimental standpoints, with chiral perurbation theory playing a central role in describing such interactions. To name a few, the $\eta^{(\prime)}\to\pi\pi a$ decays~\cite{Alves:2024dpa,Meggiolaro:2025yiu}, the ALP-meson mixing has been obtained beyond leading order in large-$N_c$ $\chi$PT~\cite{Li:2026xhe} and applied to semileptonic $\tau$ decays~\cite{Bai:2026yla}: the ALP-meson overlaps have been constrained with $K\pi$ form factors~\cite{Bandyopadhyay:2026bfu}, and a description of ALP interactions with mesons and baryons that is invariant under field redefinitions has been developed~\cite{Alda:2026nrd}. Even so, many of the present studies are limited to specific scenarios, such as the case of the QCD axion, very light ALPs (in general, $m_a\ll\Lambda_{\rm QCD}$) or specific couplings to quarks that enhance or suppress desired interactions. Our study proposes an ALP with general mass\footnote{For consistency reasons, the mass of the studied ALP should be $m_a\lesssim1~\text{GeV}$, since that is the expected cut-off of the effective theory to be used.}, $m_a$, and general couplings to light quarks through the axial current\footnote{Due to the anomalous nature of QCD, any couplings to heavy quarks will result in a redefinition of the ALP-gluon coupling after integrating out the heavy modes, and therefore need not be considered for our studies.}, $c_q$. Other common limitation of existing studies is the overlooking of isospin breaking (IB) effects in the ALP-meson mixing, or in the scattering amplitudes. Our work aims at including all of these effects, while also providing easy and comprehensible steps to recover the known limits, such as the QCD axion, which can be obtained from a general ALP by setting its bare mass and axial couplings to zero ($m_0=c_q=0$), or the heavy $\eta^\prime$ limit.

Our main result is a compact parameterization of all four-body amplitudes with pseudoscalar mesons and up to four ALPs, with explicit expressions for the relevant coefficients, which are also provided for convenience  as an ancillary file. The complete set of amplitudes is presented in the most general framework, accounting for finite-$M_{\eta^\prime}$ effects, as well as general ALP–quark couplings and ALP masses.
To the best of our knowledge, this was not available so far. As an illustration, we study the leading order decays of ALPs with masses up to $800~\text{MeV}$ and its contributions to $\eta^{(\prime)}\to\pi\pi X$, with $X=\gamma\gamma$, $\ell^+\ell^-$ and $3\pi$, as well as ALP production or annihilation in pion and kaon scattering. Our results are intended for initial surveys of the ALP parameter space, and as a first step towards including higher-order and rescattering effects, which can be relevant~\cite{Alves:2024dpa}.

The article is organised as follows. In section~\ref{sec:formalism}, we discuss the Lagrangians describing the interaction between the ALP and the SM, and derive the ALP-meson mixing and the ALP mass, with the technical details included in appendices \ref{largeNcChPT} through \ref{appendix:comparison}. The parameterization of the scattering amplitudes is presented in section~\ref{sec:processes}, with the explicit coefficients present in appendix \ref{appendix:coefficients}. These results are also available in a Mathematica notebook, uploaded as an ancillary file. We present several applications of these amplitudes in section~\ref{sec:examples}, with subsection~\ref{subsec:decayproc} covering ALP-related decay processes and subsection~\ref{subsec:scatteringproc} describing some scattering processes of interest. We conclude in section~\ref{sec:conclusions}. 




\section{Formalism and conventions}
\label{sec:formalism}
Following the original formalism developed in ref.~\cite{Georgi:1986df} and the notation and conventions of ref.~\cite{Gan:2020aco},
the most general effective Lagrangian describing ALP interactions with SM particles for ALP masses of the order or below 1 GeV,
that is, including quarks $q=u,d,s$, gluons, leptons $\ell=e, \mu$, and photons, is\footnote{
Throughout this work, ALPs are generically referred to as axions, while the classical axion is denoted as the QCD axion.
}\textsuperscript{,}\footnote{
The $a\to\nu\bar\nu$ decay rate is proportional to $m_\nu^2$ (for Dirac neutrino masses),
thus strongly suppressed and formally vanishing in the SM.
As a consequence, if an ALP can only decay into neutrinos (e.g.~since it is lighter than $2m_e$ and its coupling to photons is exactly zero)
it would be a long-lived particle for all practical purposes \cite{Bauer:2017ris}.}
\begin{align}
    \label{elementaryLeff}
    \mathcal{L}_{\rm ALP}&=\mathcal{L}_{\rm QCD}
    +\frac{1}{2}\partial_\mu a\partial^\mu a-\frac{1}{2}m_0^2 a^2
    -\frac{\alpha_s}{8\pi}\frac{a}{f_a} G^a_{\mu\nu}\tilde G^{a\mu\nu}-c_\gamma\frac{\alpha}{8\pi}\frac{a}{f_a} F_{\mu\nu}\tilde F^{\mu\nu}
    \nonumber\\[1ex]
    &\phantom{=}-\frac{\partial_\mu a}{2f_a}\bar q c_q\gamma^\mu\gamma_5 q-\frac{\partial_\mu a}{2f_a}\bar\ell c_\ell\gamma^\mu\gamma_5\ell\ ,
\end{align}
where $a$ represents the axion field,
$m_0$ is a generic ALP mass (explicitly breaking the shift symmetry $a\to a+c$)
and $\tilde G^{a\mu\nu}=\frac{1}{2}\epsilon^{\mu\nu\alpha\beta}G^a_{\alpha\beta}$ with $\epsilon^{0123}=+1$
(the same definition applies to $\tilde F^{\mu\nu}$).
The direct ALP couplings to quarks $c_q$ and leptons $c_\ell$ are expressed in the form of matrices
and are assumed flavour-diagonal\footnote{
ALPs can also couple to SM particles heavier than 1 GeV.
However, since only flavour-diagonal interactions are considered,
these particles are integrated out and their effects are encoded in the Wilson coefficients of the Lagrangian (\ref{elementaryLeff}).
These contributions are small anyway for the ALP masses studied here \cite{Bauer:2017ris}.},
i.e.~$c_q=\mbox{diag}(c_u,c_d,c_s)$ and $c_\ell=\mbox{diag}(c_e,c_\mu)$.
They are also assumed CP-conserving.
Otherwise, EDM constraints would apply~\cite{Kirpichnikov:2020lws}.

The ALP-gluon coupling is traditionally eliminated by a chiral rotation of the quarks fields,
\begin{equation}
    \label{chiralrotation}
    q\to\exp\left(i\frac{a\kappa_q}{2f_a}\gamma_5\right)q\ ,
\end{equation}
where $\kappa_q$ is a diagonal matrix that must satisfy $\langle \kappa_q\rangle=1$.
For convenience, 
one takes $\kappa_q=\mathcal{M}^{-1}/\langle\mathcal{M}^{-1}\rangle$,
where $\mathcal{M}$ is the quark mass matrix, to eliminate the ALP-octet mass mixing as well.

At the hadron level, to describe the interaction of ALPs with the lightest pseudoscalar mesons,
a low-energy description by means of the following leading-order chiral Lagrangian\footnote{
This Lagrangian generalizes the large-$N_c$ $\chi$PT Lagrangian at leading order (LO) of eq.~(\ref{largeNcChPTLag})
via the inclusion of a generic ALP as an extra degree of freedom within the theory.
For a brief and comprehensive introduction to large-$N_c$ $\chi$PT follow appendix \ref{largeNcChPT}.}
is used,
\begin{align}
    \label{hadronicLeff}
    \mathcal{L}_{\rm eff}&=\frac{F^2}{4}\langle\partial_\mu U^\dagger\partial^\mu U+U^\dagger\hat\chi(a)+\hat\chi(a)^\dagger U\rangle
    -\frac{1}{2}M_0^2\eta_0^2+\frac{1}{2}\partial_\mu a\partial^\mu a-\frac{1}{2}m_0^2 a^2\nonumber\\[1ex]
    &\phantom{=}-i\frac{F^2}{4f_a}\partial_\mu a\langle\bar c_q (U^\dagger\partial^\mu U-U\partial^\mu U^\dagger)\rangle
    +\frac{F^2}{8f_a^2}\partial_\mu a\partial^\mu a\langle\bar c_q(\bar c_q+U^\dagger\bar c_q U) \rangle\nonumber\\[1ex]
    &\phantom{=}-\bar c_\gamma\frac{\alpha}{8\pi f_a}a F_{\mu\nu}\tilde F^{\mu\nu}
    -\frac{\partial_\mu a}{2f_a}\bar\ell c_\ell\gamma^\mu\gamma_5\ell\ ,
\end{align}
where $\bar c_q=c_q+\kappa_q$ and the linear term in $\bar c_q$
is the hadronic representation of the quark axial-vector current in eq.~(\ref{elementaryLeff})\footnote{
See appendix \ref{hadronicamu} for a derivation of these two terms using the axion as an external field 
coupled to the quark axial-vector current.
}.
In ref.~\cite{Gan:2020aco}, only the linear term in $\bar c_q$ is shown.
This is because their analysis only considers processes involving one axion.
The $\kappa_q$ matrix is given in terms of the quark masses by
\begin{equation}
    \label{kqvalue}
    \kappa_q=\frac{m_u m_d m_s}{m_u m_d+m_u m_s+m_d m_s}\,\mbox{diag}(1/m_u,1/m_d,1/m_s)\ .
\end{equation}

Due to the chiral anomaly, the $a$-dependence of the gluon term reappears in the quark mass term via\footnote{
Notice the opposite sign of the exponential in eq.~(\ref{chia}) in comparison with eq.~(10.57) from ref.~\cite{Gan:2020aco},
which is due to a different convention of the chiral transformation.
See appendix \ref{hadronicsip} for a detailed calculation of $\hat\chi(a)$.}
\begin{equation}
     \label{chia}
     \hat\chi(a)=\exp\left(-i\frac{a\kappa_q}{2f_a}\right)\chi\exp\left(-i\frac{a\kappa_q}{2f_a}\right)
     =\chi-\frac{i a}{2f_a}\{\kappa_q,\chi\}-\frac{a^2}{8f_a^2}\{\kappa_q,\{\kappa_q,\chi\}\}+\cdots\ ,
\end{equation}
where the last term yields the $SU(3)$-flavour QCD contribution to the ALP mass\footnote{
While for this contribution there is no ALP-octet mixing required,
the second term of eq.~(\ref{chia}) provides a contribution to the ALP mass through ALP-singlet mixing.}
studied in section~\ref{ALPmass}.
The photon coupling is also shifted to be 
$\bar c_\gamma=c_\gamma-2N_c\langle \kappa_q Q^2\rangle$,
where the quark charge matrix $Q=\mbox{diag}(2,-1,-1)/3$.

\subsection{ALP mixing}
\label{ALPmixing}
The Lagrangian (\ref{hadronicLeff}) incorporates the mixing of the ALP with the neutral pseudoscalar mesons $(\pi^0,\eta,\eta^\prime)$
through mixed terms of the fields (mass mixing) and derivatives of the fields (kinetic mixing).
All these mixed contributions can be parameterized generically as
\begin{equation}
\label{KM2Lag}
    \frac{1}{2}\partial_{\mu}\phi^T\mathcal{K}\partial^{\mu}\phi-\frac{1}{2}\phi^T\mathcal{M}^2\phi\ , 
\end{equation}
where $\phi^T=(a_0,\pi_3,\eta_8,\eta_0)$\footnote{
For the sake of clarity, throughout this section,
the axion field $a$ is renamed as $a_0$ to make explicit that it is an initial mathematical state
which will be transformed into the final physical state (denoted again as $a$) after the two-step diagonalization procedure.
}
and the matrices $\mathcal{K}$ and $\mathcal{M}^2$ encode the kinetic and mass mixing, respectively.
The initial mathematical states $(\pi_3,\eta_8,\eta_0)$ are the triplet, octet and singlet contributions 
to the final physical states $(\pi^0,\eta,\eta^\prime)$ in the so-called octet-singlet basis,
and the $\pi_3$ differs from $\pi^0$ since isospin-breaking (IB) corrections are also considered\footnote{
Since the axion behaves as a pseudoscalar singlet, it is more convenient
to use the octet-singlet basis than the quark-flavour basis.
}.

The kinetic and mass terms for the pseudoscalar mesons and the axion are obtained by expanding the Lagrangian (\ref{hadronicLeff})
up to quadratic order in these fields.
This yields
\begin{align}
    \label{LeffOphi2}
    \mathcal{L}_{\rm eff}^{\rm mix}&=\frac{1}{2}\langle\partial_\mu\Phi\partial^\mu\Phi\rangle
    +\frac{1}{2}(\partial_\mu a_0)^2\left(1+\frac{F^2}{2f_a^2}\langle\bar c_q^2\rangle\right)
    +\frac{F}{\sqrt{2}f_a}\partial_\mu a_0\langle\bar c_q\partial^\mu\Phi\rangle\nonumber\\[1ex]
    &\phantom{=}-B_0\langle\mathcal{M}\Phi^2\rangle-\frac{1}{2}M_0^2\eta_0^2
    -\frac{1}{2}\left(m_0^2+\frac{F^2}{f_a^2}\frac{B_0 m_u m_d m_s}{m_u m_d+m_u m_s+m_d m_s}\right)a_0^2\nonumber\\[1ex]
    &\phantom{=}-\frac{\sqrt{2}F}{f_a}\frac{B_0 m_u m_d m_s}{m_u m_d+m_u m_s+m_d m_s}a_0\langle\Phi\rangle\ ,
\end{align}
where the third term of the first line are the off-diagonal kinetic mixing terms,
the fourth term contains the mass mixing of the three neutral pseudoscalar mesons, 
and the last term of the expression is the single mass mixed term accounting for the ALP-singlet mixing
(the ALP-octet mass mixing was eliminated by the particular choice of the $\kappa_q$ matrix)\footnote{
The kinetic and mass terms of the ALP also contain contributions of $\mathcal{O}(F^2/f_a^2)$,
which will be relevant only when discussing the ALP mass in section~{\ref{ALPmass}.}
}.
The explicit form of the diagonal and off-diagonal kinetic and mass terms
(including axion-axion, axion-meson and meson-meson mixing) defining the $\mathcal{K}$ and $\mathcal{M}^2$ matrices
are found in appendix \ref{diagonalization}.

Once the initial mixing matrices are identified, a two-step diagonalization procedure must be followed to convert
the initial mathematical states of $\phi^T$ into the final physical states $\phi_{\rm phys}^T=(a,\pi^0,\eta,\eta^\prime)$.
As a first step, the kinetic matrix $\mathcal{K}$ achieves a canonical form through the field redefinition
$\phi^T=\hat\phi^T\mathcal{Z}^{1/2}$, and hence $\mathcal{Z}^{1/2}\cdot\mathcal{K}\cdot(\mathcal{Z}^{1/2})^T=\mathbf{1}$,
with
\begin{equation}
    \label{Z12}
    \mathcal{Z}^{1/2}=
    \left(
    \begin{array}{cccc}
    1 & -k_{a3}/2 & -k_{a8}/2 & -k_{a0}/2 \\
    -k_{a3}/2 & 1 & 0 & 0 \\
    -k_{a8}/2 & 0 & 1 & 0 \\
    -k_{a0}/2 & 0 & 0 & 1
    \end{array}
    \right)
    +\mathcal{O}(F^2/f_a^2)\ ,
\end{equation}
and the $k_{ai}$ terms given in appendix \ref{diagonalization}.
Here, it is worth remarking that the derivation of the ALP-meson mixing will be at linear order in $F/f_a$
given the hypothetical large value of ALP decay constant ($f_a\gg F$).
In the intermediate basis, the mass matrix takes the form $\hat{\mathcal{M}}^2=\mathcal{Z}^{1/2}\cdot\mathcal{M}^2\cdot(\mathcal{Z}^{1/2})^T$.
As a second step, this intermediate mass matrix is diagonalized through an orthogonal rotation matrix $R$,
obtaining the diagonal mass matrix 
$\mathcal{M}_{\rm diag}^2=R\cdot\hat{\mathcal{M}}^2\cdot R^T=\mbox{diag}(m_a^2,M_{\pi^0}^2,M_\eta^2,M_{\eta^\prime}^2)$.
In the same basis, the physical states are defined as $\hat\phi^T=\phi_{\rm phys}^T R$.
Finally, the relations between the initial and physical quantities are given by
\begin{equation}
    \label{changemattophys}
    \phi^T=\phi_{\rm phys}^T R\cdot\mathcal{Z}^{1/2}\ , \qquad
    \mathcal{M}_{\rm diag}^2=R\cdot\mathcal{Z}^{1/2}\cdot\mathcal{M}^2\cdot (\mathcal{Z}^{1/2})^T\cdot R^T\ .   
\end{equation}

The rotation matrix $R$ results from the product of six independent rotation matrices relating only two states, that is,
$R=R_{a\eta^\prime}R_{a\eta}R_{a\pi^0}R_{\pi^0\eta^\prime}R_{\pi^0\eta}R_{\eta\eta^\prime}$,
where, using the standard conventions\footnote{
All the rotation matrices follow the same convention, that of $R_{\pi^0\eta}$, except for $R_{\eta\eta^\prime}$,
which for historical reasons follows the one shown in eq.~(\ref{Rs}).
},
\begin{equation}
    \label{Rs}
    R_{\eta\eta^\prime}=
    \left(
    \begin{array}{cccc}
    1 & 0 & 0 & 0 \\
    0 & 1 & 0 & 0 \\
    0 & 0 & c_{\eta\eta^\prime} & -s_{\eta\eta^\prime} \\
    0 & 0 & s_{\eta\eta^\prime} & c_{\eta\eta^\prime}
    \end{array}
\right)\ ,
\quad
R_{\pi^0\eta}=
    \left(
    \begin{array}{cccc}
    1 & 0 & 0 & 0 \\
    0 & c_{\pi\eta} & s_{\pi\eta} & 0 \\
    0 & -s_{\pi\eta} & c_{\pi\eta} & 0 \\
    0 & 0 & 0 & 1
    \end{array}
\right)\ ,
\quad
\cdots
\quad\ ,
\end{equation}
with $c_{ij}\equiv\cos\theta_{ij}$ and $s_{ij}\equiv\sin\theta_{ij}$.
The mixing angles $\theta_{\pi\eta^{(\prime)}}\propto (m_d-m_u)/m_s$ and hence suppressed by isospin breaking.
This suppression is confirmed by recent experimental analyses \cite{Escribano:2020jdy}.
The axion-meson mixing angles $\theta_{a(\pi,\eta,\eta^\prime)}\propto F/f_a$ and thus assumed to be suppressed.
For these reasons, only linear terms in all these angles are retained and the products of an IB angle
with an axion-meson mixing angle are also allowed\footnote{
To allow for these products implies that the order of the different $R_{ij}$ in the definition of $R$ is relevant.
Then, the order of $R$ used in this analysis is also a convention.
}.
The $\eta$-$\eta^\prime$ mixing angle $\theta_{\eta\eta^\prime}$ is kept unexpanded.
Under these approximations, the first of eqs.~\eqref{changemattophys} is written state by state as
\begin{align}
\label{eq:a0_field}
a_0&=a-\left[\theta_{a\pi}+\frac{k_{a3}}{2}
+\frac{k_{a8}}{2}(\cos\theta_{\eta\eta^\prime}\theta_{\pi\eta}+\sin\theta_{\eta\eta^\prime}\theta_{\pi\eta^\prime})
-\frac{k_{a0}}{2}(\sin\theta_{\eta\eta^\prime}\theta_{\pi\eta}-\cos\theta_{\eta\eta^\prime}\theta_{\pi\eta^\prime})\right]\pi^0\nonumber\\
&\phantom{=}
-\left(\theta_{a\eta}+\frac{k_{a8}}{2}\cos\theta_{\eta\eta^\prime}
-\frac{k_{a0}}{2}\sin\theta_{\eta\eta^\prime}-\frac{k_{a3}}{2}\theta_{\pi\eta}\right)\eta\nonumber\\
&\phantom{=}
-\left(\theta_{a\eta^\prime}+\frac{k_{a0}}{2}\cos\theta_{\eta\eta^\prime}
+\frac{k_{a8}}{2}\sin\theta_{\eta\eta^\prime}-\frac{k_{a3}}{2}\theta_{\pi\eta^\prime}\right)\eta^\prime\ ,\\[1ex]
\label{eq:pi3_field}
\pi_3&=\pi^0-\theta_{\pi\eta}\eta-\theta_{\pi\eta^\prime}\eta^\prime+
\left(\theta_{a\pi}-\theta_{a\eta}\theta_{\pi\eta}-\theta_{a\eta^\prime}\theta_{\pi\eta^\prime}-\frac{k_{a3}}{2}\right)a\ ,\\[1ex]
\label{eq:eta8_field}
\eta_8&=\cos\theta_{\eta\eta^\prime}\eta+\sin\theta_{\eta\eta^\prime}\eta^\prime
+(\cos\theta_{\eta\eta^\prime}\theta_{\pi\eta}+\sin\theta_{\eta\eta^\prime}\theta_{\pi\eta^\prime})\pi^0\nonumber\\
&\phantom{=}
+\left[\cos\theta_{\eta\eta^\prime}\theta_{a\eta}+\sin\theta_{\eta\eta^\prime}\theta_{a\eta^\prime}
+(\cos\theta_{\eta\eta^\prime}\theta_{\pi\eta}+\sin\theta_{\eta\eta^\prime}\theta_{\pi\eta^\prime})\theta_{a\pi}
-\frac{k_{a8}}{2}\right]a\ ,\\[1ex]   
\label{eq:eta0_field}
\eta_0&=\cos\theta_{\eta\eta^\prime}\eta^\prime-\sin\theta_{\eta\eta^\prime}\eta
+(\cos\theta_{\eta\eta^\prime}\theta_{\pi\eta^\prime}-\sin\theta_{\eta\eta^\prime}\theta_{\pi\eta})\pi^0\nonumber\\
&\phantom{=}
+\left[\cos\theta_{\eta\eta^\prime}\theta_{a\eta^\prime}-\sin\theta_{\eta\eta^\prime}\theta_{a\eta}
+(\cos\theta_{\eta\eta^\prime}\theta_{\pi\eta^\prime}-\sin\theta_{\eta\eta^\prime}\theta_{\pi\eta})\theta_{a\pi}
-\frac{k_{a0}}{2}\right]a\ ,
\end{align}
and the different entries of the mass matrix $\mathcal{M}^2$ in the second of eqs.~(\ref{changemattophys})
are shown in appendix~\ref{diagonalization} for the ease of reading.

Once the mass squared non-diagonal elements in \crefrange{eq:Ma3_mass}{eq:M80_mass}
are written in terms of the averaged pion and kaon masses and the pion decay constant,
the different mixing angles are obtained in terms of the physical ALP and pseudoscalar mesons masses,
the $\eta$-$\eta^\prime$ mixing angle $\theta_{\eta\eta^\prime}$,
the IB parameter $\epsilon$, defined in eq.~(\ref{epsilon}),
and the shifted ALP couplings to quarks $\bar c_u$, $\bar c_d$ and $\bar c_s$.
The ALP-meson mixing angles are found to be
\begin{align}
    \label{apimixangle}
    \theta_{a\pi}&=\frac{F_\pi}{4f_a}\frac{M_\pi^2+m_a^2}{M_\pi^2-m_a^2}\left\{(\bar c_u-\bar c_d)+
    2\sqrt3\dfrac{M_\pi^2}{M_\pi^2+m_a^2}\dfrac{M_K^2-M_\pi^2/2}{M_K^2-M_\pi^2/4}
    \frac{\sin2\theta_{\eta\eta^\prime}}{\sin2\phi_{\eta\eta^\prime}}
    \epsilon\right.\nonumber\\
    &\phantom{=}\left.+\frac{2}{\sqrt3}\left[\left(1+\sqrt2\cot2\phi_{\eta\eta^\prime}\right)(\bar{c}_u+\bar{c}_d)
    -\bar{c}_s\right]\epsilon\right\}\ ,\\[1ex]
    \label{aetamixangle}
    \theta_{a\eta}&=\frac{F_\pi}{4f_a}\frac{M_\eta^2+m_a^2}{M_\eta^2-m_a^2}
    \left[\cos\phi_{\eta\eta^\prime}(\bar c_u+\bar c_d)-\sqrt{2}\sin\phi_{\eta\eta^\prime}\bar c_s\right.\nonumber\\
    &\phantom{=}\left.+\sqrt{6}\frac{M_\pi^2}{M_\eta^2+m_a^2}\frac{M_K^2-M_\pi^2/2}{M_K^2-M_\pi^2/4}\sin\theta_{\eta\eta^\prime}
    -\sqrt2(\bar{c}_u-\bar{c}_d)\ct\cot\phi_{\eta\eta^\prime}\epsilon\right]\ ,\\[1ex]
    \label{aetapmixangle}
    \theta_{a\eta^\prime}&=\frac{F_\pi}{4f_a}\frac{M_{\eta^\prime}^2+m_a^2}{M_{\eta^\prime}^2-m_a^2}
    \left[\sin\phi_{\eta\eta^\prime}(\bar c_u+\bar c_d)+\sqrt{2}\cos\phi_{\eta\eta^\prime}\bar c_s\right.\nonumber\\
    &\phantom{=}\left.-\sqrt{6}\frac{M_\pi^2}{M_{\eta^\prime}^2+m_a^2}\frac{M_K^2-M_\pi^2/2}{M_K^2-M_\pi^2/4}\cos\theta_{\eta\eta^\prime}
    +\sqrt2(\bar{c}_u-\bar{c}_d)\stt\tan\phi_{\eta\eta^\prime}\epsilon\right]\ ,
\end{align}
where, in order to simplify the expressions, the $\eta$-$\eta^\prime$ mixing angle
in the so-called quark-flavour basis $\phi_{\eta\eta^\prime}$ is used\footnote{
This mixing angle is defined as $\phi_{\eta\eta^\prime}=\theta_{\eta\eta^\prime}+\arctan\sqrt{2}$,
with $\cos\phi_{\eta\eta^\prime}=(\cos\theta_{\eta\eta^\prime}-\sqrt{2}\sin\theta_{\eta\eta^\prime})/\sqrt{3}$
and $\sin\phi_{\eta\eta^\prime}=(\sin\theta_{\eta\eta^\prime}+\sqrt{2}\cos\theta_{\eta\eta^\prime})/\sqrt{3}$.
}.

These equations can be used to rewrite the ALP-quark couplings $\bar c_{(u,d,s)}$ in terms of 
the ALP-meson mixing angles $\theta_{a(\pi,\eta,\eta^\prime)}$, if preferred,
and, as a consequence, the transformation of the mathematical states into the physical states in
\crefrange{eq:a0_field}{eq:eta0_field} can be finally express as a function of physical masses and the different mixing angles
(see appendix~\ref{diagonalization}).
The well-known meson-meson mixing angles are also found to be\footnote{
For the definition of $\sin 2\phi_{\eta\eta^\prime}$ in eq.~(\ref{etaetapmesonmixangles}),
the relation $M_0^2=M_\eta^2+M_{\eta^\prime}^2-2M_K^2$,
which is valid at LO in the chiral expansion and neglects second-order corrections in $F/f_a$ and $\epsilon$,
is used.}
\begin{align}
    \label{etaetapmesonmixangles}
    \sin 2\theta_{\eta\eta^\prime}&=-\frac{4\sqrt{2}}{3}\frac{M_K^2-M_\pi^2}{M_{\eta^\prime}^2-M_\eta^2}\ ,
    \quad\sin 2\phi_{\eta\eta^\prime}=\frac{2\sqrt{2}}{3}\frac{M_\eta^2+M_{\eta^\prime}^2-2M_K^2}{M_{\eta^\prime}^2-M_\eta^2}\ ,\\[1ex]
    \label{pietamixangle}
    \theta_{\pi\eta}&=\frac{4}{\sqrt{3}}\frac{M_K^2-M_\pi^2}{M_\eta^2-M_\pi^2}\cos\phi_{\eta\eta^\prime}\epsilon
    =\sqrt{2}\cos\theta_{\eta\eta^\prime}\cot\phi_{\eta\eta^\prime}\epsilon\ ,\\[1ex]
    \label{pietapmixangle}
    \theta_{\pi\eta^\prime}&=\frac{4}{\sqrt{3}}\frac{M_K^2-M_\pi^2}{M_{\eta^\prime}^2-M_\pi^2}\sin\phi_{\eta\eta^\prime}\epsilon
    =-\sqrt{2}\sin\theta_{\eta\eta^\prime}\tan\phi_{\eta\eta^\prime}\epsilon\ ,
\end{align}
where in the second expressions of $\theta_{\pi\eta^{(\prime)}}$,
the Gell-Mann--Okubo relation, $M_8^2=(4M_K^2-M_\pi^2)/3$, valid at LO in the chiral expansion, 
and the identities $\tan\theta_{\eta\eta^\prime}=(M_8^2-M_\eta^2)/M_{80}^2=M_{80}^2/(M_{\eta^\prime}^2-M_8^2)$
have been used\footnote{
As a byproduct result, it is also found that
\[
\frac{\theta_{\pi\eta^\prime}}{\theta_{\pi\eta}}=\frac{M_\eta^2-M_\pi^2}{M_{\eta^\prime}^2-M_\pi^2}\tan\phi_{\eta\eta^\prime}
=-\tan\theta_{\eta\eta^\prime}\tan^2\phi_{\eta\eta^\prime}\ .
\]
}.

\subsection{ALP mass}
\label{ALPmass}
In section \ref{ALPmixing},
the mixing between the ALP and the three neutral pseudoscalar mesons has been calculated at LO in $F/f_a$
and including IB effects also at LO in~$\epsilon$.
However, in order to calculate the ALP mass,
a full calculation of the eigenvalues of $\mathcal{Z}^{1/2}\mathcal{M}^2(\mathcal{Z}^{1/2})^T$ at $\mathcal{O}(F^2/f_a^2)$ needs to be performed,
given that no term of $\mathcal{O}(F/f_a)$ contributes to the physical mass\footnote{
This can be easily seen using a perturbative treatment of the mixing terms:
to get a correction to the ALP propagator, two insertions of ALP-meson mixing operators are required,
each of them weighted by $F/f_a$.
}.
Unlike the ALP mass case,
the contribution to the neutral pseudoscalar meson masses from ALP-meson mixing operators is expected to be negligible.
For this reason, only the calculation of $m_a^2$ is presented at $\mathcal{O}(F^2/f_a^2)$,
incorporating also IB corrections up to $\mathcal{O}(\epsilon)$.

To start the analysis of the ALP mass, the easiest and most well-known \cite{Gao:2022xqz,Alves:2024dpa} case of the QCD axion is discussed first.
The minimal QCD axion is recovered by setting $m_0=0$ and $c_q=0$.
Using this setup, the following expression for the QCD axion mass is obtained,
\begin{equation}
    \label{QCDaxionmass}
    m_{a,\text{QCD}}^2=\frac{F_\pi^2 M_\pi^2}{4 f_a^2}\frac{M_K^2-M_\pi^2/2}{M_K^2-M_\pi^2/4}
    \left(1+\frac{3M_\pi^2}{2M_0^2}\frac{M_K^2-M_\pi^2/2}{M_K^2-M_\pi^2/4}\right)^{-1}\ ,
\end{equation}
where the parametric $M_0^2$ is shown explicitly for the purpose of discussion.
This expression yields the numerical value\footnote{
In the expressions for the ALP mass, $M_{\eta^{(\prime)}}$ do not represent the physical masses,
but the eigenvalues of the leading-order $\eta_8$-$\eta_0$ mass matrix,
since the calculation relies on a perturbative expansion of matrix products and eigenvalue equations.
These LO masses are fixed by the parameter $M_0$,
for which we take the numerical value $M_0=852.2$~MeV,
obtained from the expression $M_0^2=M_\eta^2+M_{\eta^\prime}^2-2M_K^2$
and the PDG values of $M_{\eta^{(\prime)}}^2$ and the averaged $M_K^2$.
}
\begin{equation}
    \label{QCDaxionmassvalue}
    m_{a,\text{QCD}}\approx 6.2\ \text{MeV}\left(\dfrac{1~\text{GeV}}{f_a}\right)\ .
\end{equation}
Eq.~\eqref{QCDaxionmass} represents the exact mass of the QCD axion at $\mathcal{O}(F^2/f_a^2)$
when embedded in a Large-$N_c$ $\chi$PT framework at LO in the chiral expansion.
In the limit where the pseudoscalar singlet is decoupled from the theory,
that is, $M_0\to\infty$ or equivalently $M_{\eta^\prime}\to\infty$,
the result in eq.~(\ref{QCDaxionmass}) reduces to the case of the QCD axion embedded in $SU(3)$ $\chi$PT
(see section~\ref{subsec:scatteringproc} for details on the asymptotic behaviours),
\begin{equation}
    \label{QCDaxionmassSU3}
    \left. m_{a,\text{QCD}}^2\right|_{SU(3)}=\lim_{M_0\to\infty}m_{a,\text{QCD}}^2=
    \frac{F_\pi^2 M_\pi^2}{4 f_a^2}\frac{M_K^2-M_\pi^2/2}{M_K^2-M_\pi^2/4}\ .
\end{equation}
Finally, in the limit where $m_s\gg m_{u,d}$, that is, $m_s\to\infty$ or equivalently $M_K^2\to\infty$,
$SU(3)$ $\chi$PT reduces to its $SU(2)$-flavour case, and the following well-known \cite{Gan:2020aco,Massó2008}
result is achieved 
\begin{equation}
    \label{QCDaxionmassSU2}
    \left. m_{a,\text{QCD}}^2\right|_{SU(2)}=\lim_{m_s\to\infty}\left.m_{a,\text{QCD}}^2\right|_{SU(3)}=\frac{F_\pi^2 M_\pi^2}{4 f_a^2}\ .
\end{equation}
Numerically, this limit implies
\begin{equation}
    \label{QCDaxionmassSU2value}
    \left. m_{a,\text{QCD}}\right|_{SU(2)}\approx 6.3\ \text{MeV}\left(\dfrac{1~\text{GeV}}{f_a}\right)\ ,
\end{equation}
where the difference with respect to the result in eq.~(\ref{QCDaxionmassvalue}) is less than 2\%,
meaning that the value obtained in the $SU(2)$-flavour case is a very good approximation of the QCD axion mass,
thus acceptable in most of the axion scenarios under discussion in the literature.

For the discussion of the ALP mass in the general case within large-$N_c$ $\chi$PT,
where $m_0$ and the ALP-quark couplings $c_{(u,d,s)}$ are non-zero,
the ALP mass can be parameterized as
\begin{align}
    m_a^2&=m_0^2+m_{a,\text{QCD}}^2+f_0+\sum_q f_{q}c_q+\sum_{q,q'} f_{qq'}c_qc_{q'}\ ,
\label{eq:general_mass_formula}
\end{align}
for $q,q^\prime=u,d,s$, where the $f_{x}$ are the following rational functions of $m_0^2$:
\begin{align}
f_0 &=\left(\dfrac{F_\pi}{f_a}\right)^2\dfrac{m_0^2 M_0^4(4M_K^2-M_\pi^2)(m_0^2-2M_K^2+6\kappa)}{18M_\eta^2M_{\eta'}^2D_\eta D_{\eta'}}\ ,
\label{eq:first_param}\\[1ex]
f_{u,d} &=\left(\dfrac{F_\pi}{f_a}\right)^2\dfrac{m_0^2M_0^2(m_0^2-2M_K^2+M_\pi^2)}{3D_\eta D_{\eta'}}
\left(1\mp\dfrac{4}{\sqrt3}\dfrac{M_K^2-M_\pi^2}{D_\pi}\epsilon\right)\ ,\\[1ex]
f_{s} &=\left(\dfrac{F_\pi}{f_a}\right)^2\dfrac{m_0^2M_0^2D_\pi}{3 D_\eta D_{\eta'}}\ ,\\[1ex]
f_{uu,dd} &=\left(\dfrac{F_\pi}{f_a}\right)^2\dfrac{m_0^2}{6D_\pi D_\eta D_{\eta'}}\left[(m_0^2-2M_K^2+M_\pi^2)(M_0^2+3M_\pi^2)D_\pi\right.\nonumber\\
&\hphantom{=}\left. -2M_0^2M_\pi^2D_K\mp\dfrac{4}{\sqrt3} m_0^2(3m_0^2-M_0^2-6M_K^2+3M_\pi^2)(M_K^2-M_\pi^2)\epsilon\right]\ ,\\[1ex]
f_{ss} &=\left(\dfrac{F_\pi}{f_a}\right)^2m_0^2\dfrac{M_0^2(m_0^2-4M_K^2+M_\pi^2)+3(2M_K^2-M_\pi^2)D_\pi}{6D_\eta D_{\eta'}}\ ,\\[1ex]
f_{ud} &=\left(\dfrac{F_\pi}{f_a}\right)^2\dfrac{m_0^4M_0^2(m_0^2-2M_K^2+M_\pi^2)}{3D_\pi D_\eta D_{\eta'}}\ ,\\[1ex]
f_{us,ds} &=\left(\dfrac{F_\pi}{f_a}\right)^2\dfrac{m_0^4M_0^2}{3 D_\eta D_{\eta'}}\left(1\mp\dfrac{4}{\sqrt3}
\dfrac{M_K^2-M_\pi^2}{D_\pi}\epsilon\right)\ ,
\label{eq:last_param}
\end{align}
with $D_P=m_0^2-M_P^2$ and $\kappa$ as defined in eq.~\eqref{kappa}.
Notice that $f_{x}\propto m_0^2$ in every case, indicating that the mass of any ALP with $m_0=0$ 
reduces to the QCD axion one
regardless of the ALP-quark couplings values. 
As mentioned above, the ALP mass calculation has been performed at linear order in isospin breaking.
Thus, it can be recast as
\begin{align}
m_a^2=m_0^2+\left(\dfrac{F}{f_a}\right)^2\left(g_0+\epsilon g_1\right)\ ,
\label{eq:mass_isospin}
\end{align}
where $g_{(0,1)}$ are functions of $m_0^2$ and $c_{(u,d,s)}$.
The linear IB contribution, represented by $g_1$, is found to be proportional to $m_0^2$, and thus vanishes for axions with $m_0=0$.
This confirms that the QCD axion mass has no IB contribution at this order.
The other key feature of $g_1$ is that it is also proportional to $c_u-c_d$,
indicating that the ALP mass only receives linear IB corrections if both $m_0^2\neq 0$ and $c_u\neq c_d$ are satisfied simultaneously.
A proof of this statement, together with a further explanation of the IB structure in the physical ALP mass using mixing operator insertions,
is presented in appendix~\ref{appendix:ALPmass_IB}.


\section  {ALP--pseudoscalar mesons processes}
\label{sec:processes}

In this section, we will present parameterizations of any four-body amplitude ($2\to2$ particle scattering or three body decays) including any number of ALPs. These parameterizations are obtained from $\mathcal{L}^{(4)}$, the four-body expansion of the chiral Lagrangian presented in eq.~\eqref{hadronicLeff}. For the sake of clarity, we propose the following decomposition of the relevant terms of the Lagrangian:
\begin{align}
\mathcal{L}_\text{D} & = \dfrac{F^2}{4}\langle\partial_\mu{U}^\dagger\partial^\mu{U}\rangle\ , &
\mathcal{L}_\text{A} & = -i\dfrac{F^2}{4f_a}(\partial_\mu a)\langle
\bar{c}_{{q}}(
{U}^\dagger\partial^\mu{U}-{U}\partial^\mu{U}^\dagger
)
\rangle\ , \\
\mathcal{L}_{s} & = \dfrac{F^2}{4}\langle\hat{\chi}(a)^\dagger{U}+\hat{\chi}(a){U}^\dagger\rangle
\ , & 
\mathcal{L}_\text{AA} & = \dfrac{F^2}{8f_a^2}(\partial_\mu a)(\partial^\mu a)\langle\bar{c}_{{q}}({U}\bar{c}_{{q}}{U}^\dagger+\bar{c}_{{q}})\rangle\ .
\end{align} 
%
Including up to two fields, one gets the kinetic and mass terms, that are diagonalized following the steps described in the previous section. The next contribution arises from terms including four fields, which are the relevant ones for the scattering processes and read
\begin{align}
\mathcal{L}_\text{D}^{(4)} & =  \dfrac{1}{12F^2}\langle[\Phi,\partial_\mu\Phi][\Phi,\partial^\mu\Phi]\rangle\ ,\label{eq:deriv_lag_4body}
\\
\mathcal{L}_\text{A}^{(4)} & = 
-\dfrac{\sqrt2}{6Ff_a}(\partial^\mu a)\langle\bar{c}_q[\Phi,[\Phi,\partial^\mu\Phi]]\rangle
\label{eq:axial_lag_4body}\ ,\\
\mathcal{L}_\text{AA}^{(4)} & =  \dfrac{1}{8f_a^2}(\partial_\mu a)(\partial^\mu a)
\langle
[\bar{c}_q,\Phi][\bar{c}_q,\Phi]
\rangle\ ,
\label{eq:axialaxial_lag_4body}
\\
\mathcal{L}^{(4)}_s & = 
\sum_{n=0}^4\mathcal{L}^{(4)}_{s_n} =\sum_{n=0}^4\dfrac{1}{n!(4-n)!}\dfrac{M_\pi^2}{F^2}
\left(\dfrac{F k a}{f_a}\right)^{4-n}\left\langle
\left(
\mathcal{M}_\text{M}^{-1}
\right)^{3-n}(\sqrt{2}\Phi)^n
\right\rangle\ ,\label{eq:mass_lag_4body}
\end{align}
where $k=\kappa/M_\pi^2$, and we have introduced the inverse of {the} quark mass matrix in terms of the meson masses: 
\begin{align}
\mathcal{M}^{-1}_\text{M} & = \dfrac{M_\pi^2}{B_0}\mathcal{M}^{-1} \nonumber\\&= 2\cdot\text{diag}\left(
1+\dfrac{4}{\sqrt3}\left(R_{K\pi}-1\right)\epsilon\,,
1-\dfrac{4}{\sqrt3}\left(R_{K\pi}-1\right)\epsilon\,,
\dfrac{1}{2R_{K/\pi}-1}
\right)\ ,
\end{align}
with $R_{K\pi}=M_K^2/M_\pi^2$.

Notice that the part of the Lagrangian that contains derivative couplings can completely be expressed in terms of commutators structures. This allows us to predict that the 4-body amplitudes with only ALPs and neutral mesons ($\pi^0,\,\eta,\,\eta'$) do not have contributions from these terms: given that these four fields are represented by the Cartan subalgebra, all their associated matrices commute. In particular, these processes (such as $\eta\pi^0\to\pi^0a$) have no dependence on external momenta and are not affected by crossing symmetry. 

Every amplitude is calculated at LO, both in the chiral expansion and in the ALP power counting. As it has been discussed already, every insertion of any axion operator includes a $(F/f_a)$ factor; that means that the leading-order amplitude for a process with $n$ ALPs will be $\mathcal{M}=\mathcal{O}((F/f_a)^n)$. It is relevant to point out that, working at LO in the decay constant means that we must take the ALP mass to be $m_a=m_0$, since, as it was shown in section~\ref{ALPmass}, further contributions to the physical ALP mass come with a $(F/f_a)^2$ suppression, and including them would drive the result away from LO in $f_a$.

We will now describe the $2\to2$ scattering amplitudes involving ALPs and mesons that can be derived from the Lagrangian in equation \eqref{hadronicLeff}\footnote{We will focus on the description and parameterization of scattering processes. In cases where decay processes are possible and of interest, we will clarify the crossing relations necessary to get the associated decay amplitude.}. In the following subsections, we classify these scattering amplitudes depending on the mesons of interest and the amount of ALPs in the process.

We will parameterize the scattering amplitudes using coefficients, named after the term of $\mathcal{L}^{(4)}$ they come from. The general naming of the coefficients is presented in Table \ref{tab:coefficient_definitions}.
{\renewcommand{\arraystretch}{1.25}
\begin{table}[h]
\centering
\begin{tabular}{|c|c|}
\hline
$\mathcal{L}^{(4)}$ term & Coefficient \\
\hline 
$\mathcal{L}_{s_n}^{(4)}$
& $c_{s_n}$\\
\hline
$\mathcal{L}_{\text{D}}^{(4)}$
& $c_{\text{D}}^{M_1M_2}$\\
\hline
$\mathcal{L}_{\text{A}}^{(4)}$
& $c_\text{A}^{aM}$\\
\hline
$\mathcal{L}_{\text{AA}}^{(4)}$
& $c_\text{AA}$\\
\hline
\end{tabular}
\caption{\label{tab:coefficient_definitions} General identification between the terms of the Lagrangian presented in eqs.~\eqref{eq:deriv_lag_4body}--\eqref{eq:mass_lag_4body} and the amplitude coefficients.}
\end{table}
}

Some additional naming rules for the coefficients, besides the ones presented in Table~\ref{tab:coefficient_definitions}, are considered:
\begin{itemize}
\item ALPs can enter the amplitude directly through the ALP field $a$, or indirectly via mixing with the corresponding neutral pseudoscalar meson $P$, in which case an $\mathcal{O}(F/f_a)$ suppression is in order. In this case, we add superindices $PP'...$ to represent which mixing angle is being used.
The relevant quantities are the
effective ALP-meson mixing angles $\gamma_{a\pi}$, $\gamma_{a\eta}$ and $\gamma_{a\eta'}$,
defined as the full coefficients of the physical ALP field $a$ in the mathematical states
$\pi_3$, $\eta_8$ and $\eta_0$; that is, the term in parentheses in eq.~\eqref{eq:pi3_field} and
the terms in square brackets in eqs.~\eqref{eq:eta8_field} and~\eqref{eq:eta0_field}, respectively\footnote{For explicit equations defining $\gamma_{aP}$ only in terms of mixing angles and physical masses, see eqs.~\eqref{eq:gamma_api}-\eqref{eq:gamma_aetap}.}. For example: if an axion appears from applying mixing relations to the $\pi_3$ field in $\mathcal{L}_{s_4}^{(4)}$ term, we would write
$c_{s_4}^\pi\gamma_{a\pi}$.
\item We also use superindices to indicate which fields are being identified with the derivative term in case of doubt. For example: if we are considering a $\pi^+\pi^-\to\pi^0a$ process, and we want to study the contribution from the term $\mathcal{L}_{\text{D}}^{(4)}$, associating the derivative terms to the charged pions, we would write $c_{\text{D}}^{\pi^+\pi^-;P}$ (where the $P$ part indicates, as in the first point, the pseudoscalar that makes the ALP appear via mixing). In this process, if we were to study the contrubutions from $\mathcal{L}_\text{A}^{(4)}$, we would write $c_\text{A}^{a\pi^0}$ or $c_\text{A}^{a\pi^\pm}$, depending on whether the derivative is applied to the neutral or charged pions.
\item  Summation over unnamed $PP^\prime\dots$ indices is always assumed. For example:
\begin{align}
c_{s_4}^{PP^\prime}\gamma_{aP}\gamma_{aP^\prime} \equiv \sum_{P\leq P^\prime=\pi^0,\eta,\eta^\prime}c_{s_4}^{PP^\prime}\gamma_{aP}\gamma_{aP^\prime}\ ,
\end{align}
where $P\leq P^\prime$ reflects that the ordering is irrelevant and equivalent permutations should not be double-counted.
\end{itemize}

Apart from these general naming conventions, we will always define the amplitude in a way that every one of the coefficients has no energy dimensions, generally by scaling with powers of the type $F^{2-n}f_a^n$, where $n$ is the number of ALPs involved in the process, since $F$ and $f_a$ are the typical energy scales for mesons and ALPs, respectively.

We will now present the parameterizations of the amplitudes, using the coefficients introduced in table~\ref{tab:coefficient_definitions}, with the explicit expressions for the coefficients compiled in appendix~\ref{appendix:coefficients}. To facilitate access to the results, the explicit expressions for the scattering amplitudes are provided in the supplementary Mathematica notebook.

\subsection  {One ALP amplitudes with three pions}
\label{subsubsec:pion}

In this section, we describe the $2\to2$ scattering processes in which there are 3 pions and one ALP. There are four allowed such processes with one axion in the final state, which are:
$\pi^+\pi^-\to~\pi^0a$,
$\pi^\pm\pi^0\to\pi^\pm a$ and 
$\pi^0\pi^0\to\pi^0a$.

Defining $s=(p_{\pi^+}+p_{\pi^-})^2$, the amplitude for the $\pi^+\pi^-\to\pi^0a$ process is
\begin{align}
\mathcal{A}
& = c_{s_4}^P\gamma_{aP}+c_{s_3}+
\bigg[\left(c_\text{A}^{a\pi^\pm}+c_{\text{D}}^{a\pi^\pm;P}\gamma_{aP}\right)
(s-M_\pi^2+m_a^2)-
c_{\text{D}}^{\pi^\pm\pi^\pm;P}\gamma_{aP}
(s-2M_\pi^2)\nonumber\\[5pt]
& \hphantom{=}-\left(c_\text{A}^{a\pi^0}+c_{\text{D}}^{a\pi^0;P}\gamma_{aP}\right)
(s-M_\pi^2-m_a^2)+
c_{\text{D}}^{\pi^\pm\pi^0;P}\gamma_{aP}
(s+M_\pi^2-m_a^2)\bigg]\dfrac{1}{2Ff_a}\ .\label{eq:amp_pipi_piax}
\end{align}
The amplitudes for the processes $\pi^\pm\pi^0\to\pi^\pm a$ can be obtained from the one in eq.~\eqref{eq:amp_pipi_piax} by performing the substitution $s\mapsto t$, where the Mandelstam variable $t$ is now defined as $t=(p_{\pi^0}-p_a)^2$. 

Since the process $\pi^0\pi^0\to\pi^0a$ contains only totally neutral pseudoscalars, there are no leading-order contribution of derivative terms, which simplifies the amplitude to
\begin{align}
\mathcal{A} = c_{s_4}^P\gamma_{aP}+c_{s_3}\ .\label{eq:amp_pi0pi0_pi0ax}
\end{align}
All necessary coefficients are included in appendix~\ref{appendix:1ALP_pions}.


\subsection  {One ALP amplitudes with two kaons}
\label{subsubsec:kaon}

In this section  , we describe the 4 body scattering amplitudes involving one ALP and kaons. Since we are not considering weak interactions, $K\to\pi$ conversions are not possible, so two kaons must appear in each process, in a way that the total strangeness is conserved.

Unlike the pions, whose masses are degenerate at $\mathcal{O}(\epsilon)$, the charged and neutral kaons are already split at this order. At LO, and neglecting electromagnetic effects, $M_{K^+}^2=B_0(m_u+m_s)$ and $M_{K^0}^2=B_0(m_d+m_s)$, so that
\begin{equation}
M_{K^{+,0}}^2 = M_K^2 \mp \frac{\Delta}{2}\ , \quad
\Delta \equiv B_0(m_d-m_u) = \frac{4}{\sqrt{3}}(M_K^2-M_\pi^2)\epsilon\ ,
\label{eq:MK_difference}
\end{equation}
where $M_K^2=(M_{K^+}^2+M_{K^0}^2)/2$ is the averaged kaon mass.

We start by considering processes of the ``kaon-antikaon annihilation'' type: $K\bar{K}\to P^0a$, with $P^0=\pi^0,\eta,\eta'$. For these, we define $s=(p_{P^0}+p_a)^2$, and the amplitudes can be parameterized as
\begin{align}
\mathcal{A} & = c_{s_4}^P\gamma_{aP}+c_{s_3}+
\bigg[\left(c_\text{A}^{aK}+c_{\text{D}}^{aK;P}\gamma_{aP}\right)
(s-M_{P^0}^2+m_a^2)-c_{\text{D}}^{KK;P}\gamma_{aP}
(s-2M_{K^{+,0}}^2)\nonumber\\[5pt]
& \hphantom{=}-\left(c_\text{A}^{aP^0}+c_{\text{D}}^{aP^0;P}\gamma_{aP}\right)
(s-M_{P^0}^2-m_a^2)+c_{\text{D}}^{KP^0;P}\gamma_{aP}
(s+M_{P^0}^2-m_a^2)\bigg]\dfrac{1}{2Ff_a}\ .\label{eq:amp_KK_piax}
\end{align}

We can also consider the processes in which the initial state has a charged kaon and a neutral one, meaning that the final state consists of a charged pion and the axion. The two possible processes of this kind are: $K^+\overline{K^0}\to\pi^+a$ and $K^-K^0\to\pi^-a$. Notice that both of them have the same amplitude due to them being $C$ conjugate processes; therefore, we will focus on the first one. Let us define the $s$ variable as usual, $s=(p_\pi+p_a)^2$, and the $t$ variable as the difference between the charged kaon and charged pion momenta, $t=(p_{K^+}-p_{\pi^+})^2$. With these definitions, the desired amplitude is
\begin{align}
\mathcal{A} & = 
c_{s_4}^P\gamma_{aP}+
c_{s_3}+
\bigg[
\left(c_\text{A}^{aK^+}+c_{\text{D}}^{aK^+;P}\gamma_{aP}\right)(s+t-M_\pi^2-M_{K^0}^2)-c_{\text{D}}^{K^+\overline{K^0};P}\gamma_{aP}(s-2M_K^2)
\nonumber\\[5pt]
& \hphantom{=}+\left(c_\text{A}^{a\overline{K^0}}+c_{\text{D}}^{a\overline{K^0};P}\gamma_{aP}\right)(m_a^2+M_{K^0}^2-t)-\left(c_\text{A}^{a\pi^+}+c_{\text{D}}^{a\pi^+;P}\gamma_{aP}\right)(s-m_a^2-M_\pi^2)\nonumber\\[5pt]
& \hphantom{=}+
c_{\text{D}}^{K^+\pi^+;P}\gamma_{aP}(M_{K^+}^2+M_\pi^2-t)+c_{\text{D}}^{\overline{K^0}\pi^+;P}\gamma_{aP}(s+t-m_a^2-M_{K^+}^2)
\bigg]\dfrac{1}{2Ff_a}\ .
\end{align}
All necessary coefficients are included in appendix~\ref{appendix:1ALP_kaons}.

\subsection{One ALP amplitudes with at least one \texorpdfstring{\boldmath$\eta/\eta'$}{eta/eta'} prime and no kaons}
\label{subsubsec:eta}

As a final case of four body scattering amplitudes with one ALP in the final state, the remaining family of processes are those in which we have at least one $\eta$ or $\eta'$ meson, and there is no $KK$ pair (which has been discussed in section~\ref{subsubsec:kaon}).

The list of possible processes considered in this section  is presented in Table \ref{tab:eta_processes}. Notice that, barring the $\pi^+\pi^-\to\eta^{(\prime)}a$ scatterings, every process considered here consists only of neutral particles (they have the form $P^0P^{0\prime}\to P^{0\prime\prime}a$). Therefore, these amplitudes are isomorphic to the $\pi^0\pi^0\to\pi^0a$ amplitude presented in eq.~\eqref{eq:amp_pi0pi0_pi0ax},
\begin{align}
\mathcal{A}
= c_{s_4}^P\gamma_{aP}+c_{s_3}\ .
\end{align}

Regarding the $\pi^+\pi^-\to\eta^{(\prime)}a$ processes, kinetic terms actually have an effect here, and the resulting amplitude is similar to the $\pi^+\pi^-\to\pi^0a$ one, presented in eq.~\eqref{eq:amp_pipi_piax}. The result for this case is
\begin{align}
\mathcal{A} & = c_{s_4}^P\gamma_{aP}+c_{s_3}+
\bigg[\left(c_\text{A}^{a\pi^\pm}+c_{\text{D}}^{a\pi^\pm;P}\gamma_{aP}\right)
(s-M_{\eta^{(\prime)}}^2+m_a^2)-c_{\text{D}}^{\pi^\pm\pi^\pm;P}\gamma_{aP}
(s-2M_\pi^2)\nonumber\\[5pt]
& \hphantom{=}-\left(c_\text{A}^{a\eta^{(\prime)}}+c_{\text{D}}^{a\eta^{(\prime)};P}\gamma_{aP}\right)
(s-M_{\eta^{(\prime)}}^2-m_a^2)+c_{\text{D}}^{\pi^\pm\eta^{(\prime)};P}\gamma_{aP}
(s+M_{\eta^{(\prime)}}^2-m_a^2)\bigg]\dfrac{1}{2Ff_a}\ .\label{eq:amp_pipi_etaax}
\end{align}
All necessary coefficients are included in appendix~\ref{appendix:1ALP_eta}.


\begin{table}[h]
\centering
\begin{tabular}{|c|c|c|}
\hline
Main process & Crossing related scattering
& Crossing related decay \\
\hline 
$\eta\eta\to\eta a$ & -- & -- \\
$\eta\eta\to\eta^\prime a$ & $\eta\eta^\prime\to\eta a$ & -- \\
$\eta^\prime\eta^\prime\to\eta a$ & $\eta\eta^\prime\to\eta^\prime a$ & -- \\
$\eta^\prime\eta^\prime\to\eta^\prime a$ & -- & -- \\
$\eta\eta\to\pi^0 a$ & $\eta\pi^0\to\eta a$ & --  \\
$\eta\eta^\prime\to\pi^0 a$ & $\eta\pi^0\to\eta^\prime a$, $\eta^\prime\pi^0\to\eta a$ & $\eta'\to\eta\pi^0a$ \\
$\eta^\prime\eta^\prime\to\pi^0 a$ & $\eta^\prime\pi^0\to\eta^\prime a$ & -- \\
$\pi^+\pi^-\to\eta^{(\prime)} a$ & $\eta^{(\prime)}\pi^\pm\to\pi^\pm a$ & $\eta^{(\prime)}\to\pi^+\pi^-a$ \\
$\pi^0\pi^0\to\eta^{(\prime)} a$ & $\eta^{(\prime)}\pi^0\to\pi^0 a$ & $\eta^{(\prime)}\to\pi^0\pi^0a$ \\
\hline
\end{tabular}
\caption{\label{tab:eta_processes} Compilation of $\eta^{(\prime)}$ and ALP related processes, displaying the one whose amplitude we present and those related through crossing.}
\end{table}

\subsection  {Two ALPs amplitudes}
We start by considering the processes in which there is one axion in the initial state and one in the final state. Once again, not considering $K\to\pi$ conversions makes it so that the only possible processes are $Ma\to Ma$, with $M=\pi^\pm,K^\pm,K^0,\overline{K^0}$, or $P^0a\to P^{0\prime}a$, with $P^0,P^{0\prime}=\pi^0,\eta,\eta'$. For the first six processes, defining $t=(p_{M_i}-p_{M_f})^2$, the scattering amplitudes have the form
\begin{align}
\mathcal{A} & =
c_{s_4}^{PP'}\gamma_{aP}\gamma_{aP'}+
c_{s_3}^P\gamma_{aP}+
c_{s_2} +\bigg[
\left(c_\text{AA}+c_\text{A}^{aa;P}\gamma_{aP}+c_{\text{D}}^{aa;PP'}\gamma_{aP}\gamma_{aP'}
\right)(2m_a^2-t)\nonumber\\[5pt]
& \hphantom{=}+4\left(
c_\text{A}^{aM;P}\gamma_{aP}+c_{\text{D}}^{aM;PP'}\gamma_{aP}\gamma_{aP'}
\right)t+
c_{\text{D}}^{MM;PP'}\gamma_{aP}\gamma_{aP'}(2M_M^2-t)
\bigg]\dfrac{1}{2f_a^2}\ .\label{eq:amp_Ma_Ma}
\end{align}

Now, if we wanted to study processes with two axions in the final state, $M\bar{M}\to aa$, once again we just have to make the substitution $t\mapsto s$ in  eq.~\eqref{eq:amp_Ma_Ma}, where $s$ would now be defined as $s=(p_M+p_{\bar{M}})^2$.

Regarding the aforementioned $P^0a\to P^{0\prime}a$ processes, derivative terms do not contribute once again, meaning that the amplitude is the same as the one in eq.~\eqref{eq:amp_Ma_Ma} without the kinetic parts,
\begin{align}
\mathcal{A} & =
c_{s_4}^{PP'}\gamma_{aP}\gamma_{aP'}+
c_{s_3}^P\gamma_{aP}+
c_{s_2}\ .\label{eq:amp_P0a_P0a}
\end{align}
All two-ALP amplitudes coefficients are compiled in appendix~\ref{appendix:2ALP}.

\subsection  {Three and four ALPs amplitudes}

For 3 ALPs, we have processes of the form $P^0a\to aa$, with amplitudes
\begin{align}
\mathcal{A} = 
c_{s_4}^{PP'P''}\gamma_{aP}\gamma_{aP'}\gamma_{aP''}+
c_{s_3}^{PP'}\gamma_{aP}\gamma_{aP'}+
c_{s_2}^{P}\gamma_{aP}+
c_{s_1}\ .
\end{align}
In the case of the 4 ALP amplitude, corresponding to the process $aa\to aa$
\begin{align}
\mathcal{A} & =
c_{s_4}^{PP'P''P'''}\gamma_{aP}\gamma_{aP'}\gamma_{aP''}\gamma_{aP'''}+
c_{s_3}^{PP'P''}\gamma_{aP}\gamma_{aP'}\gamma_{aP''}+
c_{s_2}^{PP'}\gamma_{aP}\gamma_{aP'}+c_{s_1}^P\gamma_{aP}+
c_{s_0}.
\end{align}
Every one of these amplitudes are parameterized with the coefficients presented in appendix~\ref{appendix:3ALP}.

\section{Examples of use}
\label{sec:examples}

\subsection{Decay processes}
\label{subsec:decayproc}

In this section, we use the calculated ALP-meson amplitudes, plus others derived from ALP-photon and ALP-lepton couplings,
to provide the contributions of ALP-mediated processes to certain $\eta^{(\prime)}$ decays that may be of relevance
in the context of Collider Physics.
For that, we will start by analysing the decay of a physical axion into photons or leptons,
and combine this result with the meson amplitudes to derive the ALP contribution to
$\eta^{(\prime)}\to\pi\pi\gamma\gamma$ and $\eta^{(\prime)}\to\pi\pi\ell^+\ell^-$ processes.

\subsubsection{Light ALP decay width}
Let us start by analysing the ALP width before studying the effects of a decaying ALP in other processes.
According to the Lagrangians presented in section \ref{sec:formalism},
and focusing on an ALP with mass $m_a<3M_\pi$ to avoid hadronic ALP decays, 
the main decay modes for a light ALP are $a\to (\gamma\gamma,\ell^+\ell^-)$, with $\ell=e,\mu$.
From the $a\gamma\gamma$ and $a\ell^+\ell^-$ terms in eq.~\eqref{hadronicLeff},
\begin{align}
\mathcal{L_{\rm eff}}\supset-\dfrac{\alpha_{\text{em}}}{8\pi f_a}\bar{c}_\gamma aF_{\mu\nu}\tilde{F}^{\mu\nu}
-\sum_{\ell=e,\mu}\dfrac{c_\ell}{2f_a}(\partial_\mu a)\bar\ell\gamma^\mu\gamma^5\ell\ ,
\end{align}
where $\bar{c}_\gamma=c_\gamma-1.92(4)$ is the effective axion-photon coupling,
the LO contribution to the $a\to\gamma\gamma$ decay width is
\begin{align}
\Gamma(a\to\gamma\gamma) = \dfrac{\alpha_{\rm em}^2\bar{c}_\gamma^2m_a^3}{256\pi^3f_a^2}\ ,
\end{align}
and, whenever kinematically allowed, the $a\to\ell^+\ell^-$ one is
\begin{align}
\Gamma(a\to\ell^+\ell^-) = \dfrac{c_\ell^2m_\ell^2m_a}{8\pi f_a^2}\sqrt{1-\dfrac{4m_\ell^2}{m_a^2}}\Theta(m_a-2m_\ell)\ .
\end{align}
Considering ALPs with masses $m_a>3M_\pi$ also opens up the possibility of $a\to3\pi$ decays.
Notice that the next kinematically allowed decay would be $a\to\eta\pi\pi$.
Thus, in the regime where $a\to 3\pi$ is the only allowed hadronic decay,
the axion mass extends up to $m_a<M_\eta+2M_\pi\approx 823\ \text{MeV}$.
The three-pion decays are immediately constructed, using crossing symmetry,
from the $\pi\pi\to\pi a$ scattering amplitudes presented in section \ref{subsubsec:pion},
and the corresponding decay widths are
\begin{align}
\Gamma(a\to3\pi) = \dfrac{S}{256\pi^3 m_a^3}
\int_{4M_\pi^2}^{(m_a-M_\pi)^2}\text{d}s|\mathcal{M}(s)|^2\sqrt{1-\dfrac{4M_\pi^2}{s}}\lambda^{1/2}(m_a^2,M_\pi^2,s)\ ,
\label{eq:axion_width_threepions}
\end{align}
where $S=1/3!$ and $\mathcal{M}$ is defined in eq.~\eqref{eq:amp_pi0pi0_pi0ax} for the $a\to3\pi^0$ process,
while $S=1$ and $\mathcal{M}$ is that of eq.~\eqref{eq:amp_pipi_piax} for $a\to\pi^+\pi^-\pi^0$.

Notice that, in any case, the ratio between the decay width and the axion mass is suppressed by $1/f_a^2$,
which implies $\Gamma_a/m_a\ll 1$, that is, the axion must be considered a very narrow resonance,
and justifies the use of the narrow-width approximation (NWA) in the forthcoming calculations.
For instance, taking the couplings $c_q$, $\bar{c}_\gamma$ and $c_\ell$ to be $\mathcal{O}(1)$ numerically
leads to $\Gamma_a/m_a\lesssim10^{-9}$ for $f_a=1~\text{TeV}$.
It is also worth pointing out that the structure of the decay widths also reveal the fact that
the individual branching ratios do not depend on $f_a$,
as expected due to the form of the effective Lagrangians.

\begin{figure}
\centering
\begin{subfigure}{0.5\textwidth}
\includegraphics[width=\linewidth]{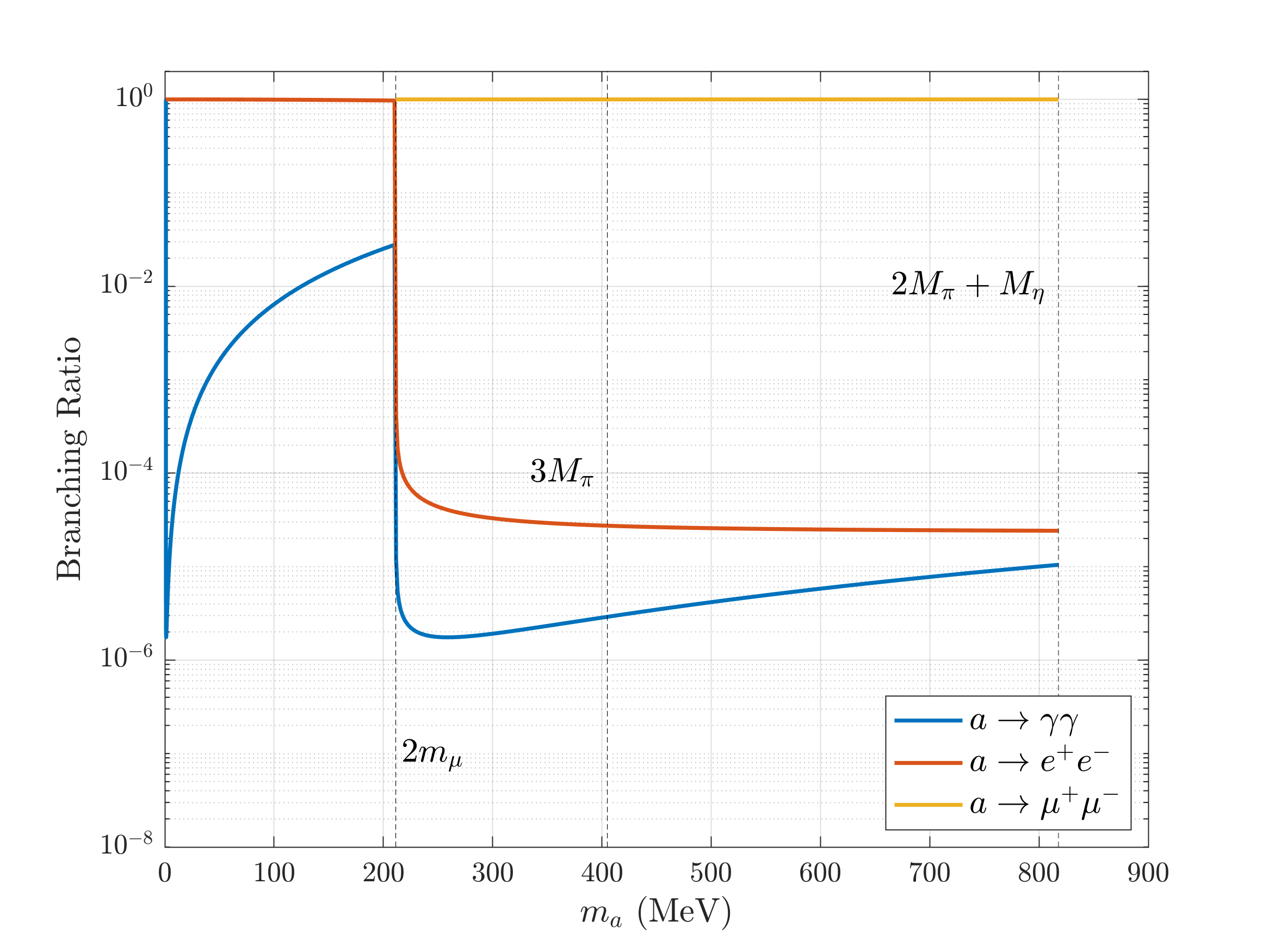}
\caption{$c_u=c_d=c_s=c_e=c_\mu=\bar{c}_\gamma=1$.}
\label{fig:br_equalcouplings}
\end{subfigure}\hfill
\begin{subfigure}{0.5\textwidth}
\includegraphics[width=\linewidth]{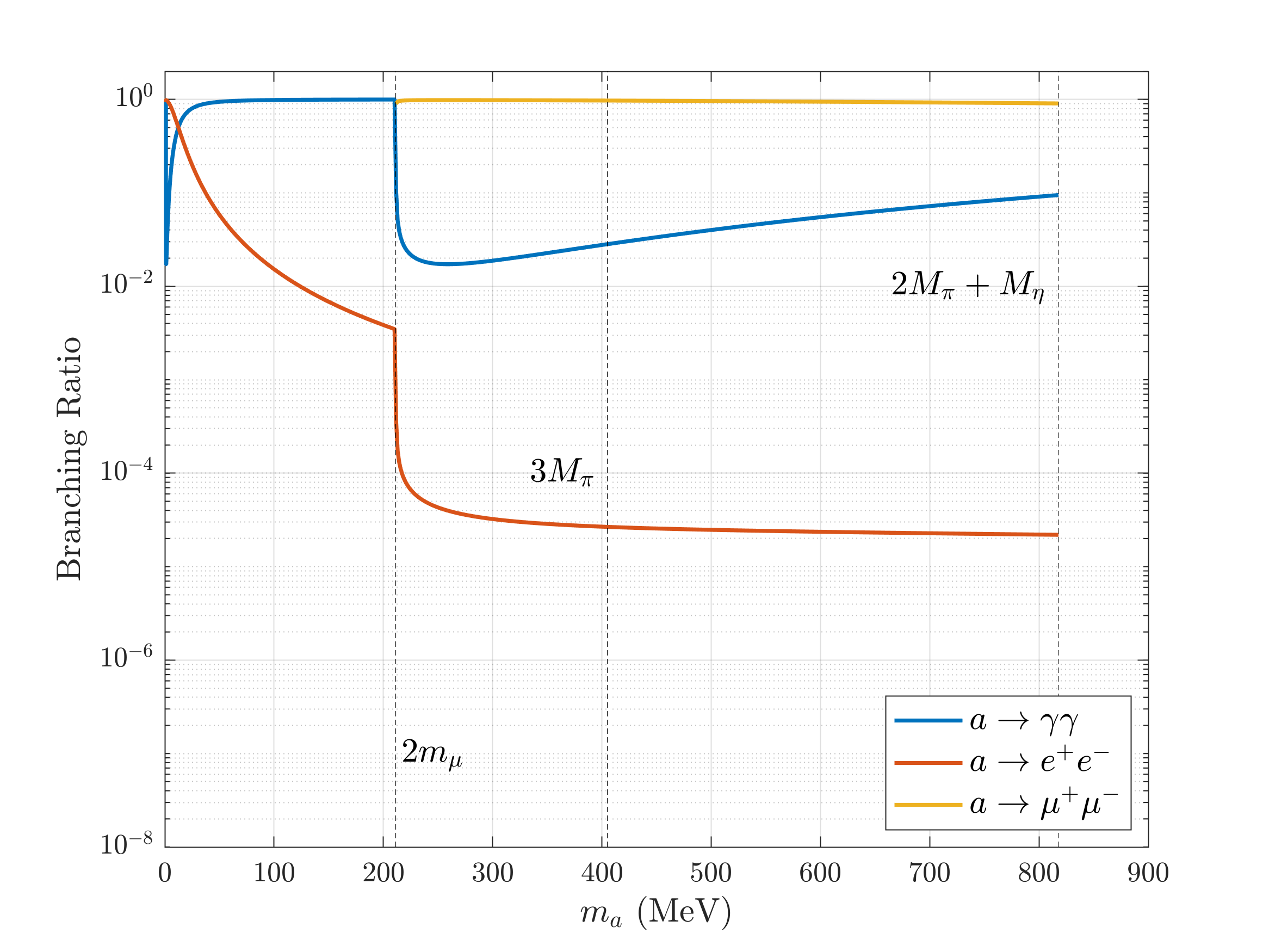}
\caption{$c_u=c_d=c_s=\bar{c}_\gamma=1$, $c_e=c_\mu=10^{-2}$.}
\label{fig:br_photondominance}
\end{subfigure}\\[2ex]
\begin{subfigure}{0.5\textwidth}
\includegraphics[width=\linewidth]{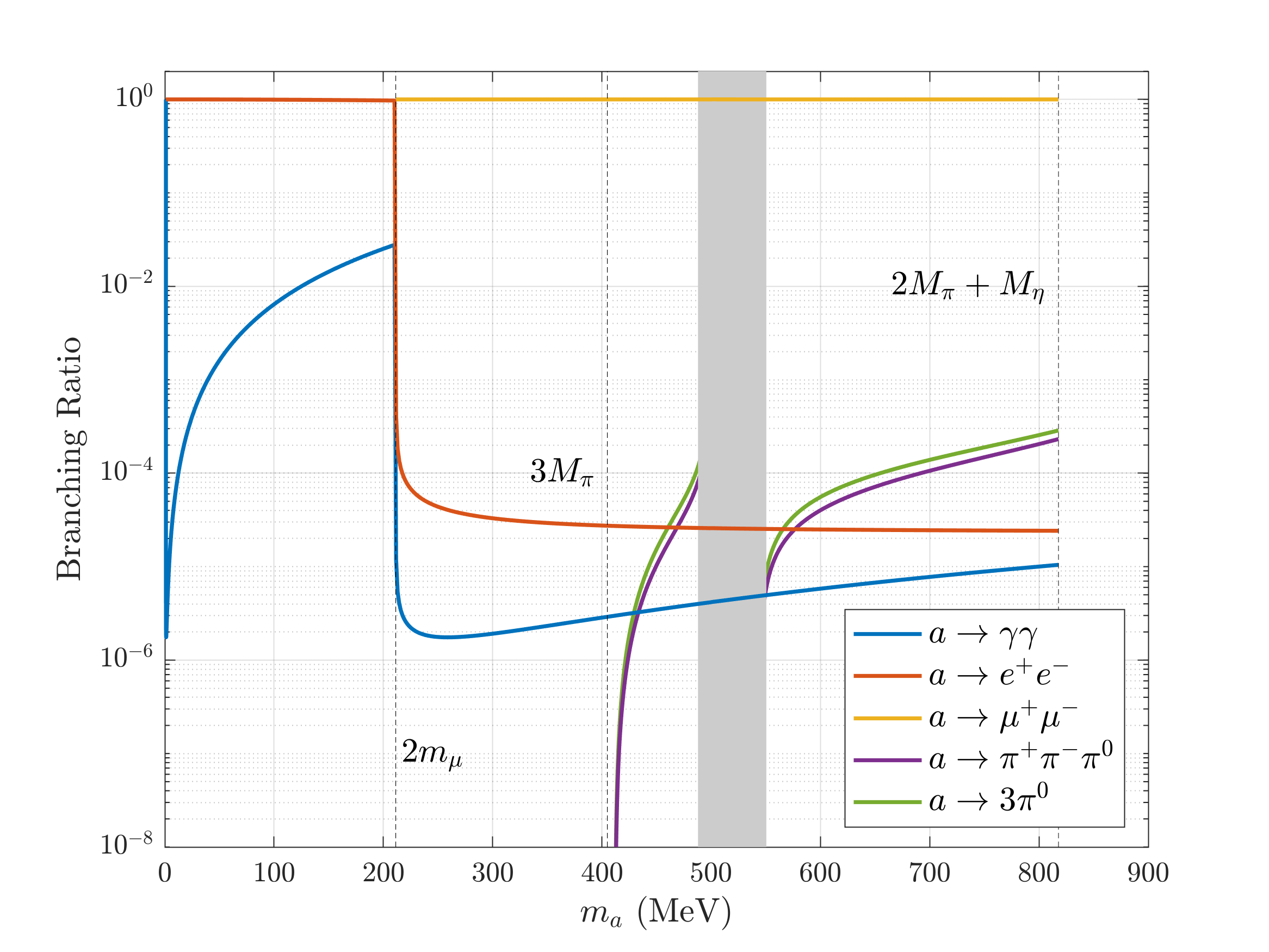}
\caption{$c_{u}=c_s=c_e=c_\mu=\bar{c}_\gamma=1$ and $c_d=0$.}
\label{fig:br_differentcd}
\end{subfigure}\hfill
\begin{subfigure}{0.5\textwidth}
\includegraphics[width=\linewidth]{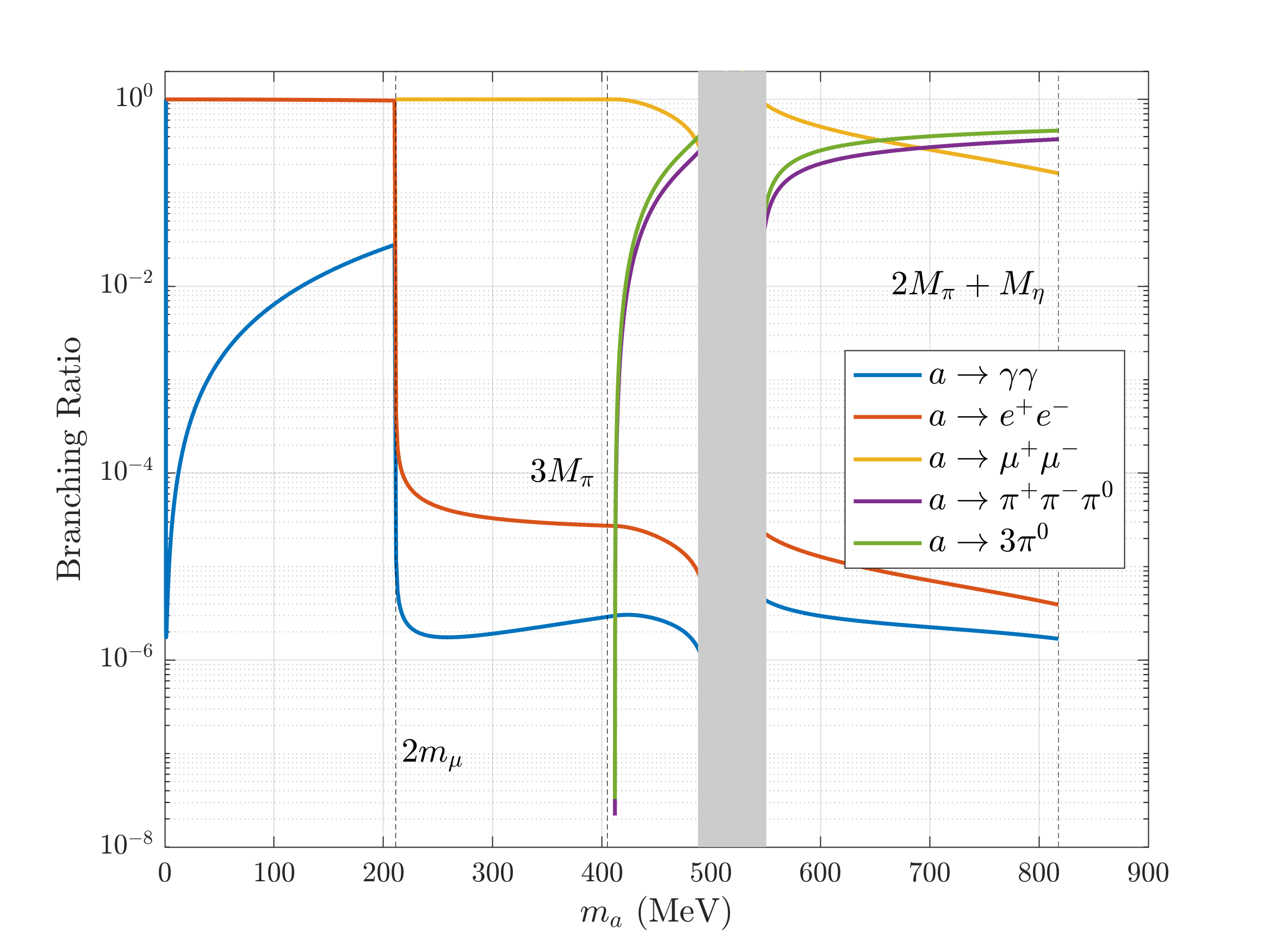}
\caption{$c_u=c_s=1$, $c_e=c_\mu=\bar{c}_\gamma=10^{-2}$, $c_d=0$.}
\label{fig:br_quarkdominance}
\end{subfigure}
\caption{Branching ratios of axion decays,
in different scenarios for the quark, lepton and photon couplings, as a function of $m_a$.}
\label{fig:axion_braching_ratios}
\end{figure}

Figures~\ref{fig:axion_braching_ratios} show the decay rates in several scenarios for the ALP couplings to quarks, leptons and photons.
Figures~\ref{fig:br_equalcouplings} and \ref{fig:br_photondominance}
show that for equal ALP-quark couplings there are no $a\to3\pi$ decays.
This is due to the fact that, both in the charged and neutral cases,
the isospin conserving part of $\mathcal{M}$ is proportional to $c_u-c_d$. 
Then, if $|\mathcal{M}|^2$ is expanded up to $\mathcal{O}(\epsilon)$,
which must be done for consistency with the linear order calculation performed so far,
the amplitudes exactly vanish for $c_u=c_d$.
For this reason, and in order to have pion decay contributions,
figures~\ref{fig:br_differentcd} and \ref{fig:br_quarkdominance}
show the branching ratios for the case with $c_u=1$ and $c_d=0$.

Due to the non contribution of pion processes in the $c_u=c_d$ case, 
figures~\ref{fig:br_equalcouplings} and \ref{fig:br_photondominance}
are optimal for understanding the effects of the lepton and photon couplings.
Figure~\ref{fig:br_equalcouplings} illustrates the fact that for $\bar{c}_\gamma\sim c_\ell$,
the $a\to\ell^+\ell^-$ processes highly dominate in comparison with the $a\to\gamma\gamma$ decay.
Indeed, as shown in figure~\ref{fig:br_photondominance},
a ratio of $\bar{c}_\gamma/c_e\sim 100$ would be required for the photon decay 
to predominate within the $2m_e<m_a<2m_\mu$ range.

Regarding the cases where $a\to3\pi$ processes are possible,
the branching ratios of these hadronic decays are much smaller than
those of the leptonic and photonic decays, as figure~\ref{fig:br_differentcd} shows.
Similarly as before, ratios of $c_q/\bar{c}_\gamma$ and $c_q/c_\ell$ of ${\cal O}(100)$
allow for the $\text{BR}(a\to3\pi)$ to be dominant.
As a final comment, notice that the $a\to3\pi$ plots include a shaded region around
$m_a\sim M_\eta$.
This is due to the fact that the hadronic amplitudes have $a$-$\eta$ mixing terms that diverge
when $m_a\to M_\eta$, as seen in eq.~\eqref{aetamixangle}. 
This divergence is not physical, but caused by the first order approximation of $\theta_{a\eta}$
employed in the calculations.
As such, the shaded region is meant to represent the interval of $m_a$ where $\theta_{a\eta}$
is too big and the linear result is no longer valid.

\subsubsection{ALP-mediated $\eta^{(\prime)}$ decays}
\label{subsubsec:etadecays}

\begin{figure}
\centering
\begin{subfigure}[b]{0.32\textwidth}
\centering
\begin{tikzpicture}
\begin{feynman}
\vertex [crossed dot] (a) {};
\vertex [left = 3em of a] (P1) ;
\vertex [right = 2.5em of a] (aux0) ;
\vertex [above = 2em of aux0] (P20) ;
\vertex [below = 2em of aux0] (P21) ;
\vertex [right = 1em of aux0] (P22) ;
\vertex [right = 2.5em of P22] (aux1) ;
\vertex [above = 1em of aux1] (ph1) ;
\vertex [below = 1em of aux1] (ph2) ;
\diagram* {
(P1) -- [scalar] (a) ,
(a) -- [scalar] (P20) ,
(a) -- [scalar] (P21) ,
(a) -- [scalar] (P22) ,
(P22) -- [photon] (ph1) ,
(P22) -- [photon] (ph2)
};
\vertex [left = 0.1em of P1] {\(\eta^{(\prime)}\)} ;
\vertex [right = 0.1em of P20] {\(\pi\)} ;
\vertex [right = 0.1em of P21] {\(\pi\)} ;
\vertex [above = 0.0em of aux0] {\(a^*\)} ;
\vertex [right = 0.1em of ph1] {\(\gamma\)} ;
\vertex [right = 0.1em of ph2] {\(\gamma\)} ;
\end{feynman}
\end{tikzpicture}
\caption{$X=\gamma\gamma$}\label{fig:etap-gg}
\end{subfigure}\hfill
\begin{subfigure}[b]{0.32\textwidth}
\centering
\begin{tikzpicture}
\begin{feynman}
\vertex [crossed dot] (a) {};
\vertex [left = 3em of a] (P1) ;
\vertex [right = 2.5em of a] (aux0) ;
\vertex [above = 2em of aux0] (P20) ;
\vertex [below = 2em of aux0] (P21) ;
\vertex [right = 1em of aux0] (P22) ;
\vertex [right = 2.5em of P22] (aux1) ;
\vertex [above = 1em of aux1] (ph1) ;
\vertex [below = 1em of aux1] (ph2) ;
\diagram* {
(P1) -- [scalar] (a) ,
(a) -- [scalar] (P20) ,
(a) -- [scalar] (P21) ,
(a) -- [scalar] (P22) ,
(P22) -- [fermion] (ph2) ,
(ph1) -- [fermion] (P22)
};
\vertex [left = 0.1em of P1] {\(\eta^{(\prime)}\)} ;
\vertex [right = 0.1em of P20] {\(\pi\)} ;
\vertex [right = 0.1em of P21] {\(\pi\)} ;
\vertex [above = 0.0em of aux0] {\(a^*\)} ;
\vertex [right = 0.1em of ph1] {\(\ell^+\)} ;
\vertex [right = 0.1em of ph2] {\(\ell^-\)} ;
\end{feynman}
\end{tikzpicture}
\caption{$X=\ell^+\ell^-$}\label{fig:etap-ll}
\end{subfigure}\hfill
\begin{subfigure}[b]{0.32\textwidth}
\centering
\begin{tikzpicture}
\begin{feynman}
\vertex [crossed dot] (a) {};
\vertex [left = 3em of a] (P1) ;
\vertex [right = 2.5em of a] (aux0) ;
\vertex [above = 2em of aux0] (P20) ;
\vertex [below = 2em of aux0] (P21) ;
\vertex [right = 1em of aux0] (P22) ;
\vertex [right = 3em of P22] (aux1) ;
\vertex [above = 1.5em of aux1] (ph1) ;
\vertex [below = 1.5em of aux1] (ph2) ;
\diagram* {
(P1) -- [scalar] (a) ,
(a) -- [scalar] (P20) ,
(a) -- [scalar] (P21) ,
(a) -- [scalar] (P22) ,
(P22) -- [scalar] (ph2) ,
(ph1) -- [scalar] (P22) ,
(aux1) -- [scalar] (P22)
};
\vertex [left = 0.1em of P1] {\(\eta^\prime\)} ;
\vertex [right = 0.1em of P20] {\(\pi\)} ;
\vertex [right = 0.1em of P21] {\(\pi\)} ;
\vertex [above = 0.0em of aux0] {\(a^*\)} ;
\vertex [right = 0.1em of ph1] {\(\pi\)} ;
\vertex [right = 0.1em of ph2] {\(\pi\)} ;
\vertex [right = 0.1em of aux1] {\(\pi\)} ;
\end{feynman}
\end{tikzpicture}
\caption{$X=3\pi$}\label{fig:etap-3pi}
\end{subfigure}
\caption{Diagrams of the ALP contributions to $\eta^{(\prime)}\to\pi\pi X$ decays, for $X=\gamma\gamma,\ell^+\ell^-,3\pi$.}
\label{fig:feynman_diagrams_virtualALPs}
\end{figure}
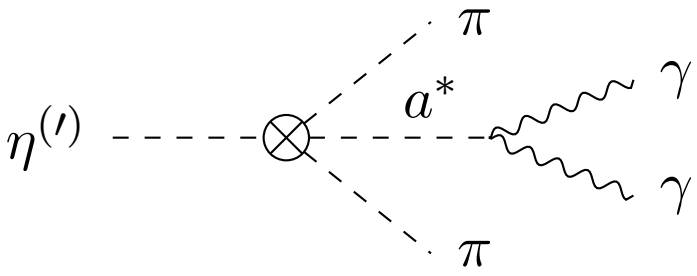
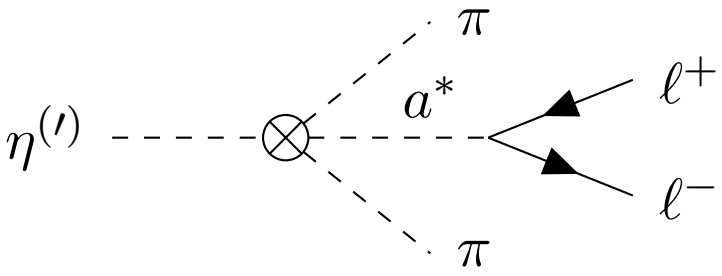
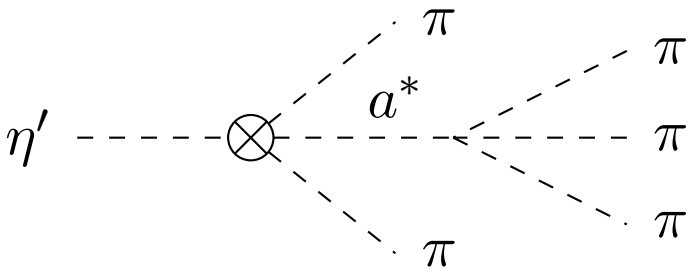

\begin{figure}
\centering
\begin{subfigure}{0.5\textwidth}
\includegraphics[width=\linewidth]{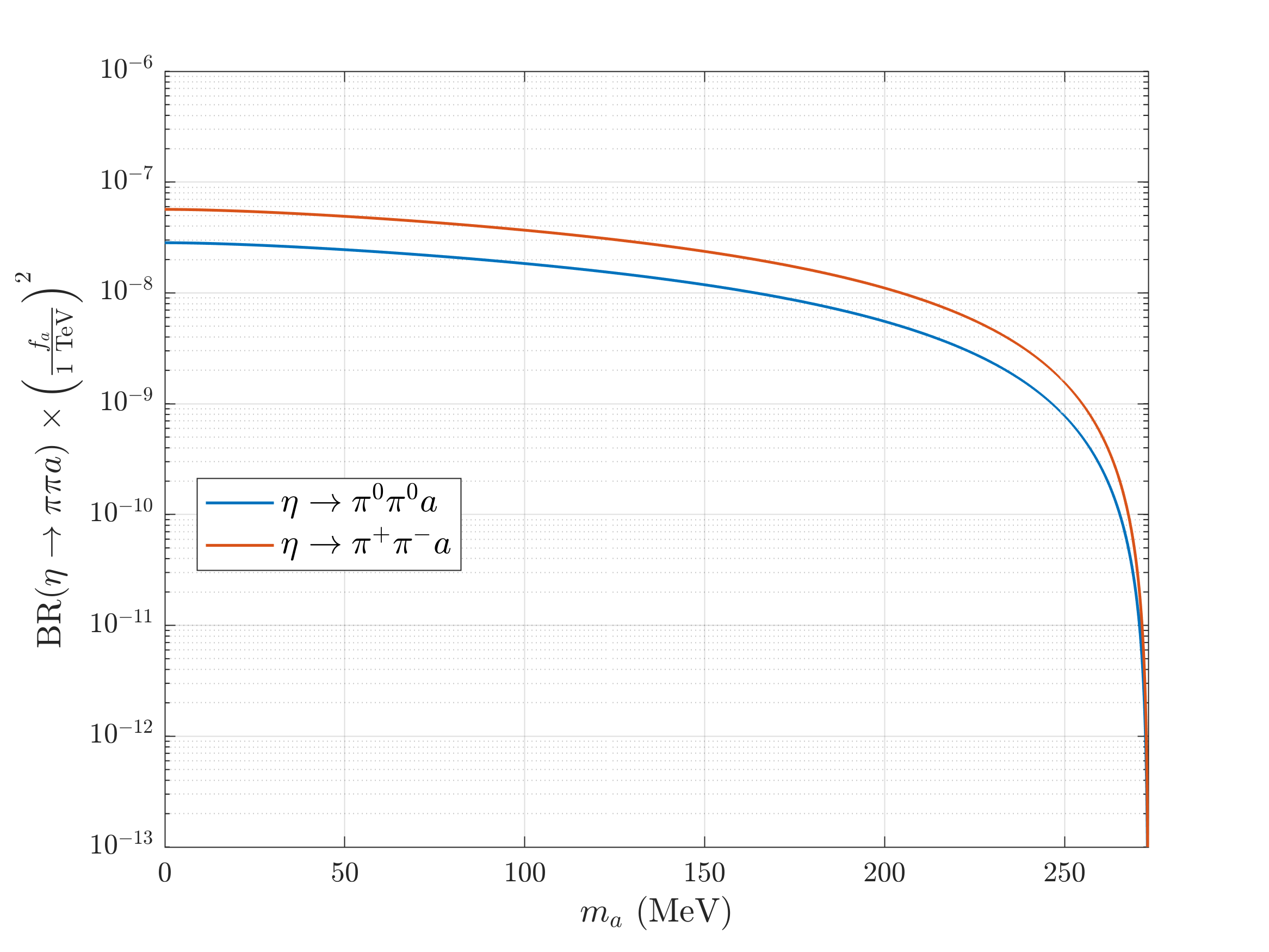}
\caption{$\eta$ decays with $c_u=c_d=c_s=1$.}
\label{fig:br_eta_equalcouplings}
\end{subfigure}\hfill
\begin{subfigure}{0.5\textwidth}
\includegraphics[width=\linewidth]{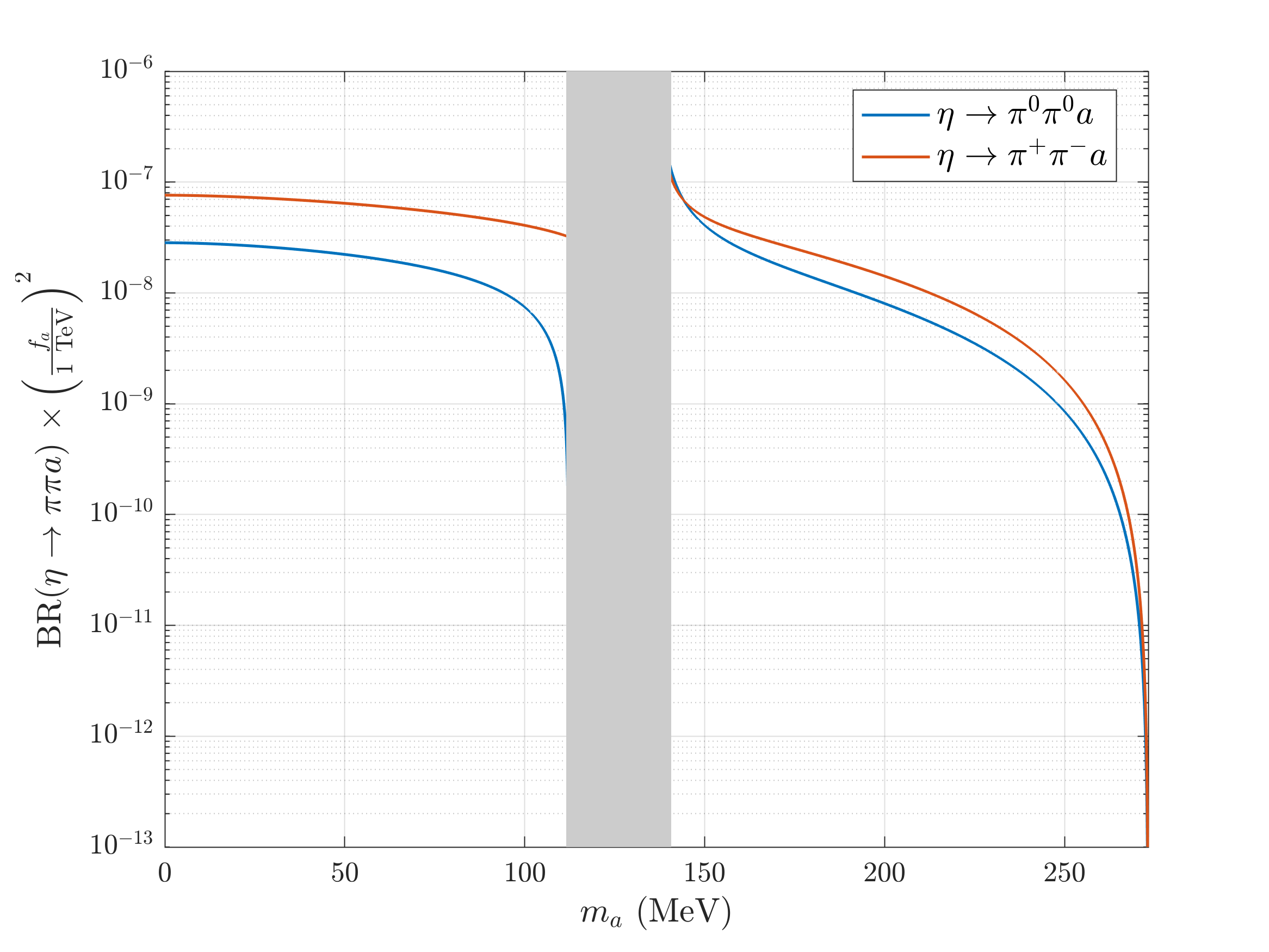}
\caption{$\eta$ decays with $c_u=c_s=1$, $c_d=0$.}
\label{fig:br_eta_nodown}
\end{subfigure}\\[2ex]
\begin{subfigure}{0.5\textwidth}
\includegraphics[width=\linewidth]{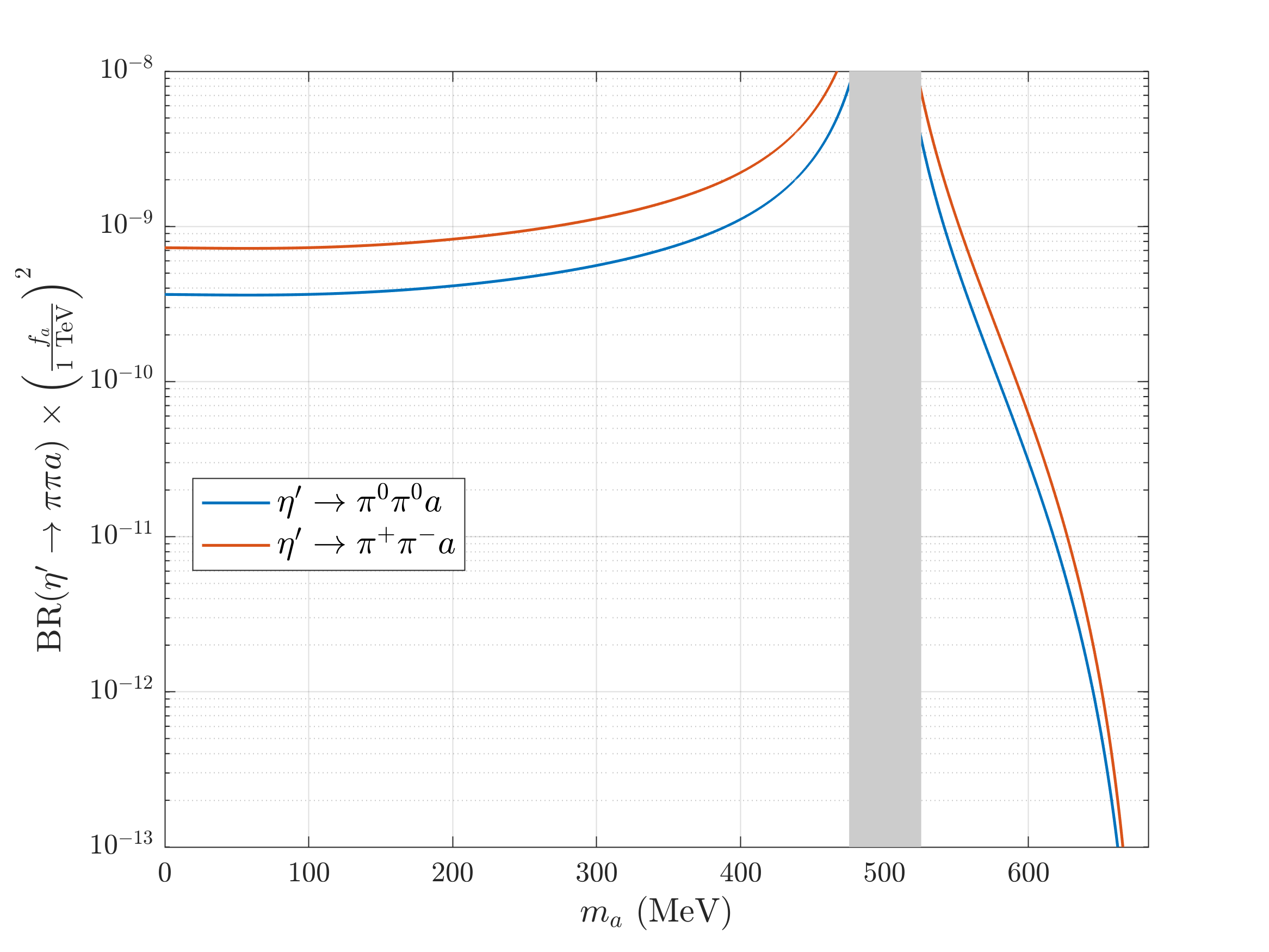}
\caption{$\eta^\prime$ decays with $c_u=c_d=c_s=1$.}
\label{fig:br_etap_equalcouplings}
\end{subfigure}\hfill
\begin{subfigure}{0.5\textwidth}
\includegraphics[width=\linewidth]{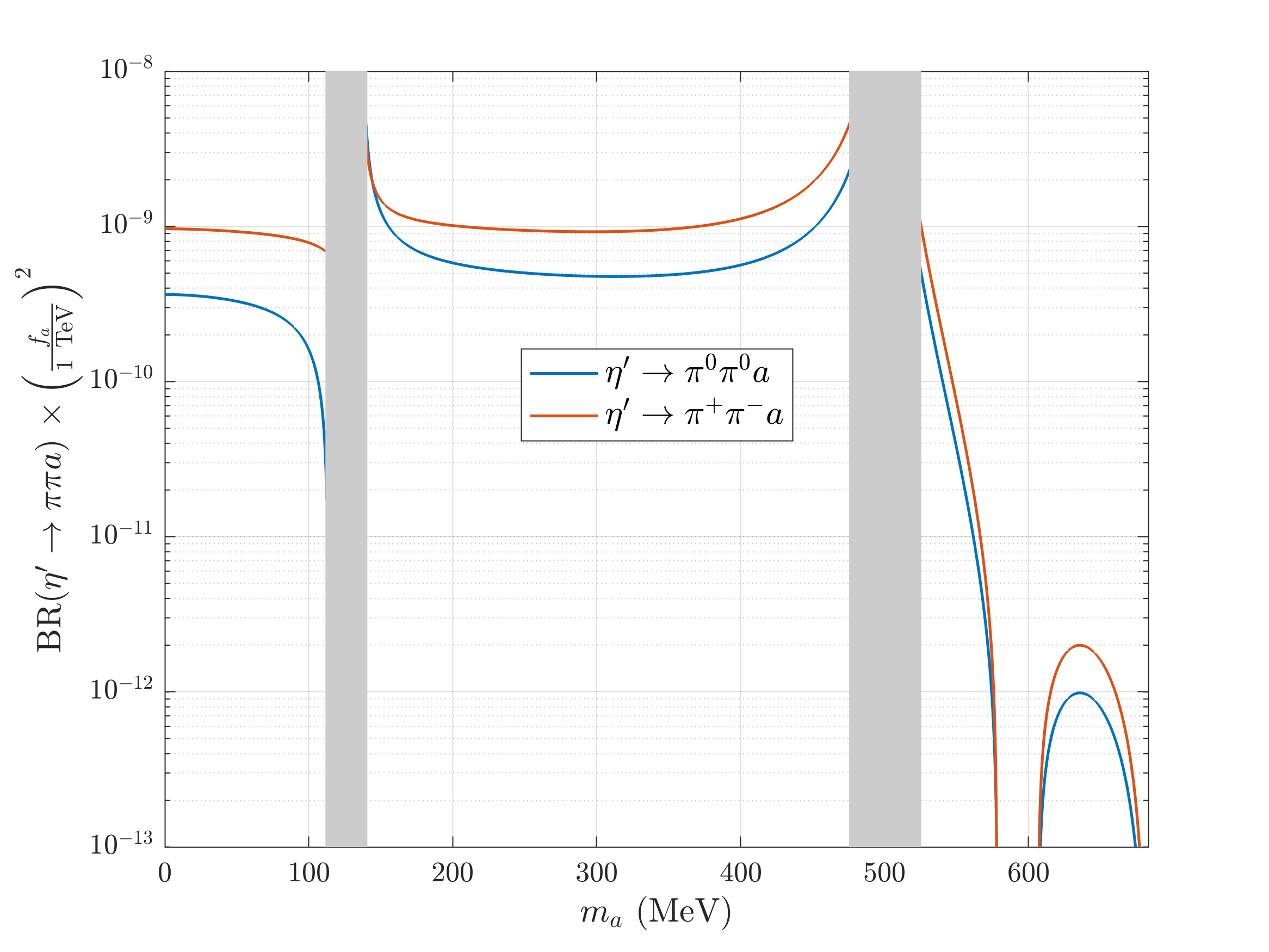}
\caption{$\eta^\prime$ decays with $c_u=c_s=1$, $c_d=0$.}
\label{fig:br_etap_nodown}
\end{subfigure}
\caption{Branching ratios of $\eta$ and $\eta^\prime$ decays with a stable axion in the final state, 
in different scenarios for the quark couplings, as a function of $m_a$.}
\label{fig:eta_braching_ratios_fsaxion}
\end{figure}

In this section,
the LO contributions of ALPs to $\eta$ and $\eta^\prime$ decay processes are studied,
focusing on $\eta^{(\prime)}\to\pi\pi X$,
where $\pi\pi=\pi^+\pi^-,\pi^0\pi^0$ and $X=\gamma\gamma,e^+e^-,\mu^+\mu^-,3\pi$
emerge from a decaying ALP, as seen in the diagrams of 
figure~\ref{fig:feynman_diagrams_virtualALPs}. 
With this, and taking into account that the NWA approximation will be used,
as justified in the previous section,
one only needs to consider the ALP braching ratios calculated before
and the $\eta^{(\prime)}\to\pi\pi a$ braching ratios.
According to the NWA, the ALP contribution to the $\eta^{(\prime)}\to\pi\pi X$ decay
is computed as
\begin{align}
\text{BR}(\eta^{(\prime)}\to\pi\pi X)\big|_{a\to X} = 
\text{BR}(\eta^{(\prime)}\to\pi\pi a)\times\text{BR}(a\to X)\ .
\end{align}
Regarding the $\eta^{(\prime)}\to\pi\pi a$ branching ratio,
the fact that the amplitude does not depend on $t=(p_a-p_\pi)^2$,
only on $s=(p_{\pi_1}+p_{\pi_2})^2$, as it was made explicit in section \ref{sec:processes}, is used.
Being so, the phase-space integration to calculate the corresponding partial width
is isomorphic to that presented in eq.~\eqref{eq:axion_width_threepions},
adapted for the process now having an $\eta^{(\prime)}$ meson in the initial state.
The different braching ratios are presented in figure~\ref{fig:eta_braching_ratios_fsaxion}.
Notice that the $1/f_a^2$ dependence on the axion decay constant is now unavoidable,
so the plots are shown for a value of $f_a=1~\text{TeV}$.

One relevant fact about the structure of these decays can be seen with the gray band around 
$m_a\sim M_\pi$ that is present in figure~\ref{fig:br_eta_nodown} but not in 
\ref{fig:br_eta_equalcouplings}.
The band in figure~\ref{fig:br_eta_nodown} has a similar origin as the one already discussed in 
figures~\ref{fig:br_differentcd} and \ref{fig:br_quarkdominance}.
Now, in this case, there is a contribution to the $\eta\to\pi\pi a$ amplitude 
proportional to $\theta_{a\pi}$, 
and since the linear approximation to the mixing angles is being used, 
there is a non-physical divergence for $m_a\to M_\pi$.
The reason for this band not appearing in figure~\ref{fig:br_eta_equalcouplings}
is somewhat related.
Using the perturbative approach to the mixing,
the $a$-$\pi$ mixing contribution (which is the only one that may diverge for $m_a\to M_\pi$)
to the $\eta\to\pi\pi a$ amplitude comes from the calculation of the $\eta\to 3\pi$ process
and the subsequent conversion of one of the pions into an axion by an insertion of the 
$\theta_{a\pi}$ mixing angle.
It is a known fact \cite{Gan:2020aco} that the $\eta\to3\pi$ requires isospin breaking and, 
therefore, if one wants to keep the $\eta\to\pi\pi a$ amplitude at $\mathcal{O}(\epsilon)$,
one can only keep the isospin-conserving part of $\theta_{a\pi}$, 
which is, indeed, proportional to $c_u-c_d$.
The conclusion is that $\eta\to\pi\pi a$ 
(and, by extension, the $\eta^\prime$ decays as well) only present this apparent divergence 
around the pion mass if $c_u\neq c_d$.

Figures~\ref{fig:br_etap_equalcouplings} and \ref{fig:br_etap_nodown}, 
including the $\eta^\prime\to\pi\pi a$ decays, are similar to the ones of $\eta$ decays,
with the main difference being that available phase space allows for $m_a>M_\eta$ and 
hence the $m_a\sim M_\eta$ divergence is also observed.
Notice in figure~\ref{fig:br_etap_nodown} 
that the branching ratios have a zero for $m_a\sim 600~\text{MeV}$. 
This is just a zero of the $\eta^\prime\to\pi\pi a$ amplitudes, 
coming from the specific combination of couplings and masses appearing in the amplitude, 
and is not driven by decay kinematics.

\begin{figure}
\centering
\begin{subfigure}{0.5\textwidth}
\includegraphics[width=\linewidth]{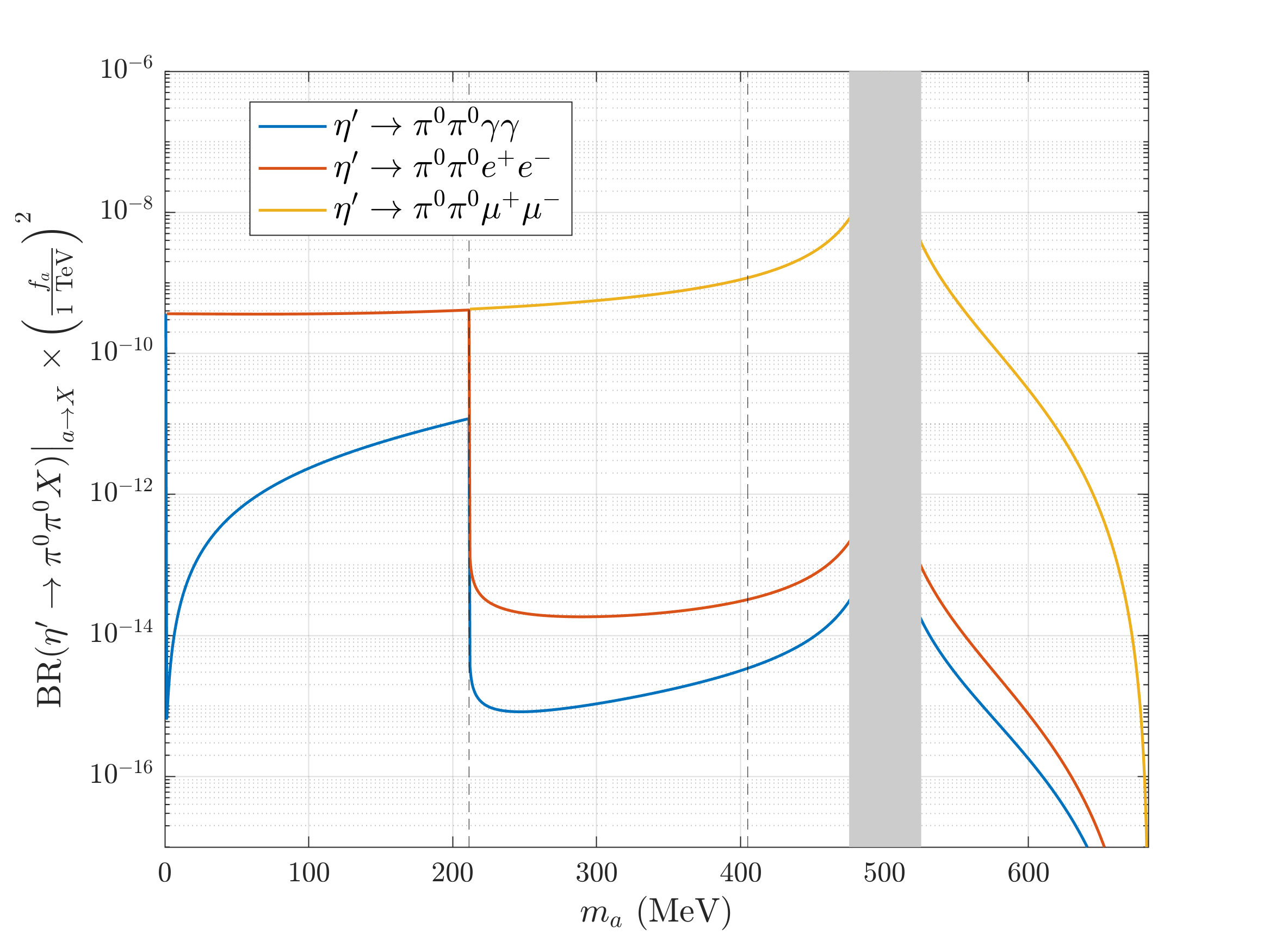}
\caption{$c_u=c_d=c_s=\bar{c}_\gamma=c_\ell=1$.}
\label{fig:br_etap_pi0pi0virtualaxion_allcouplingsequal}
\end{subfigure}\hfill
\begin{subfigure}{0.5\textwidth}
\includegraphics[width=\linewidth]{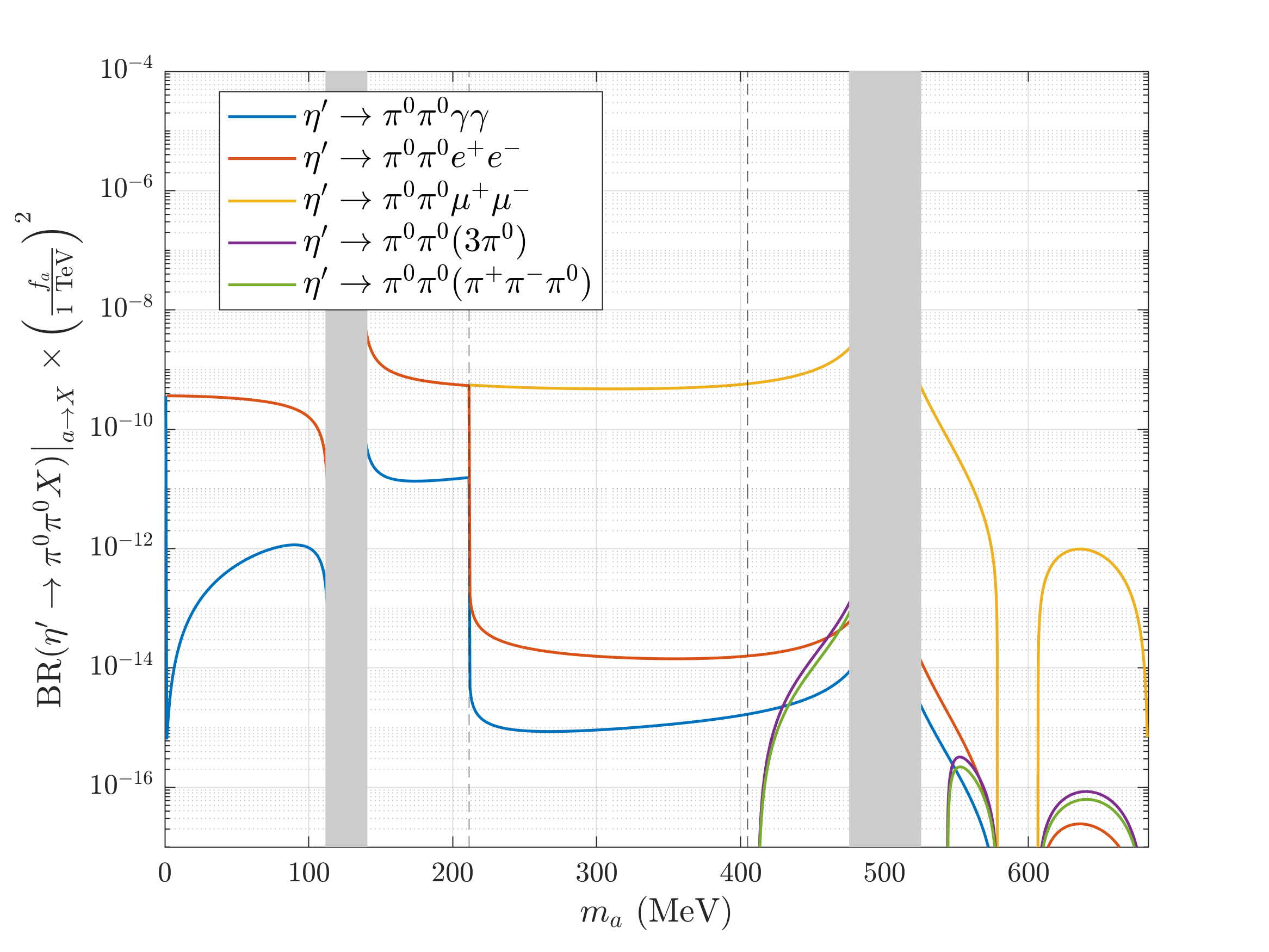}
\caption{$c_u=c_s=\bar{c}_\gamma=c_\ell=1$, $c_d=0$.}
\label{fig:br_etap_pi0pi0virtualaxion_nodown}
\end{subfigure}\\[2ex]
\caption{Virtual axion contributions to the branching ratios of $\eta^\prime\to\pi^0\pi^0 X$ decays, 
in different scenarios for the quark couplings, as a function of $m_a$.}
\label{fig:etap_braching_ratios_neutral}
\end{figure}

\begin{figure}
\centering
\begin{subfigure}{0.5\textwidth}
\includegraphics[width=\linewidth]{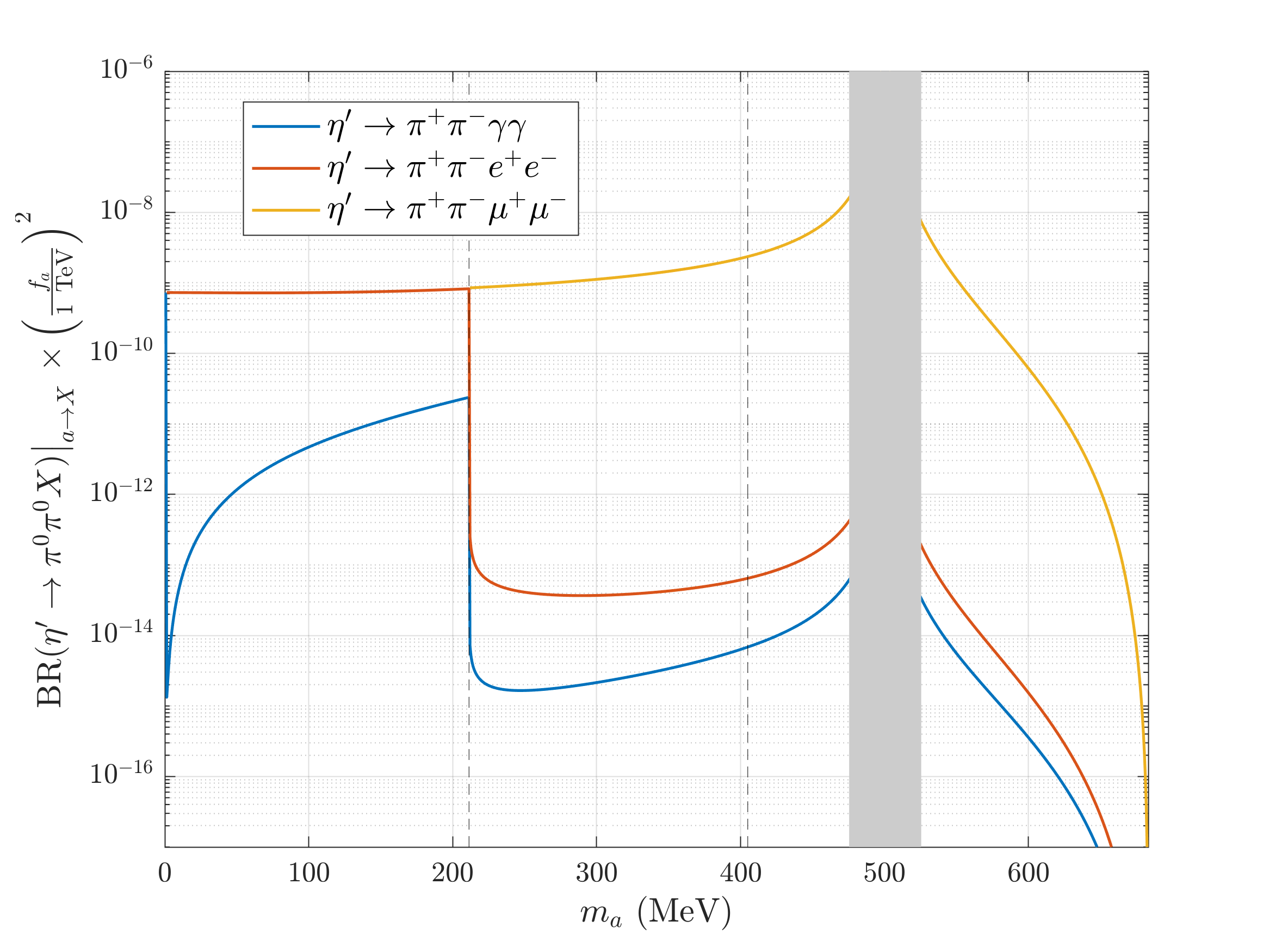}
\caption{$c_u=c_d=c_s=\bar{c}_\gamma=c_\ell=1$.}
\label{fig:br_etap_picpicvirtualaxion_allcouplingsequal}
\end{subfigure}\hfill
\begin{subfigure}{0.5\textwidth}
\includegraphics[width=\linewidth]{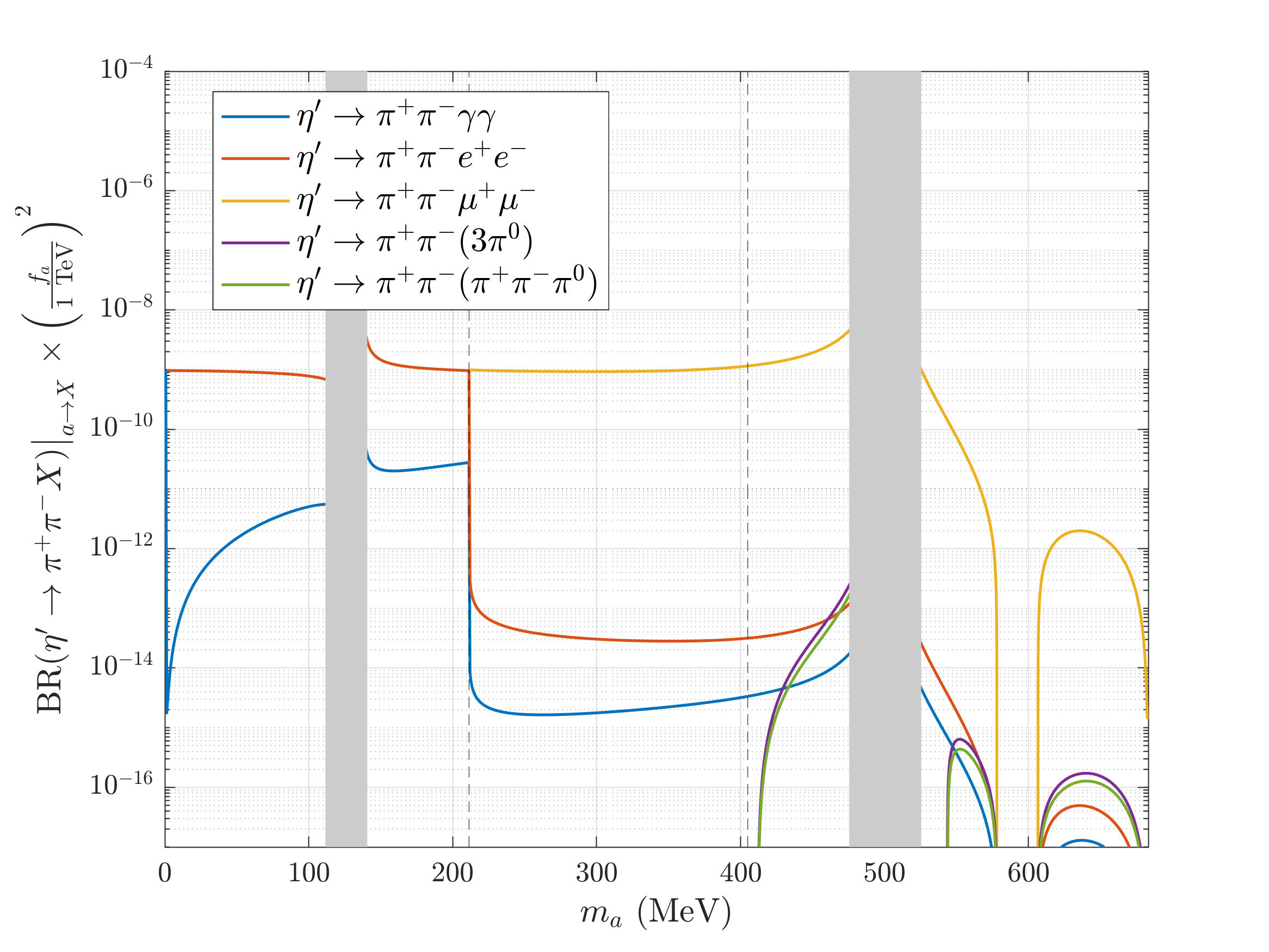}
\caption{$c_u=c_s=\bar{c}_\gamma=c_\ell=1$, $c_d=0$.}
\label{fig:br_etap_picpicvirtualaxion_nodown}
\end{subfigure}\\[2ex]
\caption{Virtual axion contributions to the branching ratios of $\eta^\prime\to\pi^+\pi^- X$ decays, in different scenarios for the quark couplings, as a function of $m_a$.}
\label{fig:etap_braching_ratios_charged}
\end{figure}

\begin{figure}
\centering
\begin{subfigure}{0.5\textwidth}
\includegraphics[width=\linewidth]{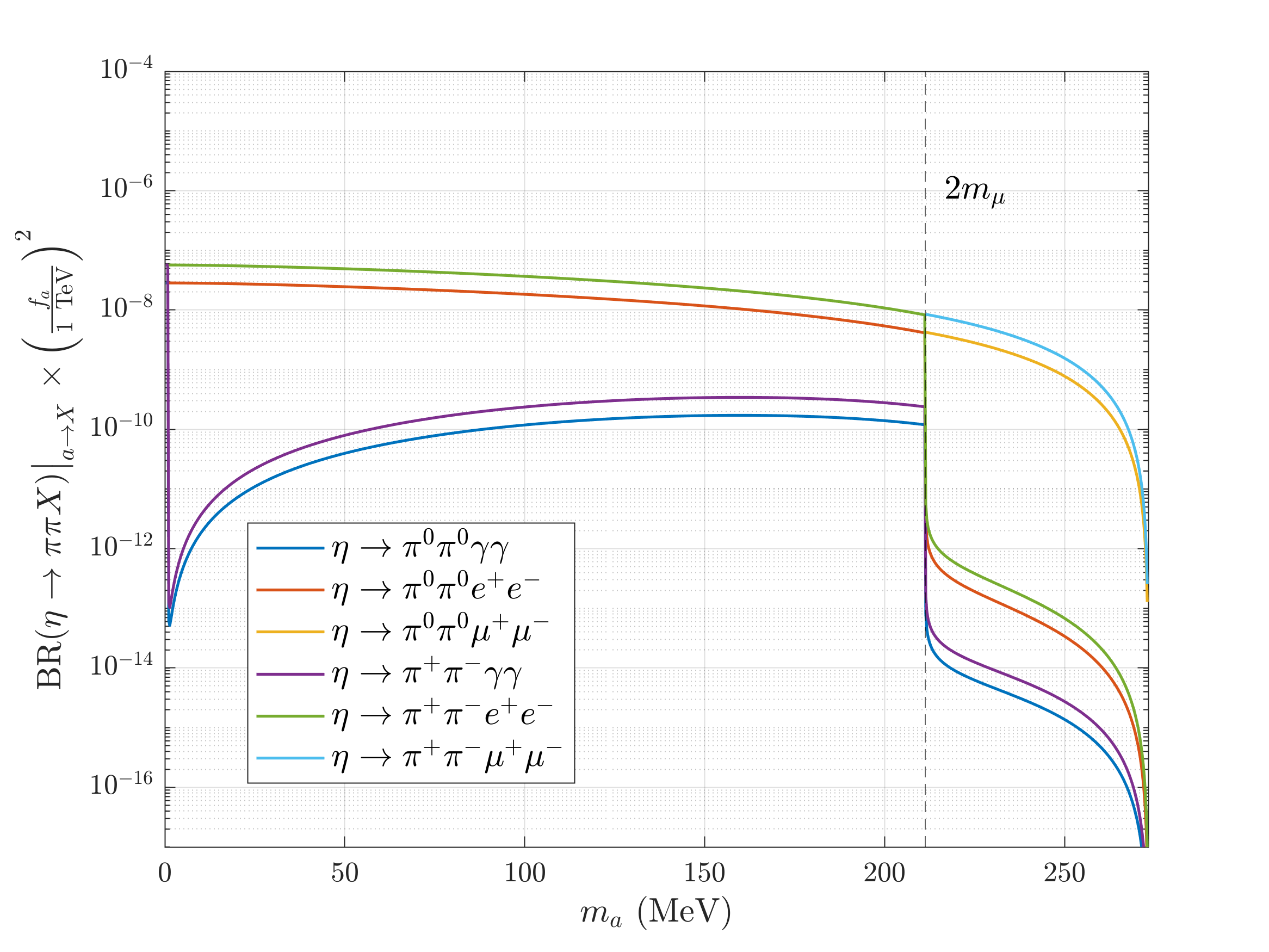}
\caption{$c_q=\bar{c}_\gamma=c_\ell=1$.}
\label{fig:br_eta_pipivirtualaxion_allcouplingsequal}
\end{subfigure}\hfill
\begin{subfigure}{0.5\textwidth}
\includegraphics[width=\linewidth]{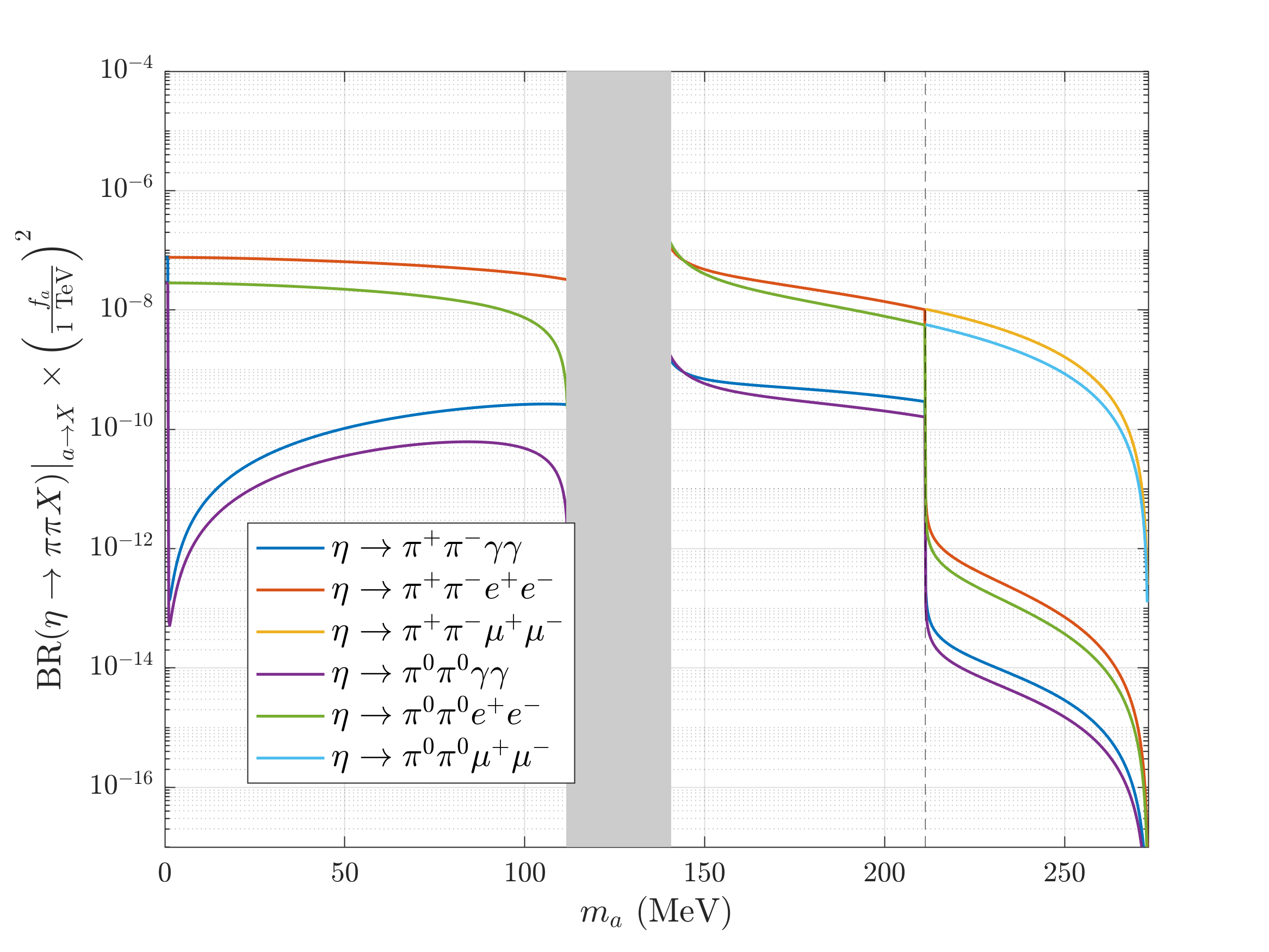}
\caption{$c_u=c_s=\bar{c}_\gamma=c_\ell=1$, $c_d=0$.}
\label{fig:br_eta_pipivirtualaxion_nodown}
\end{subfigure}\\[2ex]
\caption{Virtual axion contributions to the branching ratios of $\eta\to\pi\pi X$ decays, 
in different scenarios for the quark couplings, as a function of $m_a$.}
\label{fig:eta_braching_ratios}
\end{figure}

Once the $\eta^{(\prime)}\to\pi\pi a$ dynamics has been discussed,
the incorporation of the axion decays via the NWA is straightforward and results
in a rescaling of the stable axion curves according to the $a\to X$ branching ratios. 
Figures~\ref{fig:etap_braching_ratios_neutral} and \ref{fig:etap_braching_ratios_charged}
include all the different channels available for
$\eta^\prime\to\pi^0\pi^0 X$ and $\eta^\prime\to\pi^+\pi^-X$, respectively, 
in the two relevant cases that have been calculated, that is, $c_u=c_d$ and $c_u\neq c_d$.
In a similar way, figure~\ref{fig:eta_braching_ratios} includes all $\eta\to\pi\pi X$ processes, 
with the main difference being that the $a\to3\pi$ decays do not contribute because 
$\eta\to5\pi$ is not kinematically allowed.

\subsection  {Scattering processes: particular results}
\label{subsec:scatteringproc}

In the following subsections, we will present some results regarding scattering amplitudes (specifically, $\pi\pi\to\pi a$ and $KK\to\pi a$ processes), focusing on taking the $M_0\to\infty$ and $m_s\to\infty$ limits\footnote{As we did in section  \ref{ALPmass}, we will refer to the result in the $M_0\to\infty$ limit as the $SU(3)$ result and the $M_0,m_s\to\infty$ case as the $SU(2)$ result.
}. 
Let us start by commenting on the behavior of some of the physical quantities of the theory in the considered limits\footnote{Given that we will work with both of these limits, we will use $\Delta=B_0(m_d-m_u)$ to characterize isospin breaking, instead of $\epsilon$, because $\epsilon\sim\Delta/(B_0m_s)$ and it may be problematic in the $m_s\to\infty$ limit.}. For this analysis, we will show the leading behavior of the relevant quantities as $M_0$ approaches infinity.

In the $SU(3)$ case, the physical mass of the $\eta'$ meson clearly diverges, while the $\eta$ mass is kept finite. From the relations in eq.~\eqref{eq:masses_eta_etaprime}, it is clear that $M_{\eta'}^2\sim M_0^2$ and $M_\eta^2=M_{88}^2$ when $M_0\to\infty$.
Regarding the $\pi^0$-$\eta$-$\eta'$ mixing angles, it follows from eqs.~\eqref{etaetapmesonmixangles}-\eqref{pietapmixangle} that, in the large $M_0^2$ limit, they behave as
\begin{align}
\theta_{\eta\eta^\prime}\sim-\dfrac{2\sqrt{2}}{3}\dfrac{M_K^2-M_\pi^2}{M_0^2} \ ,\quad 
\theta_{\pi\eta} \sim\dfrac{\sqrt{3}}{4}\dfrac{\Delta}{M_K^2-M_\pi^2}+\dfrac{1}{\sqrt3}\dfrac{\Delta}{M_0^2}\ ,\quad
\theta_{\pi\eta^\prime}\sim\sqrt{\dfrac23}\dfrac{\Delta}{M_0^2}\ 
\end{align}
up to $\mathcal{O}(M_P^4/M_0^4)$ corrections. Clearly, the singlet decouples and $\theta_{\eta\eta'}$ and $\theta_{\pi\eta'} \to 0$. In a similar fashion, the $\theta_{aP}$ mixing angles behave, up to $\mathcal{O}(M_P^2/M_0^2)$ corrections, as
\begin{align}
  \theta_{a\pi} \sim \frac{F}{2f_a} \dfrac{M_\pi^2 +m_a^2}{M_\pi^2 -m_a^2}(k_{a3}+\epsilon k_{a8}), \,\,\,
  \theta_{a\eta} \sim \frac{F}{2f_a} \dfrac{M_{88}^2 +m_a^2}{M_{88}^2 -m_a^2}(k_{a8}-\epsilon k_{a3}), \,\,\,
  \theta_{a\eta'} \sim \dfrac{F}{2f_a} k_{a0} \, .
\end{align}
This all leads to the relevant $\gamma_{aP}$ effective angles in the $SU(3)$ theory, denoted as $\gamma_{aP}^{SU(3)}$ for future use. Up to $\mathcal{O}(M_P^2/M_0^2)$ corrections, 
\begin{align}
   \gamma_{a\pi(a\eta)}^{SU(3)}  \sim \dfrac{m_a^2}{M_{\pi(88)}^2-m_a^2}\left[k_{a3(a8)}+\dfrac{\Delta k_{a8(a3)}}{\sqrt3(M_{88(\pi)}^2-m_a^2)}\right]\ , \quad
  \gamma_{a\eta^\prime}^{SU(3)}  \sim 0 \ .
  \label{eq:angles_su3}
\end{align}

\subsubsection  {
Axion production in pion scattering processes
}
\label{subsubsec:pipi}

In this section, we will discuss the $\pi\pi\to\pi a$ scattering amplitudes; in particular, we will focus on the $SU(3)$ and $SU(2)$ limits of these amplitudes, which are much simpler than the general case and can be written compactly. These processes are of great interest in cosmology, given that pions are the lightest mesons and, therefore, some of the particles whose dynamics affect early Universe Physics for a longer time. These processes haven been described in previous works \cite{DiLuzio:2023,DiLuzio:2026poh,Notari:2022ffe}, but the discussion has mostly been focused on specific models, with precise combinations of axion-quark couplings or very light axions. Our formalism will allow for parameterization of these amplitudes for general couplings and masses.

We will start the analysis with the $\pi^0\pi^0\to\pi^0a$ scattering. As we have previously said, we will study the behavior of this amplitude in the $M_0\to\infty$ and $M_0,m_s\to\infty$ limits. In any case, the general $\pi^0\pi^0\to\pi^0a$ amplitude takes the form:
\begin{equation}
\mathcal{M} = c_{s_4}^\pi\gamma_{a\pi}+c_{s_4}^\eta\gamma_{a\eta}+c_{s_4}^{\eta^\prime}\gamma_{a\eta^\prime}+c_{s_3}\ ,\label{eq:general_pi0_parameterization}
\end{equation}
with the $c_{s_n}$ coefficients as provided in appendix \ref{appendix:1ALP_pions}. When the $\eta^\prime$ is integrated out, the resulting $SU(3)$ amplitude reads
\begin{align}
\mathcal{M}_{SU(3)}& =\dfrac{M_\pi^2m_a^2}{2Ff_a(M_\pi^2-m_a^2)}\left(c_u-c_d+\frac{\Delta}{M_\pi^2}\Omega\right)+\dfrac{3M_\pi^2\Delta\Omega}{8Ff_a(M_K^2-M_\pi^2)}\ ,
\label{eq:pi0pi0_pi0a_su3}
\end{align}
where we have introduced an auxiliary function $\Omega$, which keeps the information of the $a$--$\eta_8$ mixing in the $SU(3)$ theory, defined as
\begin{align}
\Omega & = \frac{2(2M_K^2-M_\pi^2-m_a^2)+m_a^2(c_u+c_d-2c_s)}{3(M_{88}^2-m_a^2)}\ .
\end{align}
The $SU(2)$ amplitude is obtained from the one in eq.~\eqref{eq:pi0pi0_pi0a_su3} by taking the $m_s\to\infty$ limit, which implies $M_K,M_{88}\to\infty$, as previously discussed. The result, for general $m_a$ can couplings, is
\begin{align}
\lim_{m_s\to\infty}\left(\lim_{M_0\to\infty}\mathcal{M}\right)=\mathcal{M}_{SU(2)} & = \dfrac{M_\pi^2m_a^2}{2Ff_a(M_\pi^2-m_a^2)}\left(c_u-c_d+\dfrac{\Delta}{M_\pi^2}\right)\ ,\label{eq:pi0amplitude_su2_firstpath}
\end{align}
which is consistent with the known result that the $\pi^0\pi^0\to\pi^0a$ amplitude is zero for the QCD axion in the isospin limit \cite{DiLuzio:2023}.

Notice that the $SU(2)$ amplitude presents clear limitations even with respect to the $SU(3)$ case, given that $\mathcal{M}_{SU(2)}$ is proportional to $m_a^2$ and is therefore $0$ in the massless axion case; meanwhile, the $SU(3)$ amplitude has a contribution that survives even in the $m_a\to0$ case, namely
\begin{align}
\mathcal{M}_{SU(3)}\bigg|_{m_a=0} & = 
\dfrac{M_\pi^2(2M_K^2-M_\pi^2)\Delta}{4Ff_a(M_K^2-M_\pi^2)M_{88}^2}\ .
\end{align}
This contribution clearly presents great suppression of the order of isospin breaking, but it is a still considerable contribution in the case of very light axions, where the amplitude would be suppresed by factors of $m_a^2/M_{\pi,K}^2$.

Let us now describe the scattering process involving charged pions. The $\pi^+\pi^-\to\pi^0a$ amplitude differs from the neutral one in that kinetic terms are now nonzero. Using the relation between the coefficients of the amplitude, once again presented in appendix \ref{appendix:1ALP_pions}, we can write the general amplitude as
\begin{align}
\mathcal{M} = c_{s_4}^P\gamma_{aP}+c_{s_3}+\left[\dfrac{F}{2f_a}(\bar{c}_u-\bar{c}_d)+\gamma_{a\pi}\right]
\dfrac{3s-3M_\pi^2-m_a^2}{3F^2}
\ .
\end{align}
The $SU(3)$ form of the amplitude is similar to the neutral pion scattering case, with the main difference being that the $m_a^2$ suppression previously seen now turns into a $(s-M_\pi^2)$ factor. The precise result is
\begin{equation}
\mathcal{M}_{SU(3)}=\frac{M_\pi^2(s-M_\pi^2)}{2Ff_a\left(M_\pi^2-m_a^2\right)}\left(c_u-c_d+\frac{\Delta}{M_\pi^2}\Omega\right)+\frac{M_\pi^2\Delta\Omega}{8Ff_a(M_K^2-M_\pi^2)}\ ,
\end{equation}
and, in the $SU(2)$ limit, the amplitude reads as
\begin{align}
\mathcal{M}_{{SU}(2)} = \dfrac{M_\pi^2(s-M_\pi^2)}{2Ff_a(m_a^2-M_\pi^2)}\left(c_d-c_u-\dfrac{\Delta}{M_\pi^2}\right)\ .
\end{align}
Notice that, contrary to the neutral case, the $\pi^+\pi^-\to\pi^0a$ amplitude in the $SU(2)$ limit does not vanish for massless axions, but the $M_0,m_s\to\infty$ result still differs significantly from the complete amplitude. Finally, going to the QCD axion case ($c_u=c_d=m_a=0$), this matches the result in \cite{Notari:2022ffe}.

We may quantify the total axion production in pion-scattering processes by computing the sum of the squared amplitudes of all possible $\pi\pi\to\pi a$ processes (namely, the $\pi^0\pi^0\to\pi^0a$ and $\pi^+\pi^-\to\pi^0a$ already described, and $\pi^\pm\pi^0\to\pi^\pm a$, related by crossing symmetry to the charged case). The result can be written compactly using the $SU(3)$ limit amplitudes, resulting in
\begin{align}
&\sum_{\pi\pi\to\pi a}\left|\mathcal{M}_{SU(3)}\right|^2  = 
\left[\frac{M_\pi^2(c_u-c_d)+\Delta \Omega}{2Ff_a(M_\pi^2-m_a^2)}\right]^2
\left[s^2+t^2+u^2-(3M_\pi^2-m_a^2)(M_\pi^2+m_a^2)\right]\nonumber\\[1ex]&\hphantom{=}+
\frac{M_\pi^2\Delta\Omega}{2F^2f_a^2(M_K^2-M_\pi^2)}
\left\{
\frac{3M_\pi^2\Delta\Omega}{8(M_K^2-M_\pi^2)}
+
\dfrac{m_a^2}{M_\pi^2-m_a^2}[M_\pi^2(c_u-c_d)+\Delta\Omega]
\right\}\ .
\end{align}
An even more simplified result appears if we compute this for the $SU(2)$ amplitudes, with the sum now being
\begin{align}
\sum_{\pi\pi\to\pi a}\left|\mathcal{M}_{SU(2)}\right|^2 = \frac{M_\pi^4(c_u-c_d+\tilde{\epsilon})^2}{4F^2f_a^2(M_\pi^2-m_a^2)^2}\left[s^2+t^2+u^2-(3M_\pi^2-m_a^2)(M_\pi^2+m_a^2)\right]\ ,
\end{align}
with $\tilde{\varepsilon}=\Delta/M_\pi^2$. Notice that this result matches that of ref.~\cite{DiLuzio:2023} in the $m_a\to0$ limit, identifying their effective axion-pion coupling, $C_{a\pi}$, as $C_{a\pi}=\tfrac13(\tilde\epsilon+c_u-c_d)$.

\subsubsection  {
Axion production in kaon scattering processes
}
\label{subsubsec:Kpi}

In this section, we will offer a simplification of the $KK\to\pi a$ scattering processes in the $SU(3)$ limits. Like the $\pi\pi\to\pi a$ processes, these scatterings have cosmological relevance \cite{Badziak:2024,Notari:2022ffe}. In this case, even though kaons are not as light as pions and, therefore, their impact at the end of the cooling process of the early Universe is not as strong, $KK\to \pi a$ processes present less isospin suppression than their pion counterparts and can also be relevant for temperatures where kaon production is not favored.

For the sake of simplicity, we will start by focusing on the $K^+K^-\to\pi^0a$, and subsequently describe how this relates to other processes, either related by crossing or isospin symmetry. In the complete theory, we may use the relations between the coefficients presented in appendix \ref{appendix:1ALP_kaons} to write the amplitude as
\begin{align}
\mathcal{M}  = c_{s_4}^P\gamma_{aP}+c_{s_3}-&\left[c_\text{A}^{a\pi}(3s-3M_\pi^2-m_a^2)\right.\nonumber\\&\hphantom{=}\left.+2c_\text{D}^{a\pi;P}\gamma_{aP}(3s-2M_{K^+}^2\!-m_a^2-M_\pi^2)\right]\dfrac{1}{4Ff_a}\ .
\end{align}

Using the $SU(3)$ limits of the coefficients presented in appendix \ref{appendix:1ALP_kaons}, we can write the amplitude for general couplings and masses as
\begin{align}
\mathcal{M} & = \dfrac{\kappa}{Ff_a}\left(1-\dfrac{\epsilon}{\sqrt3}\right)+\dfrac{1}{6F^2}\left[M_\pi^2+M_K^2+\dfrac{7}{\sqrt3}(M_\pi^2-M_K^2)\epsilon\right]\gamma_{a\pi}^{SU(3)}\nonumber\\
&\hphantom{=}+\dfrac{1}{6\sqrt3F^2}\left[M_\pi^2-M_K^2-\dfrac{1}{\sqrt3}(M_\pi^2-7M_K^2)\epsilon\right]\gamma_{a\eta}^{SU(3)}
\nonumber\\
&\hphantom{=}-
\dfrac{\bar{c}_s-\bar{c}_u}{12Ff_a}(1+\sqrt3\epsilon)(3s-3M_\pi^2-m_a^2)\nonumber\\&\hphantom{=}
+\dfrac{1}{12F^2}
\left[(1+\sqrt3\epsilon)\gamma_{a\pi}^{SU(3)}+\sqrt3(1+\sqrt3\epsilon)\gamma_{a\eta}^SU(3)\right](3s-2M_K^2-M_\pi^2-m_a^2)
\ ,
\end{align}
where $\gamma_{a\pi(a\eta)}^{SU(3)}$ are the $SU(3)$ limits of the effective mixing angles, as defined in eq.~\eqref{eq:angles_su3}

A much more manageable amplitude can be obtained if we consider the case of a massive axion ($m_a\neq0$) without derivative couplings ($c_q=0$)\footnote{This case is well-motivated to analyze because $\pi\pi\to\pi a$ amplitudes will be suppressed by isospin breaking in the quark masses and, therefore, ALP production via kaon cattering can be even relevant for a longer time even with Boltzmann suppression-}. In this case, the $K^+K^-\to\pi^0a$ amplitude in the $SU(3)$ limit is just
\begin{align}
\mathcal{M} &= \frac{1}{24F f_a}\left\{4M_K^2+\frac{\left(M_{88}^2-M_\pi^2\right)\left(3s-4M_K^2\right)}{M_{88}^2-m_a^2}
+\Delta\, s\left[\frac{3}{M_\pi^2-m_a^2}+\frac{2}{M_{88}^2-m_a^2}\right] \right.\nonumber\\
&\hphantom{=} \left.-\frac{\Delta}{M_K^2-M_\pi^2}\left[3M_K^2-\frac{2M_\pi^2\left(M_\pi^2-m_a^2\right)}{M_{88}^2-m_a^2}\right]\right\}\ .\label{eq:amp_chargedKaons_su3}
\end{align}
Indeed, the $c_q=0$ case is specially simple for the $K\bar{K}\to\pi^0a$ processes. Since the only source of isospin breaking is in $m_u\neq m_d$, relating the neutral kaon processes to the charged ones is straight-forward. Naming $\mathcal{M}_{\pm}$ ($\mathcal{M}_0$) the $K^+K^-(K^0\bar{K}^0)\to\pi^0a$ amplitude in this limit, we can write
\begin{align}
\mathcal{M}_{\pm} = a_0+a_1\Delta\,\,\Rightarrow\,\,\mathcal{M}_0 = -a_0+a_1\Delta
\end{align}

Regarding the process $K^+\bar{K}^0\to\pi^+a$, the $SU(3)$ amplitude in the $c_q=0$ case can also be compactly written as
\begin{align}
\mathcal{M} &= \frac{\sqrt{2}}{24F f_a}\left[4M_K^2+\frac{M_{88}^2-M_\pi^2}{M_{88}^2-m_a^2}\left(3s-4M_K^2\right)\right.\nonumber\\
&\hphantom{=}\left.
-\Delta\left(2t+s-2M_K^2-M_\pi^2-m_a^2\right)\left(\frac{3}{M_\pi^2-m_a^2}-\frac{1}{M_{88}^2-m_a^2}\right)\right]\ .\label{eq:mix_kaons_su3}
\end{align}

Finally, notice that these $KK\to\pi a$ amplitudes can be related to those of the $K\pi\to Ka$ processes. For the $K\bar{K}\to \pi^0a$ cases, the relation with the $K\pi^0\to Ka$ amplitude is direct, since the only necessary change is substituting $s\mapsto t=(p_{K_i}-p_{K_f})^2=(p_\pi-p_a)^2$. For the charged pion case, the $K^+\bar{K}^0\to\pi^+a$ scattering is related to four different $K\pi\to Ka$ processes, with two different crossing relations:
\begin{itemize}
\item $K^-\pi^+\to\bar{K}^0a$ and $K^+\pi^-\to K^0a$: these amplitudes are equal, and can be obtained from that of eq.~\eqref{eq:mix_kaons_su3} by substituting $s\mapsto t'=(p_\pi-p_a)^2$ and $t\mapsto s'=(p_{K_i}+p_\pi)^2$.
\item $K^0\pi^+\to K^+a$ and $\bar{K}^0\pi^-\to K^-a$: these two are also equal, and can be obtained from eq.~\eqref{eq:mix_kaons_su3} by mapping $s\mapsto t'=(p_\pi-p_a)^2$ and $t\mapsto u'=(p_{K_i}-p_a)^2=2M_K^2+M_\pi^2+m_a^2-s'-t'$.
\end{itemize}
Using the results in eqs.~\eqref{eq:amp_chargedKaons_su3} and \eqref{eq:mix_kaons_su3}, and the crossing relations just mentioned, we can construct the eight physical $K\pi\to Ka$ amplitudes in the $c_q=0$ limit, keeping $m_a$ finite. We may write the sum over all squared amplitudes of these processes in a compact way,
\begin{align}
\sum_{K\pi\to Ka}\left|\mathcal{M}\right|^2 & = 
\dfrac{3}{16F^2f_a^2}f_1^2+\left(\dfrac{\Delta}{M_\pi^2-m_a^2}\right)^2\frac{[f_2^2+2(s-u)^2f_3^2]}{16F^2 f_a^2}\ ,
 \\
f_1 & = t+\frac{M_\pi^2-m_a^2}{3(M_{88}^2-m_a^2)}(4M_K^2-3t)\ , \\
f_2 & = t+\frac{M_\pi^2-m_a^2}{3(M_{88}^2-m_a^2)}\left[2t-\frac{3M_K^2(M_{88}^2-m_a^2)-2M_\pi^2(M_\pi^2-m_a^2)}{M_K^2-M_\pi^2}\right]\ ,\\
f_3 & = 1-\frac{M_\pi^2-m_a^2}{3(M_{88}^2-m_a^2)}\ ,
\end{align}
with $s=(p_{K_i}+p_\pi)^2$, $t=(p_\pi-p_a)^2$ and $u=2M_K^2+M_\pi^2+m_a^2-s-t$. Taking the $m_a\to 0$ and $M_\pi\to 0$ limits (while keeping $\tilde{\epsilon}=\Delta/M_\pi^2$ finite) we can reproduce the known result from ref.~\cite{Notari:2022ffe} regarding axion production in $K\pi$ scattering:
\begin{align}
\lim_{m_a,M_\pi\to0}\left(\sum_{K\pi\to Ka}\left|\mathcal{M}\right|^2\right) = \dfrac{t^2}{16F^2f_a^2}(3+\tilde{\epsilon}^2)+\dfrac{(2s+t-2M_K^2)^2}{8F^2f_a^2}\tilde{\epsilon}^2\ .
\end{align}

\section  {Conclusions}
\label{sec:conclusions}

In this work, we have studied the interaction between ALPs and the lightest pseudoscalar mesons, considering the most general ALP model using leading order, large-$N_c$ chiral perturbation theory. Starting from the most general scenario, we have obteained the $a$-$\pi^0$-$\eta$-$\eta^\prime$ mixing equations, obtaining their mixing angles and the ALP mass at $\mathcal{O}(F^2/f_a^2)$ and leading order in isospin breaking. Among other results, we have shown that any ALP state with $m_0=0$ has a physical mass identical to that of a QCD axion.

Our main result is the parameterization of all the four-body amplitudes involving pseudoscalar mesons and one to four ALPs, with the explicit coefficients collected in appendix~\ref{appendix:coefficients} and provided in the Mathematica notebook available as an ancillary file. To the best of our knowledge, it is the first time that such a comprehensive study has been performed. The proposed parameterizations are general and comprehensive, since they allow an easy identification of how each external current operator or mixing angle affects the amplitude. Several simplifications have been applied to the amplitudes, the main of them being that, since derivative interactions enter only through commutators, the amplitudes with only ALPs and $\pi^0,\,\eta,\,\eta^\prime$ mesons do not depend on the kinematics at this order.

As a first application, we have studied ALP decays $a\to X$, with $X=\gamma\gamma,\,\ell^+\ell^-,\,3\pi$. Including the $a\to3\pi$ decay allows us to compute decays for axion masses up to $m_a\lesssim822$~MeV, which is the $a\to\pi\pi\eta$ threshold. Finding that the narrow width approximation is justified for sensible ALP couplings, we have then computed the virtual ALP contributions to $\eta^{(\prime)}\to\pi\pi X$, for the same family of final states $X$. For the studied mass range, and $\mathcal{O}(1)$ couplings, most ALP contributions to the $\eta$ ($\eta^\prime$) branching ratios are about $10^{-7}$ ($10^{-9}$) or below for $f_a=1$~TeV, with this contribution scaling as $1/f_a^2$. We have also shown the relevance of a consistent isospin breaking treatment in these calculations, given that the $a\to3\pi$ mode has zero width at $\mathcal{O}(\epsilon)$ unless $c_u\neq c_d$.

We have also obtained compact expressions for ALP production or annihilation in pion and kaon scattering when the $\eta^\prime$ is considered to be very heavy, and when the strange quark is integrated out as well. We found that, in any of the $\pi\pi\to\pi a$ scattering modes, the $SU(2)$ amplitude is proportional to $c_u-c_d+\Delta/M_\pi^2$, with $\Delta = B_0(m_d-m_u)$, and the $\pi^0\pi^0\to\pi^0a$ amplitude is identically 0 for massless ALPs. This behavior is corrected in the $SU(3)$ theory where $m_s$ is finite, because there is an isospin breaking contribution that survives for $m_a\to0$ and dominates this channel for sufficiently light ALPs. In contrast, the processes with kaons do not require isospin breaking and may compete with the pion ones despite their Boltzmann suppression. We have provided the $SU(3)$ limits of several kaon scattering amplitudes, focusing on the case of massive ALPs with $c_q=0$, a case where the QCD axion is easily recovered. These expressions can be used as input for the thermal production of massive ALPs in the early Universe.

Our results are limited by the linear treatment of the mixing, which fails when the ALP is nearly degenerate with the neutral mesons, as the explicit expressions of the mixing angles show. Studying only the leading order Lagrangian of large-$N_c$ $\chi$PT is also a limiting factor, and next-to-leading order calculations should be done in the future, apart from including rescattering effects, which are known to be relevant in pion final states. Our results constitute a starting point of the systematic analysis of ALP-meson scattering and decay amplitudes, and doing analysis beyond leading order is the natural next step towards precise predictions for meson factories and cosmology.


\acknowledgments
N.~D-G.~acknowledges support from the Spanish Ministry of Science, Innovation and Universities through the FPU programme (FPU23/03545).
The work of N.~D-G.~and R.~E.~is supported by 
the Ministerio de Ciencia, Innovación y Universidades (MICIU) under Grant No.~PID2023–146142NB-I00,
and by the Departament de Recerca i Universitats from Generalitat de Catalunya to the Grup de Recerca 
``Grup de Física Teòrica UAB/IFAE'' (Codi: 2025 SGR 01317).
The work of P.~S-P.~is supported by MICIU under Grant No.~PID2023-147072NB-I00 and by Junta de Andalucía FQM225.
This publication is part of grant CEX2024-001441-S, funded by MICIU/AEI/10.13039/501100011033/.
IFAE is partially funded by the CERCA program of the Generalitat de Catalunya. 
R.~E.~is Serra H\'{u}nter Fellow.


\appendix

\section{Large-$N_c$ $\chi$PT}
\label{largeNcChPT}
Large-$N_c$ Chiral Perturbation Theory ($\chi$PT)
is the low-energy effective field theory of QCD in the limit of large number of colours ($N_c$) \cite{Kaiser:2000gs}.
This theory allows for an explicit and complete inclusion of the $\eta^\prime$ meson and its effects in an effective-Lagrangian framework.
When $N_c\to\infty$, the $U(1)_A$ anomaly is absent and the pseudoscalar singlet $\eta_0$
becomes the ninth Goldstone boson associated with the spontaneous symmetry breaking of $U(3)_L\times U(3)_R\to U(3)_V$.
In this way, it extends the original and more popular $SU(3)_V$ $\chi$PT~\cite{Gasser:1984gg}.
Both chiral and large-$N_c$ corrections are treated perturbatively.
In practice, large-$N_c$ $\chi$PT is based on a simultaneous expansion in powers of $p^2\sim m_q\sim 1/N_c\sim\delta$,
$\mathcal{L}_{\rm eff}=\mathcal{L}^{(0)}+\mathcal{L}^{(1)}+\mathcal{L}^{(2)}+\cdots$,
whose leading-order contribution is given by
\begin{equation}
    \label{largeNcChPTLag}
    \mathcal{L}^{(0)}=\frac{F^2}{4}\langle\partial_\mu U^\dagger\partial^\mu U+U^\dagger\chi+\chi^\dagger U\rangle
    -\frac{1}{2}M_0^2\eta_0^2\ ,
\end{equation}
where $U(\phi)=\exp\left(i\sqrt{2}\Phi/F\right)$,
$\Phi$ is the $3\times 3$ matrix of the nonet of pseudo-Goldstone bosons defined as
\begin{equation}
    \Phi=
    \left(
    \begin{array}{ccc}
    \frac{\pi_3}{\sqrt 2}+\frac{\eta_8}{\sqrt 6}+\frac{\eta_0}{\sqrt 3} & \pi^+ & K^+\\[1ex]
    \pi^- & -\frac{\pi_3}{\sqrt 2}+\frac{\eta_8}{\sqrt 6}+\frac{\eta_0}{\sqrt 3} & K^0\\[1ex]
    K^- & \bar K^0 & -\frac{2\eta_8}{\sqrt 6}+\frac{\eta_0}{\sqrt 3}\\[1ex]
    \end{array}
    \right)\ ,
\end{equation}
$F$ is the pion decay constant in the chiral limit (at this order, $F=F_\pi\simeq 92.4\ \mbox{MeV}$)\footnote{
At LO, $F$ coincides with both octet and singlet decay constants.},
$\chi=2B_0\mathcal{M}$, with $B_0$ a low-energy constant related to the quark condensate 
and $\mathcal{M}=\mbox{diag}(m_u,m_d,m_s)$ containing the light quark masses,
and $M_0$ is the $U(1)_A$ anomaly contribution to the $\eta_0$ mass.

\section{Quark-hadron duality of the external sources}
\label{externalsources}
In this Appendix, the technique of the external sources is used to hadronise
the axial-vector, scalar and pseudoscalar currents from the initial elementary Lagrangian
in terms of quark bilinears to the final composite one in terms of hadrons
(the nonet of pseudoscalar mesons, in particular).

\subsection{Hadronic axial-vector current}
\label{hadronicamu}
To hadronise the quark axial-vector current coupled to the axion shown in eq.~(\ref{elementaryLeff}),
it is conventional to identify the axion as an external pseudoscalar field coupled to this current.
At the quark level, the extended version of the QCD Lagrangian incorporating hermitian external sources is
\begin{equation}
    \label{LagQCDext}
    \mathcal{L}_{\rm QCD}^{\rm ext}=\mathcal{L}_{\rm QCD}^0+\bar q\gamma^\mu (v_\mu+\gamma_5 a_\mu)q-\bar q(s-i\gamma_5 p)q\ ,
\end{equation}
where $v_\mu$, $a_\mu$, $s$, and $p$ are the corresponding vector, axial-vector, scalar, and pseudoscalar external fields.
$\mathcal{L}_{\rm QCD}^0$ is the QCD Lagrangian in absence of any of these external fields\footnote{
When $s=\mathcal{M}$, $p=0$ and $v_\mu=a_\mu=0$, but incorporating explicitly the $\theta$-term,
$\mathcal{L}_{\rm QCD}^0$ becomes the standard QCD Lagrangian
$\mathcal{L}_{\rm QCD}=
-\frac{1}{4}G_{\mu\nu}^a G^{a\mu\nu} +\bar q(i\gamma^\mu D_\mu -\mathcal{M})q+\frac{\alpha_s}{8\pi}\bar\theta G_{\mu\nu}^a\tilde G^{a\mu\nu}$.}.
When comparing the coupling of the quark axial-vector current in Lagrangians~\eqref{LagQCDext} and~\eqref{elementaryLeff},
once the ALP-gluon coupling is eliminated through eq.~\eqref{chiralrotation}, one immediately identifies
\begin{equation}
    \label{amu}
    a_\mu=-\frac{\partial_\mu a}{2f_a}\bar c_q\ .
\end{equation}
At the hadronic level, the incorporation of external sources is straightforward:
the large-$N_c$ $\chi$PT Lagrangian of eq.~(\ref{largeNcChPTLag}), so far including the particular scalar source $\chi=2B_0\mathcal{M}$,
is promoted to
\begin{equation}
    \label{largeNcChPTLagext}
    \mathcal{L}^{(0)}_{\rm ext}=\frac{F^2}{4}\langle D_\mu U^\dagger D^\mu U+U^\dagger\chi+\chi^\dagger U\rangle
    -\frac{1}{2}M_0^2\eta_0^2\ ,
\end{equation}
where $D_\mu U=\partial_\mu U-ir_\mu U+iU\ell_\mu$
and $\chi=2B_0(s+ip)$ includes now a general scalar source.
The right(left) external sources are defined in terms of the vector and axial-vector ones as $r_\mu(\ell_\mu)=v_\mu\pm a_\mu$
and hence $D_\mu U=\partial_\mu U-i([v_\mu,U]+\{a_\mu,U\})$.
With these definitions and the identification (\ref{amu}), it is found that
\begin{equation}
    \label{Dmu}
    D_\mu U=\partial_\mu U+i\frac{\partial_\mu a}{2f_a}\{\bar c_q,U\}\ ,
\end{equation}
and thus
\begin{align}
    \label{TrDmuDmu}
    \frac{F^2}{4}\langle D_\mu U^\dagger D^\mu U\rangle&=
    \frac{F^2}{4}\langle\partial_\mu U^\dagger\partial^\mu U\rangle
    -i\frac{F^2}{4f_a}\partial_\mu a\langle\bar c_q(U^\dagger\partial^\mu U-U\partial^\mu U^\dagger)\rangle\nonumber\\[1ex]
    &\phantom{=}+\frac{F^2}{8f_a^2}\partial_\mu a\partial^\mu a\langle\bar c_q(\bar c_q+U^\dagger\bar c_q U)\rangle\ ,
\end{align}
where the last two terms are those appearing in eq.~(\ref{hadronicLeff}) as a result of the hadronisation of the quark axial-vector current.

\subsection{Hadronic scalar and pseudoscalar currents}
\label{hadronicsip}
As a consequence of the chiral rotation in eq.~(\ref{chiralrotation}),
besides the shift in the ALP-quark couplings from $c_q$ to $\bar c_q=c_q+\kappa_q$,
there is a second effect that is the modification of the quark mass term in the QCD Lagrangian from $-\bar q\mathcal{M}q$ to
\begin{equation}
    \label{MtohatMa}
    -\bar q\exp\left(i\frac{a\kappa_q}{2f_a}\gamma_5\right)\mathcal{M}\exp\left(i\frac{a\kappa_q}{2f_a}\gamma_5\right)q
    =-\bar q\mathcal{M}\left[\cos\left(\frac{a\kappa_q}{f_a}\right)+i\sin\left(\frac{a\kappa_q}{f_a}\right)\gamma_5\right]q\ ,
\end{equation}
where $[\kappa_q,\mathcal{M}]=0$ has been used.
The above equality allows identifying the modified scalar and pseudoscalar external sources in the notation of eq.~(\ref{LagQCDext})
as $s=\mathcal{M}\cos (a\kappa_q/f_a)$ and $p=-\mathcal{M}\sin(a\kappa_q/f_a)$, respectively.
Therefore, at the hadronic level $\chi$ is promoted to
\begin{equation}
    \label{chitohatchia}
    \hat\chi(a)=2B_0\mathcal{M}\left[\cos\left(\frac{a\kappa_q}{f_a}\right)-i\sin\left(\frac{a\kappa_q}{f_a}\right)\right]
    =\exp\left(-i\frac{a\kappa_q}{2f_a}\right)\chi\exp\left(-i\frac{a\kappa_q}{2f_a}\right)\ ,
\end{equation}
where the last equality is that of eq.~(\ref{chia}). Note in this respect that we follow the conventions in ref.~\cite{Scherer:2012xha}, which defines the mass term as $\bar{q}_R\mathcal{M}q_L + \bar{q}_L\mathcal{M}^{\dagger}q_R$, fixing thereby the sign of the phase.

\section{The diagonalization procedure}
\label{diagonalization}
The diagonalization procedure associated to the ALP-meson mixing starts with the identification
of the $\mathcal{K}$ and $\mathcal{M}^2$ matrices in eq.~(\ref{KM2Lag}),
which are obtained from the terms of the Lagrangian (\ref{hadronicLeff}) containing two fields. 
In the following, we restrict to linear IB effects, neglecting quadratic corrections.
These symmetric matrices are parameterized as 
\begin{equation}
    \label{KM2matrices}
    \mathcal{K}=
    \left(
    \begin{array}{cccc}
    1+k_{aa} & k_{a3} & k_{a8} & k_{a0} \\
     & 1 & 0 & 0 \\
     & & 1 & 0 \\
     & & & 1
    \end{array}
    \right)
    \quad\mbox{and}
    \quad
    \mathcal{M}^2=
    \left(
    \begin{array}{cccc}
    M_{aa}^2 & M_{a3}^2 & M_{a8}^2 & M_{a0}^2 \\
     & M_{33}^2 & M_{38}^2 & M_{30}^2 \\
     & & M_{88}^2 & M_{80}^2 \\
     & & & M_{00}^2
    \end{array}
    \right)\ ,
\end{equation}
where the kinetic elements are defined as
\begin{equation}
\label{kaPelements}
\begin{aligned}
&k_{aa}=\frac{F^2}{2f_a^2}(\bar c_u^2+\bar c_d^2+\bar c_s^2)\ ,\quad
k_{a3}=\frac{F}{2f_a}(\bar c_u-\bar c_d)\ ,\\[1ex]
&k_{a8}=\frac{F}{2\sqrt{3}f_a}(\bar c_u+\bar c_d-2\bar c_s)\ ,\quad
k_{a0}=\frac{F}{\sqrt{6}f_a}(\bar c_u+\bar c_d+\bar c_s)\ ,
\end{aligned}
\end{equation}
and the mass-squared elements as
\begin{align}
    &M_{aa}^2=m_0^2+\frac{F^2}{f_a^2}\frac{B_0 m_u m_d m_s}{m_u m_d+m_u m_s+m_d m_s}\ ,\
    M_{33}^2=2B_0\hat m\nonumber\ ,\\[1ex]
    &M_{88}^2=\frac{2B_0}{3}(\hat m+2m_s)\ ,\ 
    M_{00}^2=M_0^2+\frac{2B_0}{3}(2\hat m+m_s)\nonumber\ ,\\[1ex]
    &M_{a3}^2=0\ ,\ M_{a8}^2=0\ ,\ 
    M_{a0}^2=\frac{\sqrt{6}F}{f_a}\frac{B_0 m_u m_d m_s}{m_u m_d+m_u m_s+m_d m_s}\label{MaPelements}\ ,\\[1ex]
    &M_{38}^2=-\frac{4B_0}{3}(m_s-\hat m)\epsilon\ ,\
    M_{30}^2=-\frac{4\sqrt{2}}{3}B_0(m_s-\hat m)\epsilon\nonumber\ ,\\[1ex]
    &M_{80}^2=-\frac{2\sqrt{2}}{3}B_0(m_s-\hat m)\nonumber\ ,
\end{align}
with $\hat m=(m_u+m_d)/2$ and the IB 
parameter
\begin{equation}
\label{epsilon}
    \tan 2\epsilon=\frac{\sqrt{3}}{2}\frac{m_d-m_u}{m_s-\hat m}
    \quad\Longrightarrow\quad
    \epsilon\equiv\frac{\sqrt{3}}{4}\frac{m_d-m_u}{m_s-\hat m}\ ,
\end{equation}
in first approximation.

The procedure continues with the expression of the Lagrangian parameters
$B_0m_{u/d/s}$ in terms of the averaged pion and kaon masses\footnote{
Instead of the averaged pion and kaon masses,
the physical masses of $\eta$ and $\eta^\prime$,
\[
M_{\eta^{(\prime)}}^2=M_\pi^2+\frac{4}{3}(M_K^2-M_\pi^2)
\left[1\pm\frac{1}{\sqrt{2}}\tan\theta_{\eta\eta^\prime}(\cot\theta_{\eta\eta^\prime})\right]\ ,
\]
can be used at the same order, if convenient or preferred.
},
$M_\pi^2=(M_{\pi^\pm}^2+M_{\pi^0}^2)/2$ and $M_K^2=(M_{K^\pm}^2+M_{K^0}^2)/2$, 
by means of the following equalities, valid at LO in the chiral expansion, \begin{align}
    \label{B0mqtoM2phys}
    &B_0 m_{d/u}=\frac{1}{2}\left[M_\pi^2\pm\frac{4}{\sqrt{3}}(M_K^2-M_\pi^2)\epsilon\right]
    \ \Longrightarrow\ 2B_0\hat m=M_\pi^2\ ,\quad
    B_0 m_s=M_K^2-M_\pi^2/2\ ,
\end{align}
which imply that the useful parameter $\kappa=B_0/\langle\mathcal{M}^{-1}\rangle$ is
\begin{equation}
\label{kappa}
\kappa\equiv\frac{B_0 m_u m_d m_s}{m_u m_d+m_u m_s+m_d m_s}=
\frac{M_\pi^2}{4}\frac{M_K^2-M_\pi^2/2}{M_K^2-M_\pi^2/4}+\mathcal{O}(\epsilon^2)\ .   
\end{equation}
Using these equalities, the mass squared elements are rewritten as
\begin{equation}
    \label{M2baretophys}
    \begin{aligned}
    &M_{aa}^2=m_0^2+\frac{F_\pi^2 M_\pi^2}{4f_a^2}\frac{M_K^2-M_\pi^2/2}{M_K^2-M_\pi^2/4}\ ,\
    M_{33}^2=M_\pi^2\ ,\\[1ex]
    &M_{88}^2=\frac{1}{3}(4M_K^2-M_\pi^2)\ ,\ 
    M_{00}^2=M_0^2+\frac{1}{3}(2M_K^2+M_\pi^2)\ ,\\[1ex]
    &M_{a0}^2=\sqrt{\frac{3}{2}}\frac{F_\pi M_\pi^2}{2f_a}
    \frac{M_K^2-M_\pi^2/2}{M_K^2-M_\pi^2/4}\ ,\\[1ex]
    &M_{38}^2=-\frac{4}{3}(M_K^2-M_\pi^2)\epsilon\ ,\
    M_{30}^2=-\frac{4\sqrt{2}}{3}(M_K^2-M_\pi^2)\epsilon\ ,\\[1ex]
    &M_{80}^2=-\frac{2\sqrt{2}}{3}(M_K^2-M_\pi^2)\ ,
    \end{aligned}
\end{equation}
where the equality $F=F_\pi$, also valid at this order, has been used.

Finally, one can express the generic ALP mass $m_0$ and the axial anomaly contribution to the singlet mass $M_0$ as
\begin{align}
    m_0^2 &=m_a^2 +\mathcal{O}\left(\frac{F^2}{f_a^2}\right)\ , \\
    M_0^2 &=M_\eta^2+M_{\eta^\prime}^2-2M_K^2=
    \frac{2}{3}(M_K^2-M_\pi^2)(1-2\sqrt{2}\cot 2\theta_{\eta\eta^\prime}) + \mathcal{O}\left(\epsilon^2, \frac{F^2}{f_a^2}\right)\ ,
\end{align}
respectively.
The trivial result $M_\pi^2=M_{\pi^0}^2$ is also found. Regarding the predicted mass of the $\eta$ and $\eta^\prime$ mesons, the LO diagonalization finds them to be
\begin{align}
M_{\eta/\eta^\prime}^2 = M_K^2+\dfrac12M_0^2\mp\dfrac16\sqrt{36(M_K^2-M_\pi^2)^2-12(M_K^2-M_\pi^2)M_0^2+9M_0^4}\ .
\label{eq:masses_eta_etaprime}
\end{align}

As anticipated in section \ref{ALPmixing},
the different entries of the mass matrix $\mathcal{M}^2$ in the second of eqs.~(\ref{changemattophys})
are
\begin{align}
    &M_{aa}^2=m_a^2\ ,\
    M_{33}^2=M_{\pi^0}^2\ ,\\[1ex]
    &M_{88}^2=M_\eta^2\cos^2\theta_{\eta\eta^\prime}+M_{\eta^\prime}^2\sin^2\theta_{\eta\eta^\prime}\ ,\
    M_{00}^2=M_\eta^2\sin^2\theta_{\eta\eta^\prime}+M_{\eta^\prime}^2\cos^2\theta_{\eta\eta^\prime}\ ,\\[1ex]
    \label{eq:Ma3_mass}
    &M_{a3}^2=-\theta_{a\pi}(M_{\pi^0}^2-m_a^2)+\frac{k_{a3}}{2}(M_{\pi^0}^2+m_a^2)\nonumber\\
    &\phantom{=}+\theta_{a\eta}\theta_{\pi\eta}(M_\eta^2-m_a^2)
    +\theta_{a\eta^\prime}\theta_{\pi\eta^\prime}(M_{\eta^\prime}^2-m_a^2)\nonumber\\
    &\phantom{=}-\dfrac{k_{a8}}{2}
    \left[\cos\theta_{\eta\eta^\prime}\theta_{\pi\eta}(M_\eta^2-M_{\pi^0}^2)
    +\sin\theta_{\eta\eta^\prime}\theta_{\pi\eta^\prime}(M_{\eta^\prime}^2-M_{\pi^0}^2)\right]\nonumber\\
    &\phantom{=}-\dfrac{k_{a0}}{2}
    \left[-\sin\theta_{\eta\eta^\prime}\theta_{\pi\eta}(M_\eta^2-M_{\pi^0}^2)
    +\cos\theta_{\eta\eta^\prime}\theta_{\pi\eta^\prime}(M_{\eta^\prime}^2-M_{\pi^0}^2)\right]\ ,\\[1ex]
    \label{eq:Ma8_mass}
    &M_{a8}^2=-\theta_{a\eta}(M_\eta^2-m_a^2)\cos\theta_{\eta\eta^\prime}
    -\theta_{a\eta^\prime}(M_{\eta^\prime}^2-m_a^2)\sin\theta_{\eta\eta^\prime}\nonumber\\
    &\phantom{=}+\frac{k_{a8}}{2}(M_\eta^2\cos^2\theta_{\eta\eta^\prime}+M_{\eta^\prime}^2\sin^2\theta_{\eta\eta^\prime}+m_a^2)
    +\frac{k_{a0}}{4}\sin 2\theta_{\eta\eta^\prime}(M_{\eta^\prime}^2-M_\eta^2)\nonumber\\
    &\phantom{=}-\theta_{a\pi}(M_{\pi^0}^2-m_a^2)
    (\cos\theta_{\eta\eta^\prime}\theta_{\pi\eta}+\sin\theta_{\eta\eta^\prime}\theta_{\pi\eta^\prime})\nonumber\\
    &\phantom{=}
    -\frac{k_{a3}}{2}\left[\ct\pieta(M_\eta^2-M_{\pi^0}^2)+\stt\pietap(M_{\eta^\prime}^2-M_{\pi^0}^2)\right]\ ,\\[1ex]
    \label{eq:Ma0_mass}
    &M_{a0}^2=\theta_{a\eta}(M_\eta^2-m_a^2)\sin\theta_{\eta\eta^\prime}
    -\theta_{a\eta^\prime}(M_{\eta^\prime}^2-m_a^2)\cos\theta_{\eta\eta^\prime}\nonumber\\
    &\phantom{=}+\frac{k_{a0}}{2}(M_\eta^2\sin^2\theta_{\eta\eta^\prime}+M_{\eta^\prime}^2\cos^2\theta_{\eta\eta^\prime}+m_a^2)
    +\frac{k_{a8}}{4}\sin 2\theta_{\eta\eta^\prime}(M_{\eta^\prime}^2-M_\eta^2)\nonumber\\
    &\phantom{=}-\theta_{a\pi}(M_{\pi^0}^2-m_a^2)
    (-\sin\theta_{\eta\eta^\prime}\theta_{\pi\eta}+\cos\theta_{\eta\eta^\prime}\theta_{\pi\eta^\prime})\nonumber\\
    &\phantom{=}
    -\frac{k_{a3}}{2}\left[-\stt\pieta(M_\eta^2-M_{\pi^0}^2)+\ct\pietap(M_{\eta^\prime}^2-M_{\pi^0}^2)\right]\ ,\\[1ex]
    \label{eq:M38_mass}
    &M_{38}^2=-\theta_{\pi\eta}(M_\eta^2-M_{\pi^0}^2)\cos\theta_{\eta\eta^\prime}
    -\theta_{\pi\eta^\prime}(M_{\eta^\prime}^2-M_{\pi^0}^2)\sin\theta_{\eta\eta^\prime}\ ,\\[1ex]
    \label{eq:M30_mass}
    &M_{30}^2=\theta_{\pi\eta}(M_\eta^2-M_{\pi^0}^2)\sin\theta_{\eta\eta^\prime}
    -\theta_{\pi\eta^\prime}(M_{\eta^\prime}^2-M_{\pi^0}^2)\cos\theta_{\eta\eta^\prime}\ ,\\[1ex]
    \label{eq:M80_mass}
    &M_{80}^2=\frac{1}{2}\sin 2\theta_{\eta\eta^\prime}(M_{\eta^\prime}^2-M_\eta^2)\ .
\end{align}

From the comparison of the non-diagonal elements above,
the axion-meson and meson-meson mixing angles shown
in eqs.~(\ref{apimixangle})--(\ref{aetapmixangle}) are obtained.
As seen in those equations, the axion-meson mixing angles depend on the axion-quark couplings.
Therefore, they can be used to invert this dependence and write the couplings in terms of the mixing angles.
This yields
\begin{equation}
    \label{cqvalues}
    \bar c_{u,d}=\frac{f_a}{F_\pi}\left[\frac{1}{\sqrt{3}}(k_{a8}+\sqrt{2}k_{a0})\pm k_{a3}\right]\ ,
    \quad
    \bar c_s=-\sqrt{\frac{2}{3}}\frac{f_a}{F_\pi}(\sqrt{2}k_{a8}-k_{a0})\ ,
\end{equation}
where
\begin{align}
\label{ka3}
\frac{k_{a3}}{2}&=\theta_{a\pi}\frac{M_\pi^2-m_a^2}{M_\pi^2+m_a^2}
-\theta_{a\eta}\theta_{\pi\eta}\dfrac{M_\eta^2-m_a^2}{M_\eta^2+m_a^2}
-\theta_{a\eta^\prime}\theta_{\pi\eta^\prime}\dfrac{M_{\eta^\prime}^2-m_a^2}{M_{\eta^\prime}^2+m_a^2}
\nonumber\\&\hphantom{=}
-\dfrac{F}{f_a}\dfrac{\sqrt6\kappa}{M_\pi^2+m_a^2}\left[
\stt\theta_{\pi\eta}\dfrac{M_\eta^2-M_\pi^2}{M_\eta^2+m_a^2}
-\ct\theta_{\pi\eta^\prime}\dfrac{M_{\eta^\prime}^2-M_\pi^2}{M_{\eta^\prime}^2+m_a^2}
\right]
\ ,\\[1ex]
\label{ka8}
\frac{k_{a8}}{2}&=\theta_{a\eta}\frac{M_\eta^2-m_a^2}{M_\eta^2+m_a^2}\cos\theta_{\eta\eta^\prime}
+\theta_{a\eta^\prime}\frac{M_{\eta^\prime}^2-m_a^2}{M_{\eta^\prime}^2+m_a^2}
\sin\theta_{\eta\eta^\prime}\nonumber\\
&\phantom{=}
-\dfrac{\sqrt6F}{2f_a}\kappa
\frac{(M_{\eta^\prime}^2-M_\eta^2)\sin 2\theta_{\eta\eta^\prime}}
{(M_\eta^2+m_a^2)(M_{\eta^\prime}^2+m_a^2)}
+\theta_{a\pi}\dfrac{M_\pi^2-m_a^2}{M_\pi^2+m_a^2}(\ct\theta_{\pi\eta}+\stt\theta_{\pi\eta^\prime})
\ ,\\[1ex]
\label{ka1}
\frac{k_{a0}}{2}&=-\theta_{a\eta}\frac{M_\eta^2-m_a^2}{M_\eta^2+m_a^2}\sin\theta_{\eta\eta^\prime}
+\theta_{a\eta^\prime}\frac{M_{\eta^\prime}^2-m_a^2}{M_{\eta^\prime}^2+m_a^2}\cos\theta_{\eta\eta^\prime}\nonumber\\
&\phantom{=}
+\dfrac{\sqrt6F}{2f_a}\kappa
\frac{(M_{\eta^\prime}^2+M_\eta^2+2m_a^2)-(M_{\eta^\prime}^2-M_\eta^2)\cos 2\theta_{\eta\eta^\prime}}
{(M_\eta^2+m_a^2)(M_{\eta^\prime}^2+m_a^2)}
\nonumber\\&\hphantom{=}
-\theta_{a\pi}\dfrac{M_\pi^2-m_a^2}{M_\pi^2+m_a^2}(\stt\theta_{\pi\eta}-\ct\theta_{\pi\eta^\prime})
\ .
\end{align}
Inserting these results into eqs.~\eqref{eq:a0_field}-\eqref{eq:eta0_field},
the transformation from the initial mathematical states to the final physical ones is finally given by
\begin{align}
a_0 & =
a
-\left(\theta_{a\pi}\frac{2M_\pi^2}{M_\pi^2+m_a^2}
-\dfrac{\sqrt6F}{f_a}\dfrac{\kappa}{M_\pi^2+m_a^2}(\stt\theta_{\pi\eta}-\ct\theta_{\pi\eta^\prime})
\right)\pi^0\nonumber\\
&\phantom{=}-\left(\theta_{a\eta}\frac{2M_\eta^2}{M_\eta^2+m_a^2}-\dfrac{\sqrt6F}{f_a}\kappa
\frac{\sin\theta_{\eta\eta^\prime}}{M_\eta^2+m_a^2}\right)\eta\nonumber\\
&\phantom{=}-\left(\theta_{a\eta^\prime}\frac{2M_{\eta^\prime}^2}{M_{\eta^\prime}^2+m_a^2}+
\dfrac{\sqrt6F}{f_a}\kappa
\frac{\cos\theta_{\eta\eta^\prime}}{M_{\eta^\prime}^2+m_a^2}\right)\eta^\prime\ ,\\[1ex]
\pi_3 & = \pi^0-\theta_{\pi\eta}\eta-\theta_{\pi\eta^\prime}\eta^\prime+\gamma_{a\pi}a\ ,\\[1ex]
\eta_8 & =
\cos\theta_{\eta\eta^\prime}\eta
+\sin\theta_{\eta\eta^\prime}\eta^\prime
+(\cos\theta_{\eta\eta^\prime}\theta_{\pi\eta}+\sin\theta_{\eta\eta^\prime}\theta_{\pi\eta^\prime})\pi^0+\gamma_{a\eta}a\ ,\\[1ex]
\eta_0 & =
-\sin\theta_{\eta\eta^\prime}\eta
+\cos\theta_{\eta\eta^\prime}\eta^\prime
+(-\sin\theta_{\eta\eta^\prime}\theta_{\pi\eta}+\cos\theta_{\eta\eta^\prime}\theta_{\pi\eta^\prime})\pi^0+\gamma_{a\eta^\prime}a\ ,
\end{align}
where the explicit forms of the $\gamma_{aP}$ effective angles are
\begin{align}
\gamma_{a\pi} & = 
\theta_{a\pi}\frac{2m_a^2}{M_\pi^2+m_a^2}-
\theta_{a\eta}\theta_{\pi\eta}\frac{2m_a^2}{M_\eta^2+m_a^2}
-
\theta_{a\eta^\prime}\theta_{\pi\eta^\prime}\frac{2m_a^2}{M_{\eta^\prime}^2+m_a^2}
\nonumber\\&\hphantom{=}
+\dfrac{\sqrt6F}{f_a}\dfrac{\kappa}{M_\pi^2+m_a^2}\left[
\stt\theta_{\pi\eta}\dfrac{M_\eta^2-M_\pi^2}{M_\eta^2+m_a^2}
-\ct\theta_{\pi\eta^\prime}\dfrac{M_{\eta^\prime}^2-M_\pi^2}{M_{\eta^\prime}^2+m_a^2}
\right]\label{eq:gamma_api}
\ ,
\\[1ex]
\gamma_{a\eta} & =
\theta_{a\eta}\ct\dfrac{2m_a^2}{M_\eta^2+m_a^2}
+
\theta_{a\eta^\prime}\stt\dfrac{2m_a^2}{M_{\eta^\prime}^2+m_a^2}
\nonumber\\
&\phantom{=}
+\theta_{a\pi}(\ct\theta_{\pi\eta}+\stt\theta_{\pi\eta^\prime})\dfrac{2m_a^2}{M_\pi^2+m_a^2}+
\dfrac{\sqrt6F}{2f_a}\dfrac{\kappa(M_{\eta^\prime}^2-M_\eta^2)\sin2\theta_{\eta\eta^\prime}}{(M_\eta^2+m_a^2)(M_{\eta^\prime}^2+m_a^2)}\label{eq:gamma_aeta}\ ,\\[1ex]
\gamma_{a\eta^\prime} & = 
\theta_{a\eta^\prime}\ct\dfrac{2m_a^2}{M_{\eta^\prime}^2+m_a^2}-\theta_{a\eta}\stt\dfrac{2m_a^2}{M_{\eta}^2+m_a^2}
\nonumber\\
&\phantom{=}-\theta_{a\pi}(\stt\theta_{\pi\eta}-\ct\theta_{\pi\eta^\prime})\dfrac{2m_a^2}{M_\pi^2+m_a^2}
-\dfrac{\sqrt6F}{f_a}\dfrac{\kappa(M_{88}^2+m_a^2)}{(M_\eta^2+m_a^2)(M_{\eta^\prime}^2+m_a^2)}
\ .\label{eq:gamma_aetap}
\end{align}

\section{Isospin breaking in the ALP mass}
\label{appendix:ALPmass_IB}

In section \ref{ALPmass}, we presented a calculation of the physical axion mass after the mixing, at order $\mathcal{O}(F^2/f_a^2)$ and $\mathcal{O}(\epsilon)$. Here, we prove the fact that the linear IB contributions must be proportional to the bare mass, $m_0^2$. This fact becomes explicit from picking the necessary terms to construct $g_1$ in eqs.~\eqref{eq:first_param}-\eqref{eq:last_param}, but it can also be understood with a perturbative approach to the mixing terms. Remember that the mixing terms $M_{a0}^2,\,M_{80}^2,\,k_{a8}$ and $k_{a0}$ are all of order $\mathcal{O}(\epsilon^0)$. On the other hand, $M_{30}^2$ and $M_{38}^2$ are $\mathcal{O}(\epsilon)$, and $k_{a3}$ has contributions of both orders,
\begin{align}
k_{a3}\propto\langle\bar{c}\lambda_3\rangle=a_0c_\pi+a_1\epsilon\,,
\end{align}
where $c_\pi=c_u-c_d$. With this in mind, there are two different kind of diagrams that contribute to corrections of the axion propagator and are linear in isospin-breaking:
\begin{itemize}
\item Type-\MakeUppercase{\romannumeral 1} diagram. It involves the insertion of two $k_{a3}$ operators, and the process is mediated by a single $\pi_3$:
\begin{equation}
\begin{tikzpicture}[baseline={(current bounding box.center)}]
\begin{feynman}
    \vertex (a) {};
    \vertex [right = \fsep of a, crossed dot] (b) {} ;
    \vertex [right = \fsep of b, crossed dot] (c) {} ;
    \vertex [right = \fsep of c] (d) {} ;
    \vertex [right = 0.5\fsep of b] (aux1) {};
\diagram* {
(a) -- [scalar] (b) ,
(b) -- [scalar] (c) ,
(c) -- [scalar] (d) 
};
    \vertex [left = 0.25em of a] {\(a_0\)} ;
    \vertex [above = 1.5em of b] {\(k_{a3}\)} ;
    \vertex [above = 1.5em of c] {\(k_{a3}\)} ;
    \vertex [right = 0.25em of d] {\(a_0\)} ;
    \vertex [below = 0.75em of aux1] {\(\pi_3\)} ;
\end{feynman}
\end{tikzpicture}
\sim c_\pi^2+c_\pi\epsilon+\mathcal{O}(\epsilon^2)\,.
\end{equation}

\item Type-\MakeUppercase{\romannumeral 2} diagram. In this case, the isospin-breaking contribution appears due to a $\pi_3$-$\eta_{8,0}$ mixing. The leading contributions are
\begin{equation}
\left.
\begin{array}{c}
\begin{tikzpicture}[baseline={(current bounding box.center)}]
\begin{feynman}
    \vertex (a) {};
    \vertex [right = \fsep of a, crossed dot] (b) {} ;
    \vertex [right = \fsep of b, crossed dot] (c) {} ;
    \vertex [right = \fsep of c, crossed dot] (d) {} ;
    \vertex [right = \fsep of d] (e) {} ;
    \vertex [right = 0.5\fsep of b] (aux1) {};
    \vertex [right = 0.5\fsep of c] (aux2) {};
\diagram* {
(a) -- [scalar] (b) ,
(b) -- [scalar] (c) ,
(c) -- [scalar] (d) ,
(d) -- [scalar] (e)
};
    \vertex [left = 0.25em of a] {\(a_0\)} ;
    \vertex [above = 1.5em of b] {\(k_{a3}\)} ;
    \vertex [above = 1.5em of c] {\(M_{38}^2\)} ;
    \vertex [above = 1.5em of d] {\(k_{a8}\)} ;
    \vertex [right = 0.25em of e] {\(a_0\)} ;
    \vertex [below = 0.75em of aux1] {\(\pi_3\)} ;
    \vertex [below = 0.75em of aux2] {\(\eta_8\)} ;
\end{feynman}
\end{tikzpicture} \\
\begin{tikzpicture}[baseline={(current bounding box.center)}]
\begin{feynman}
    \vertex (a) {};
    \vertex [right = \fsep of a, crossed dot] (b) {} ;
    \vertex [right = \fsep of b, crossed dot] (c) {} ;
    \vertex [right = \fsep of c, crossed dot] (d) {} ;
    \vertex [right = \fsep of d] (e) {} ;
    \vertex [right = 0.5\fsep of b] (aux1) {};
    \vertex [right = 0.5\fsep of c] (aux2) {};
\diagram* {
(a) -- [scalar] (b) ,
(b) -- [scalar] (c) ,
(c) -- [scalar] (d) ,
(d) -- [scalar] (e)
};
    \vertex [left = 0.25em of a] {\(a_0\)} ;
    \vertex [above = 1.5em of b] {\(k_{a3}\)} ;
    \vertex [above = 1.5em of c] {\(M_{30}^2\)} ;
    \vertex [above = 1.5em of d] {\(M_{a0}^2,k_{a0}\)} ;
    \vertex [right = 0.25em of e] {\(a_0\)} ;
    \vertex [below = 0.75em of aux1] {\(\pi_3\)} ;
    \vertex [below = 0.75em of aux2] {\(\eta_0\)} ;
\end{feynman}
\end{tikzpicture}
\end{array}\right\}
\sim c_\pi\epsilon+\mathcal{O}(\epsilon^2)\,.
\end{equation}
\end{itemize}
This makes it clear that it is not possible to generate a $\mathcal{O}(\epsilon)$ correction to the axion propagator without using the kinetic axion-pion mixing. Given that kinetic mixing can only affect the mass of the axion if $m_0^2\neq0$, a non-vanishing mathematical mass is needed for isospin-breaking corrections to the physical mass\footnote{The statement that kinetic mixing cannot affect the physical mass of a state with vanishing mathematical mass is true in general (see, for instance, the mixing between a dark photon and the SM photon). Our case is a bit more subtle due to mass mixing being also present, but it still holds at order $\mathcal{O}(F^2/f_a^2)$.}.

Also interesting to notice about the isospin structure of $m_a^2$ is that $c_\pi$ naturally behaves as an isospin breaking coupling, even though a perturbative expansion on this parameter is not imposed. From the explanation in Type-\MakeUppercase{\romannumeral 1} and Type-\MakeUppercase{\romannumeral 2} diagrams, it is apparent that all the $\mathcal{O}(\epsilon)$ terms of $m_a^2$ are not only proportional to $m_0^2$, but also to $c_\pi$. Apart from that, we find that the isospin-conserving term, $g_0$, contains terms of order $\mathcal{O}(c_\pi^0)$ and $\mathcal{O}(c_\pi^2)$, but not $\mathcal{O}(c_\pi)$. If we were to understand $c_\pi$ as source of isospin-breaking, complementary to $\epsilon$, we would say that $m_a^2$ has only quadratic isospin-breaking terms, matching nicely with the known behavior of other pseudoscalar masses, such as $M_{\pi^0,\eta,\eta'}^2$, where the leading terms in isospin-breaking are $\mathcal{O}(\epsilon^2)$. In fact, if we were to calculate contributions to $m_a^2$ at higher orders in $\epsilon$, we would find $\mathcal{O}(\epsilon^2)$ and $\mathcal{O}(c_\pi^2\epsilon^2)$ terms\footnote{While not complicated to calculate, these terms are beyond the scope of this paper and not presented here.}. With this, the most comprehensive parameterization of $m_a^2$ in terms of isospin-breaking parameters is
\begin{align}
m_a^2=m_0^2+\left(\dfrac{F}{f_a}\right)^2\left[g_{00}+c_\pi^2g_{20}+c_\pi\epsilon g_{11}+\epsilon^2g_{02}+\mathcal{O}(\epsilon^4,c_\pi^2\epsilon^2)\right]\ .
\end{align}
Notice that, in this triple expansion in $F/f_a,\,\epsilon$ and $c_\pi$, we would not have an $\mathcal{O}(c_\pi^4)$ term in the end, because every insertion of $c_\pi$ must be accompanied by a $F/f_a$ suppression and, therefore, the $c_\pi^4$ contributions would be $\mathcal{O}\left(\tfrac{F^4}{f_a^4}c_\pi^4\right)$.

\section  {Comparison with other approaches}
\label{appendix:comparison}

In this appendix, we will present alternative ways to introduce the axion field in the $\chi$PT Lagrangian, and how the formalism presented in this work relates to other approaches found in the literature.
These alternatives involve two main choices: whether to perform a chiral rotation to remove the $aG\tilde{G}$ term, and whether to introduce the quark-axion couplings derivatively or as modifications of the quark mass.

As ref.~\cite{Alves:2024dpa} discusses, a physically equivalent way (ignoring weak interactions, as is the case of this work) one might take is to use the so-called Yukawa basis, in which, at the fundamental level, the interaction between the axion and quarks and gluons is given by
\begin{align}
\mathcal{L}_\text{Y}\supset -Q_G\dfrac{\alpha_s}{8\pi}\dfrac{a}{\tilde{f}_a}G^a_{\mu\nu}\tilde{G}^{a\mu\nu}-\bar{q}m_q\exp\left(i\tfrac{a}{\tilde{f}_a}Q_q\gamma_5 
\right)q\ .
\label{eq:lagALP_yukawa}
\end{align}
Notice that the approach in ref.~\cite{Alves:2024dpa} allows for a different normalization of the $aG\tilde{G}$ term, and so we write their axion decay constant as $\tilde{f}_a$, not necessarily equal to the $f_a$ used in this work. 

We now present the necessary steps to match this theory with ours, so that a conversion may be easily performed. In our Lagrangian, eq.~\eqref{elementaryLeff}, the axion couples derivatively to the quarks and does not appear in their mass term. To bring eq.~\eqref{eq:lagALP_yukawa} to this form, we perform the chiral rotation
\begin{equation}
q\to\exp\left(-i\frac{a}{2\tilde{f}_a}Q_q\gamma_5\right)q\ ,
\label{eq:yukawa_rotation}
\end{equation}
which removes the axion from the quark mass term. In exchange, the quark kinetic term generates a derivative coupling and the chiral anomaly shifts the $aG\tilde{G}$ term, just as in section~\ref{sec:formalism}, and we get
\begin{equation}
\mathcal{L}_{\text{Y}}\supset-\left(Q_G+Q_u+Q_d+Q_s\right)\frac{\alpha_s}{8\pi}\frac{a}{\tilde{f}_a}G^a_{\mu\nu}\tilde{G}^{a\mu\nu}+\frac{\partial_\mu a}{2\tilde{f}_a}\bar{q}Q_q\gamma^\mu\gamma_5q-\bar{q}\mathcal{M}q\ .
\label{eq:lag_yukawa_derivative}
\end{equation}
This has the same form as eq.~\eqref{elementaryLeff}, so both can be compared term by term, with no need to rotate our Lagrangian:
\begin{itemize}
\item Equating the coefficients of the $aG\tilde{G}$ terms leads to the relation between $f_a$ and $\tilde{f}_a$,
\begin{equation}
\frac{1}{f_a}=\frac{Q_G+Q_u+Q_d+Q_s}{\tilde{f}_a}\ .
\label{eq:quivalence_step1}
\end{equation}
\item Equating the derivative couplings to the quarks leads to
\begin{equation}
\frac{c_q}{f_a}=-\frac{Q_q}{\tilde{f}_a}\ .
\label{eq:equivalence_step2}
\end{equation}
\end{itemize}
Therefore, in order to match the results in ref.~\cite{Alves:2024dpa}, we need to define our Lagrangian's parameters to be
\begin{equation}
f_a=\frac{\tilde{f}_a}{N}\ ,\quad c_q=-\frac{Q_q}{N}\ ,\quad N=Q_G+Q_u+Q_d+Q_s\ .
\end{equation}
For simplicity, and in order to have $aG\tilde{G}$ terms of the same form in eqs.~\eqref{elementaryLeff} and~\eqref{eq:lagALP_yukawa}, one may set $Q_G=1$, which only amounts to rescaling $\tilde{f}_a$ and $Q_q$. Once $f_a$ and $c_q$ are fixed in this way, everything follows as in the main text: one performs the chiral rotation in eq.~\eqref{chiralrotation} with the $\kappa_q$ in eq.~\eqref{kqvalue}, and the results in this work can be used with $\bar{c}_q=\kappa_q-Q_q/N$.

Another slightly different approach is presented in ref.~\cite{Gao:2022xqz}, where they treat a massive axion with no explicit axion-quark couplings. Their results may also be obtained in a straight-forward way from ours by setting $c_q=\kappa_q=0$. Once that has been done, the only difference in the Lagrangians is that they propose a positive $aG\tilde{G}$ term, while the one in this paper is negative. However, since they include no other axion interaction term, this relative phase is not propagated anywhere and it has no physical relevance.

\section  {ALP scattering amplitude coefficients
}
\label{appendix:coefficients}

We now present the coefficients for the $2\to2$ scattering processes involving any number of ALPs, as presented in section \ref{sec:processes}.
In order to simplify the notation, the $c_{s_n}$ coefficients are given in units of $\tfrac{M_\pi^2}{F^2}\left(\tfrac{kF}{f_a}\right)^{4-n}$, all throughout this appendix. Apart from that, the $c_D^{MM';PP'\dots}$ terms are given in units of $(f_a/F)^n$, with $n$ the number of mixing angles multiplying the coefficients (that is, the number of axions of the process). Importantly, null coefficients are omitted in the listing.
Also, in many cases (specially processes with an external $\pi^0$), the notation is greatly simplified if we introduce the quantities
\begin{align}
n_\pi &= \theta_{\pi\eta}\cos\phi_{\eta\eta'}+\theta_{\pi\eta'}\sin\phi_{\eta\eta'} 
\xrightarrow{SU(3)} \dfrac{\Delta}{4(M_K^2 -M_\pi^2)}\\
s_\pi &= \theta_{\pi\eta'}\cos\phi_{\eta\eta'}-\theta_{\pi\eta}\sin\phi_{\eta\eta'} \xrightarrow{SU(3)} \dfrac{-\sqrt{2}\Delta}{4(M_K^2 -M_\pi^2)}\ ,
\end{align}
which physically correspond to the mixing angles between the $\pi^0$ and the $\eta_{\text{NS}}$ and $\eta_\text{S}$, respectively
, and the $SU(3)$ limit has been provided for convenience.
Finally, all derivative coefficients with an $\eta^\prime$ mixing index (i.e. $c_\text{D}^{\dots;\eta^\prime}$) are identically zero in every case, since $\gamma_{a\eta^\prime}$ is accompanied by an $\eta_0$ field which cancels every commutator structure in eqs.~\eqref{eq:deriv_lag_4body}-\eqref{eq:axialaxial_lag_4body}.

\subsection{Coefficients for 1 ALP processes}

\label{appendix:1ALP}

\subsubsection{Pion scattering processes}
\label{appendix:1ALP_pions}
For the $\pi^0\pi^0\to\pi^0a$ scattering, the coefficients are
\begin{align}\label{eq:3pi0a}
c_{s_4}^\pi & = 1\ , \quad c_{s_4}^\eta = \dfrac43\epsilon(1-R_{K\pi})+\sqrt3n_\pi\ ,
\quad c_{s_4}^{\eta'} = \sqrt2c_{s_4}^\eta\ ,\quad
c_{s_3} = 6n_\pi\ .
\end{align}
For the $\pi^+\pi^-\to\pi^0a$ process, the $c_s$ terms are $1/3$ of those from the neutral case. As for the rest:
\begin{align}
c_{s_4}^P & = c_{s_4}^P(\text{neutral})/3\ ,\quad
c_{s_3} = c_{s_3}(\text{neutral})/3\ ,\quad \\
c_\text{A}^{a\pi^\pm} & = (\bar{c}_u-\bar{c}_d)/3\ ,\quad
c_\text{A}^{a\pi^0} = -2c_\text{A}^{a\pi^\pm}\ ,  \\
c_\text{D}^{a\pi^0;\pi}=c_\text{D}^{\pi^\pm\pi^\pm;\pi} & = -2/3\ ,\quad
c_\text{D}^{a\pi^\pm;\pi} = c_\text{D}^{\pi^\pm\pi^0;\pi}  = 1/3\ ,
\end{align}
Where $c_{s_n}^P$(neutral) refers to their counterpart in eq.~\eqref{eq:3pi0a}.

\subsubsection  {Kaon scattering processes}
\label{appendix:1ALP_kaons}

Given that $K^+K^-\to P^0a$ and $K^0\bar{K}^0\to P^0a$ are related by isospin, we find that the coefficients for one of the processes are related to the other one just by changing the sign of either the isospin-breaking or isospin-conserving part. Therefore, we will write the coefficients using $\pm$ or $\mp$ when necessary, with the convention of the top sign belonging to the charged process and the bottom representing the neutral case.

For the $K\bar{K}\to\pi^0a$:
\begin{align}
c_{s_4}^\pi & = \dfrac{1+R_{K\pi}}{6} \pm\left[\dfrac{1-R_{K\pi}}{\sqrt3}\epsilon +\dfrac{1+R_{K\pi}}{6}n_\pi+\dfrac{R_{K\pi}}{3\sqrt2}s_\pi\right] 
 \\
c_{s_4}^\eta & = 
\pm\dfrac{1-R_{K\pi}}{6\sqrt3}+\dfrac{1-R_{K\pi}}{6\sqrt3}\left(\dfrac{2}{\sqrt3}\epsilon+n_\pi\right)-\dfrac{5R_{K\pi}-2}{3\sqrt6}s_\pi
\\
c_{s_4}^{\eta'} & = 
\pm\dfrac{1+2R_{K\pi}}{3\sqrt6} +\dfrac{4\sqrt2}{9}(1-R_{K\pi})\epsilon+\dfrac{1+2R_{K\pi}}{3\sqrt6}n_\pi +\dfrac{4R_{K\pi}-1}{3\sqrt3}s_\pi
\\
c_{s_3} & = \pm1+
n_\pi+\sqrt2 s_\pi 
\ ,\\
c_\text{A}^{aK} & = \mp\dfrac16(\bar{c}_s-\bar{c}_{u/d})[1\pm(n_\pi-\sqrt2s_\pi)] 
\ ,\\
c_\text{A}^{a\pi} & = -2c_\text{A}^{aK}\ ,\\
c_\text{D}^{a\pi;\pi} & = -\dfrac16
\mp \dfrac{1}{6}(n_\pi-\sqrt2s_\pi)
\ , \\
c_\text{D}^{a\pi;\eta} & = \mp\dfrac{\sqrt3}{6}- \dfrac{1}{2\sqrt3}(n_\pi-\sqrt2s_\pi)
\ , \\
c_\text{D}^{aK;P} & = -c_\text{D}^{a\pi;P}/2\ , \quad
c_\text{D}^{K\pi;P}  = c_\text{D}^{aK;P}\ ,\quad
c_\text{D}^{KK;P}  = c_\text{D}^{a\pi;P}\ .
\end{align}

For $K\bar{K}\to \eta a$:
\begin{align}
c_{s_4}^\pi & = \pm\dfrac16\left[\cos\phi_{\eta\eta^\prime}+(\cos\phi_{\eta\eta^\prime}-\sqrt2\sin\phi_{\eta\eta^\prime})R_{K\pi}\right]\nonumber\\&\hphantom{=}+\dfrac19(\ct-4\sqrt2\stt)(1-R_{K\pi})\epsilon-\dfrac16(1+R_{K\pi})\theta_{\pi\eta}\ , \\
c_{s_4}^\eta & = \dfrac16\left[(3R_{K\pi}-1)\ct+\sqrt2(2R_{K\pi}-1)\stt\right]
\nonumber\\&\hphantom{=}\pm\dfrac{1}{3\sqrt3}\left[
\ct(1-R_{K\pi})\epsilon\hphantom{\dfrac12}-\dfrac{1}{2}(1-R_{K\pi})\theta_{\pi\eta}
\right]\ ,
\\
c_{s_4}^{\eta^\prime} & = \dfrac16\left[\sqrt2(1-2R_{K\pi})\ct-4R_{K\pi}\stt\right]
\mp
\dfrac{1}{3\sqrt3}\left[
4(1-R_{K\pi})\epsilon\stt\right.\nonumber\\
&\hphantom{=}\left.+\dfrac{1}{\sqrt2}(1+2R_{K\pi})\theta_{\pi\eta}
\right]\ ,
\\
c_{s_3} & = \cos\phi_{\eta\eta^\prime}-\sqrt2\sin\phi_{\eta\eta^\prime}\mp\theta_{\pi\eta}\ ,
\\
c_\text{A}^{aK} & = \mp\frac{1}{2\sqrt{3}}(\bar{c}_s-\bar{c}_{u/d})(\pm\cos\theta_{\eta\eta'}-\theta_{\pi\eta}/\sqrt{3})\ , \\
c_\text{A}^{a\eta} & = -2c_\text{A}^{aK} \ ,\\
c_\text{D}^{a\eta;\pi} & = \mp\dfrac{1}{2\sqrt3}\ct+\dfrac16\theta_{\pi\eta}\ ,
\\
c_{\text{D}}^{a\eta;\eta} & = -\dfrac12\ct
\pm\dfrac{1}{2\sqrt3}\theta_{\pi\eta}\ , \\
c_\text{D}^{aK;P} & = -c_\text{D}^{a\eta;P}/2\ , \quad
c_\text{D}^{K\eta;P}  = c_\text{D}^{aK;P}\ ,\quad
c_\text{D}^{KK;P}  = c_\text{D}^{a\eta;P}\ .
\end{align}

For the $K\bar{K}\to\eta^\prime a$:
\begin{align}
c_{s_4}^\pi & = \pm\dfrac16\left[
\sin\phi_{\eta\eta^\prime}+(\sqrt2\cos\phi_{\eta\eta^\prime}+\sin\phi_{\eta\eta^\prime})R_{K\pi}
\right]\nonumber\\&\hphantom{=}+
\dfrac19(4\sqrt2\ct+\stt)(1-R_{K\pi})\epsilon-\dfrac16(1+R_{K\pi})\theta_{\pi\eta^\prime}\ ,
\\
c_{s_4}^\eta & = \dfrac16\left[
\sqrt2(1-2R_{K\pi})\ct+(3R_{K\pi}-1)\stt
\right]\nonumber\\&\hphantom{=}
\pm\dfrac{1}{3\sqrt3}(1-R_{K\pi})\left(
\stt\epsilon-\dfrac12\theta_{\pi\eta'}
\right)\ ,
\\
c_{s_4}^{\eta^\prime} & = \dfrac16\left[4R_{K_\pi}\ct+\sqrt2(1-2R_{K\pi})\stt\right]\nonumber\\&\hphantom{=}
\pm
\dfrac{1}{3\sqrt3}\left[
4(1-R_{K\pi})\epsilon\ct-\dfrac{1}{\sqrt2}(1+2R_{K\pi})\theta_{\pi\eta'}
\right]\ ,
\\
c_{s_3} & = \sqrt2\cos\phi_{\eta\eta^\prime}+\sin\phi_{\eta\eta^\prime}
\mp \theta_{\pi\eta'}\ ,
\\
c_\text{A}^{aK} & = \mp\frac{1}{2\sqrt{3}}(\bar{c}_s-\bar{c}_{u/d})(\pm\sin\theta_{\eta\eta'}-\theta_{\pi\eta'}/\sqrt{3})\ , \\
c_\text{A}^{a\eta'} & = -2c_\text{A}^{aK} \ ,\\
c_\text{D}^{a\eta';\pi} & = \mp\dfrac{1}{2\sqrt3}\sin\theta_{\eta\eta^\prime}+\dfrac16\theta_{\pi\eta^\prime}\ ,
\\
c_\text{D}^{a\eta';\eta} & = -\dfrac{1}{2}\sin\theta_{\eta\eta^\prime}\pm\dfrac{1}{2\sqrt3}\theta_{\pi\eta^\prime} \ ,
\\
c_\text{D}^{aK;P} & = -c_\text{D}^{a\eta';P}/2\ , \quad
c_\text{D}^{K\eta';P}  = c_\text{D}^{aK;P}\ ,\quad
c_\text{D}^{KK;P}  = c_\text{D}^{a\eta^\prime;P}\ .
\end{align}

Finally, regarding $K^+\bar{K}^0\to\pi^+a$, we have
\begin{align}
c_{s_4}^\pi & = \dfrac{\sqrt6}{9}(1-R_{K\pi})\epsilon \ , \\
c_{s_4}^\eta & = \dfrac{\sqrt6}{18}(1-R_{K\pi}) \ , \\
c_{s_4}^{\eta'} & = \dfrac{\sqrt3}{9}(1+2R_{K\pi}) \ , \\
c_{s_3} & = \sqrt2 \\
c_\text{A}^{aK^+} & = \dfrac{1}{3\sqrt2}(2\bar{c}_d-\bar{c}_u-\bar{c}_s)\ ,\quad c_\text{A}^{a\bar{K}^0} = c_\text{A}^{aK^+}(u\leftrightarrow d)\ ,\quad
c_\text{A}^{a\pi^+} = c_\text{A}^{aK^+}(d\leftrightarrow s)\ ,\\
c_\text{D}^{a\pi^+;\pi} & = c_\text{D}^{K^+\bar{K}^0;\pi} = 0\ ,\quad
c_\text{D}^{a\pi^+;\eta} = c_\text{D}^{K^+\bar{K}^0;\eta} = -1/\sqrt6\ ,\\
c_\text{D}^{aK^+;\pi} & = c_\text{D}^{\bar{K}^0\pi^+;\pi} = -\dfrac{1}{2\sqrt2}\ ,\quad 
c_\text{D}^{a\bar{K}^0;\pi} = c_\text{D}^{{K^+}\pi^+;\pi} = \dfrac{1}{2\sqrt2}\ ,\\
c_\text{D}^{aK^+;\eta} & = c_\text{D}^{\bar{K}^0\pi^+;\eta} =c_\text{D}^{a\bar{K}^0;\eta} = c_\text{D}^{K^+\pi^+;\eta} = \dfrac{1}{2\sqrt6}\ .
\end{align}

\subsubsection  {\texorpdfstring{$\eta^{(\prime)}$}{\eta^{(\prime)}} processes 
}
\label{appendix:1ALP_eta}

For $\eta\eta\to \eta a$:
\begin{align}
c_{s_4}^\pi & = \dfrac{4}{\sqrt3}\epsilon\cos^3\phi_{\eta\eta^\prime}(1-R_{K\pi})-3\cos^2\phi_{\eta\eta^\prime}\theta_{\pi\eta}\ , \\
c_{s_4}^\eta & = \dfrac{1}{\sqrt3}
[
\cos^3\phi_{\eta\eta^\prime}+2\sqrt2(2R_{K\pi}-1)\sin^3\phi_{\eta\eta^\prime}
]\ , \\
c_{s_4}^{\eta'} & = \dfrac{1}{\sqrt3}
[
\sqrt2\cos^3\phi_{\eta\eta^\prime}-2(2R_{K\pi}-1)\sin^3\phi_{\eta\eta^\prime}]\ , \\
c_{s_3} & = 2(\cos^3\phi_{\eta\eta^\prime}-\sqrt2\sin^3\phi_{\eta\eta^\prime})\ .
\end{align}
The coefficients for the $\eta^\prime\eta^\prime\to\eta^\prime a$ are related to these by setting $\phi_{\eta\eta^\prime}\to\phi_{\eta\eta^\prime}-\pi/2$, which implies $\cos\phi_{\eta\eta^\prime}\mapsto\sin\phi_{\eta\eta^\prime}$, $\sin\phi_{\eta\eta^\prime}\mapsto-\cos\phi_{\eta\eta^\prime}$, $\theta_{\pi\eta}\mapsto\theta_{\pi\eta'}$ and $\theta_{\pi\eta'}\mapsto-\theta_{\pi\eta}$.

For $\eta\eta\to\eta^\prime a$:
\begin{align}
c_{s_4}^\pi & = \dfrac{4}{\sqrt3}\epsilon\cos^2\phi_{\eta\eta^\prime}\sin\phi_{\eta\eta^\prime}(1-R_{K\pi})-2\cos\phi_{\eta\eta^\prime}\sin\phi_{\eta\eta^\prime}\theta_{\pi\eta}-\cos^2\phi_{\eta\eta^\prime}\theta_{\pi\eta'}\ , \\
c_{s_4}^\eta & =  \dfrac{1}{\sqrt3}\sin\phi_{\eta\eta^\prime}\cos\phi_{\eta\eta^\prime}[\cos\phi_{\eta\eta^\prime}-2\sqrt2(2R_{K\pi}-1)\sin\phi_{\eta\eta^\prime}]\ , \\
c_{s_4}^{\eta'} & = \dfrac{1}{\sqrt3}\sin\phi_{\eta\eta^\prime}\cos\phi_{\eta\eta^\prime}[\sqrt2\cos\phi_{\eta\eta^\prime}+2(2R_{K\pi}-1)\sin\phi_{\eta\eta^\prime}]\ , \\
c_{s_3} & = 2\sin\phi_{\eta\eta^\prime}\cos\phi_{\eta\eta^\prime}(\cos\phi_{\eta\eta^\prime}+\sqrt2\sin\phi_{\eta\eta^\prime})\ .
\end{align}
Similarly as before, the coefficients from $\eta^\prime\eta^\prime\to\eta a$ can be obtained from these; the difference here is that a global minus sign also appears. In short, the coefficients are related by
\begin{align}
c_{s_n}(\eta^\prime\eta^\prime\to\eta a) = -c_{s_n}(\eta^\prime\eta\to\eta a)\bigg|_{\phi_{\eta\eta^\prime}\mapsto\phi_{\eta\eta^\prime}-\pi/2}\ .
\end{align}

For $\eta\eta\to\pi^0a$:
\begin{align}
c_{s_4}^\pi & = \cos^2\phi_{\eta\eta^\prime}\ , \\
c_{s_4}^\eta & = \dfrac{4}{3}\epsilon(1-R_{K\pi})\cos^2\phi_{\eta\eta^\prime}
\nonumber\\&\hphantom{=}+\dfrac{1}{\sqrt3}\left[
\cos^3\phi_{\eta\eta^\prime}-2\cos\phi_{\eta\eta^\prime}+2\sqrt2(2R_{K\pi}-1)\sin^3\phi_{\eta\eta^\prime}
\right]\theta_{\pi\eta}\nonumber\\&\hphantom{=}
+\dfrac{1}{\sqrt3}\cos\phi_{\eta\eta^\prime}\sin\phi_{\eta\eta^\prime}\left[
\cos\phi_{\eta\eta^\prime}-2\sqrt2(2R_{K\pi}-1)\sin\phi_{\eta\eta^\prime}
\right]\theta_{\pi\eta'}\ ,\\
c_{s_4}^{\eta^\prime} & = \dfrac{4\sqrt2}{3}\epsilon(1-R_{K\pi})\cos^2\phi_{\eta\eta^\prime}
\nonumber\\&\hphantom{=}+\sqrt{\dfrac{2}{3}}\left[
\cos^3\phi_{\eta\eta^\prime}-2\cos\phi_{\eta\eta^\prime}-\sqrt2(2R_{K\pi}-1)\sin^3\phi_{\eta\eta^\prime}
\right]\theta_{\pi\eta}\nonumber\\&\hphantom{=}
+\dfrac{1}{\sqrt3}\cos\phi_{\eta\eta^\prime}\sin\phi_{\eta\eta^\prime}\left[
\sqrt2\cos\phi_{\eta\eta^\prime}+2(2R_{K\pi}-1)\sin\phi_{\eta\eta^\prime}
\right]\theta_{\pi\eta'}\ ,\\
c_{s_3} & = 2(\cos^3\phi_{\eta\eta^\prime}-2\cos\phi_{\eta\eta^\prime}-\sqrt2\sin^3\phi_{\eta\eta^\prime})\theta_{\pi\eta}+2\cos\phi_{\eta\eta^\prime}\sin\phi_{\eta\eta^\prime}(\cos\phi_{\eta\eta^\prime}\nonumber\\&\hphantom{=}+\sqrt2\sin\phi_{\eta\eta^\prime})\theta_{\pi\eta'}\ .
\end{align}
As before, the $\eta^\prime\eta^\prime\to\pi^0a$ coefficients are related to these by setting $\phi_{\eta\eta^\prime}\mapsto\phi_{\eta\eta^\prime}-\pi/2$.

For $\eta\eta^\prime\to\pi^0a$:
\begin{align}
c_{s_4}^\pi & = \cos\phi_{\eta\eta^\prime}\sin\phi_{\eta\eta^\prime}\ , \\
c_{s_4}^\eta & = \dfrac{4}{3}\epsilon(1-R_{K\pi})\cos\phi_{\eta\eta^\prime}\sin\phi_{\eta\eta^\prime}
\nonumber\\&\hphantom{=}-\dfrac{1}{\sqrt3}\sin^2\phi_{\eta\eta^\prime}\left[
\sin\phi_{\eta\eta^\prime}+2\sqrt2(2R_{K\pi}-1)\cos\phi_{\eta\eta^\prime}
\right]\theta_{\pi\eta}\nonumber\\&\hphantom{=}
-\dfrac{1}{\sqrt3}\cos^2\phi_{\eta\eta^\prime}\left[
\cos\phi_{\eta\eta^\prime}-2\sqrt2(2R_{K\pi}-1)\sin\phi_{\eta\eta^\prime}
\right]\theta_{\pi\eta'}\ ,\\
c_{s_4}^{\eta^\prime} & = \dfrac{4\sqrt2}{3}\epsilon(1-R_{K\pi})\cos\phi_{\eta\eta^\prime}\sin\phi_{\eta\eta^\prime}
\nonumber\\&\hphantom{=}-\sqrt{\dfrac{2}{3}}\sin^2\phi_{\eta\eta^\prime}\left[
\sin\phi_{\eta\eta^\prime}-\sqrt2(2R_{K\pi}-1)\cos\phi_{\eta\eta^\prime}
\right]\theta_{\pi\eta}\nonumber\\&\hphantom{=}
-\dfrac{1}{\sqrt3}\cos^2\phi_{\eta\eta^\prime}\left[
\sqrt2\cos\phi_{\eta\eta^\prime}+2(2R_{K\pi}-1)\sin\phi_{\eta\eta^\prime}
\right]\theta_{\pi\eta'}\ ,\\
c_{s_3} & = 2\sin^2\phi_{\eta\eta^\prime}(\sqrt2\cos\phi_{\eta\eta^\prime}-\sin\phi_{\eta\eta^\prime})\theta_{\pi\eta}\nonumber\\&\hphantom{=}-2\cos^2\phi_{\eta\eta^\prime}(\cos\phi_{\eta\eta^\prime}+\sqrt2\sin\phi_{\eta\eta^\prime})\theta_{\pi\eta'}\ .
\end{align}

For $\pi^0\pi^0\to\eta a$:
\begin{align}
c_{s_4}^\pi & = \dfrac{4}{\sqrt3}\epsilon(1-R_{K\pi})\cos\phi_{\eta\eta^\prime}+\cos(2\phi_{\eta\eta^\prime})\theta_{\pi\eta}+\sin(2\phi_{\eta\eta^\prime})\theta_{\pi\eta'}\ , \\
c_{s_4}^\eta & = \dfrac{1}{\sqrt3}\cos\phi_{\eta\eta^\prime}\ ,\quad
c_{s_4}^{\eta^\prime} = \sqrt2c_{s_4}^\eta\ ,\\
c_{s_3} & = 2\cos\phi_{\eta\eta^\prime}\ ,
\end{align}
and $\pi^0\pi^0\to\eta^\prime a$ is obtained from $\phi_{\eta\eta^\prime}\mapsto\phi_{\eta\eta^\prime}-\pi/2$.

For $\pi^+\pi^-\to\eta a$:
\begin{align}
c_{s_4}^\pi & = \dfrac{4}{3\sqrt3}\epsilon(1-R_{K\pi})\cos\phi_{\eta\eta^\prime}-\dfrac13\theta_{\pi\eta}\ ,\\
c_{s_4}^{\eta^{(\prime)}} & = c_{s_4}^{\eta^{(\prime)}}(\pi^0\pi^0\to\eta a)\ , \quad c_{s_3} = c_{s_3}(\pi^0\pi^0\to\eta a)\ ,\\
c_\text{A}^{a\pi^{\pm}} & = -\dfrac13(\bar{c}_u-\bar{c}_d)\theta_{\pi\eta}\ ,\quad c_\text{A}^{a\eta} = -2c_\text{A}^{a\pi^\pm}\ ,\\
c_\text{D}^{a\eta;\pi} & = c_\text{D}^{\pi^\pm\pi^\pm;\pi}=\dfrac23\theta_{\pi\eta}\ ,\quad
c_\text{D}^{a\pi^\pm;\pi} = c_\text{D}^{\pi^\pm\eta;\pi}=-\dfrac13\theta_{\pi\eta}\ ,
\end{align}
with all other coefficients being zero. Finally, the $\phi_{\eta\eta^\prime}\mapsto\phi_{\eta\eta^\prime}-\pi/2$ substitution of the previous coefficients also works for $\pi^+\pi^-\to\eta^\prime a$. 


\subsection  {Coefficients for 2 ALP processes}
\label{appendix:2ALP}

\subsubsection{Pion scattering processes}
\label{appendix:2ALP_pion}

For the $\pi^0a\to\pi^0a$:
\begin{align}
c_{s_4}^{\pi\pi} & = 1\ ,\quad
c_{s_4}^{\pi\eta} = \dfrac83\epsilon(1-R_{K\pi})+\dfrac{4}{\sqrt3}n_\pi\ ,\quad
c_{s_4}^{\pi\eta^\prime} = \sqrt2c_{s_4}^{\pi\eta}\ ,\\
c_{s_4}^{\eta\eta} & = \dfrac13\ , \quad
c_{s_4}^{\eta\eta^\prime} = \dfrac{2\sqrt2}{3}\ , \quad
c_{s_4}^{\eta^\prime\eta^\prime} = \dfrac23\ ,
\\
c_{s_3}^\pi & = 8n_\pi\, \quad
c_{s_3}^\eta = \dfrac{4}{\sqrt3}\ ,\quad
c_{s_3}^{\eta^\prime} = \sqrt2c_{s_3}^\eta\ ,\quad
c_{s_2} = 4\ .
\end{align}

For $\pi^+a\to\pi^+a$:
\begin{align}
c_{s_4}^{\pi\pi} & = \dfrac13\ ,\quad
c_{s_4}^{\pi\eta} = \dfrac89\epsilon(1-R_{K\pi})\ ,\quad
c_{s_4}^{\pi\eta^\prime}=\sqrt2c_{s_4}^{\pi\eta}\ , \\
c_{s_4}^{\eta\eta} & = \dfrac13\ , \quad
c_{s_4}^{\eta\eta^\prime} = \dfrac{2\sqrt2}{3}\ , \quad
c_{s_4}^{\eta^\prime\eta^\prime} = \dfrac23\ , \\
c_{s_3}^\pi & = 0\ ,\quad
c_{s_3}^\eta = \dfrac{4}{\sqrt3}\ ,\quad
c_{s_3}^{\eta^\prime} = \sqrt2c_{s_3}^\eta\ ,\quad
c_{s_2} = 4\ ,\\
c_\text{A}^{a\pi;\pi} & = \dfrac16(\bar{c}_u-\bar{c}_d)\ ,\quad
c_\text{A}^{aa;\pi}  = -8c_\text{A}^{a\pi;\pi}\ ,\quad
c_\text{AA} = -\dfrac12(\bar{c}_u-\bar{c}_d)^2\ ,\\
c_\text{D}^{aa;\pi\pi} & = c_\text{D}^{\pi\pi;\pi\pi} = -\dfrac23\ ,\quad c_\text{D}^{a\pi;\pi\pi} = \dfrac16\ .
\end{align}

\subsubsection{Kaon scattering processes}
\label{appendix:2ALP_kaon}

As in appendix~\ref{appendix:1ALP_kaons}, we describe the two types of kaon processes, with the upper (lower) sign refers to $K^\pm a \to K^\pm a$ ($K^0a \to K^0a,\, \bar{K}^0a \to \bar{K}^0a$).

\begin{align}
c_{s_4}^{\pi\pi} & = \dfrac16(1+R_{K\pi})\pm\dfrac{1}{\sqrt3}(1-R_{K\pi})\epsilon\ ,\\
c_{s_4}^{\pi\eta} & = \pm\dfrac{1}{3\sqrt3}(1-R_{K\pi})+\dfrac{2}{9}(1-R_{K\pi})\epsilon\ ,\\
c_{s_4}^{\pi\eta^\prime} & = \pm\dfrac{2}{3\sqrt6}(1+2R_{K\pi})+\dfrac{8\sqrt2}{9}(1-R_{K\pi})\epsilon\ ,\\
c_{s_4}^{\eta\eta} & = \dfrac16(3R_{K\pi}-1)\pm\dfrac{1}{3\sqrt3}(1-R_{K\pi})\epsilon\ ,\\
c_{s_4}^{\eta\eta^\prime} & = \dfrac{\sqrt2}{3}(1-2R_{K\pi})\ ,\\
c_{s_4}^{\eta^\prime\eta^\prime} & = \dfrac23R_{K\pi}\pm\dfrac{4}{3\sqrt3}(1-R_{K\pi})\epsilon\ ,\\
c_{s_3}^\pi & = \pm2\ ,\quad
c_{s_3}^\eta =-\dfrac{2}{\sqrt3}\ ,\quad
c_{s_3}^{\eta^\prime} = \dfrac{4\sqrt6}{3}\ ,\\
c_{s_2} & = 2+\dfrac{2}{2R_{K\pi}-1}\mp\dfrac{8}{\sqrt3}(1-R_{K\pi})\epsilon\ ,\\
c_\text{A}^{aa;\pi} & = \pm\dfrac23(\bar{c}_s-\bar{c}_{u/d})\ ,\quad
c_\text{A}^{aa;\eta} = \pm\sqrt3c_\text{A}^{aa;\pi}\ ,\quad
c_\text{A}^{aK;P} = -\dfrac18c_\text{A}^{aa;P}\ ,\\
c_\text{AA} & = -\dfrac12(\bar{c}_s-\bar{c}_{u/d})^2\ ,\quad
c_\text{D}^{aa;\pi\pi} = -\dfrac16\ ,\quad
c_\text{D}^{aa;\pi\eta} = \mp\dfrac{1}{\sqrt3}\ ,\quad
c_\text{D}^{aa;\eta\eta} = -\dfrac12\ ,\\
c_\text{D}^{aK;PP'} & = -\dfrac14c_\text{D}^{aa;PP'}\ ,\quad
c_\text{D}^{KK;PP'} = c_\text{D}^{aa;PP'}\ .
\end{align}

\subsubsection{$\eta^{(\prime)}$ processes}
\label{appendix:2ALP_eta}

For $\eta a\to\eta a$:
\begin{align}
c_{s_4}^{\pi\pi} & = \cos^2\phi_{\eta\eta^\prime}\ ,\quad
c_{s_4}^{\pi\eta}  = \dfrac83(1-R_{K\pi})\epsilon\cos^2\phi_{\eta\eta^\prime}-\dfrac{4}{\sqrt3}\cos\phi_{\eta\eta^\prime}\theta_{\pi\eta}\ ,\\
c_{s_4}^{\pi\eta^\prime}&=\sqrt2c_{s_4}^{\pi\eta}\ ,\quad c_{s_4}^{\eta\eta}  = \dfrac13\cos^2\phi_{\eta\eta^\prime}+\dfrac43(2R_{K\pi}-1)\sin^2\phi_{\eta\eta^\prime}\ ,\\
c_{s_4}^{\eta^\prime\eta^\prime} & = \dfrac{2}{3}[\cos^2\phi_{\eta\eta^\prime}+(2R_{K\pi}-1)\sin^2\phi_{\eta\eta^\prime}]\ ,\\
c_{s_4}^{\eta\eta^\prime} & = \dfrac{2\sqrt2}{3}[\cos^2\phi_{\eta\eta^\prime}-2(2R_{K\pi}-1)\sin^2\phi_{\eta\eta^\prime}]\ ,\\
c_{s_3}^\pi&=-8\cos\phi_{\eta\eta^\prime}\theta_{\pi\eta}\ ,
\quad
c_{s_3}^\eta = \dfrac{4}{\sqrt3}(\cos^2\phi_{\eta\eta^\prime}-2\sin^2\phi_{\eta\eta^\prime})\ ,\quad c_{s_3}^{\eta^\prime} = \dfrac{4\sqrt6}{3}\ ,
\\
c_{s_2} & = 4\cos^2\phi_{\eta\eta^\prime}+\dfrac{4}{2R_{K\pi}-1}\sin^2\phi_{\eta\eta^\prime}\ ,
\end{align}
and the $\eta^\prime a\to\eta^\prime a$ is related by the $\phi_{\eta\eta^\prime}\mapsto\phi_{\eta\eta^\prime}-\pi/2$ change.

For the $\eta^\prime a\to\eta a$: 
\begin{align}
c_{s_4}^{\pi\pi} &= \sin\phi_{\eta\eta^\prime}\cos\phi_{\eta\eta^\prime}\  , \\
c_{s_4}^{\pi\eta} &= \dfrac{8}{3}(1-R_{K\pi})\epsilon\sin\phi_{\eta\eta^\prime}\cos\phi_{\eta\eta^\prime}-\dfrac{2}{\sqrt3}(\sin\phi_{\eta\eta^\prime}\,\theta_{\pi\eta}+\cos\phi_{\eta\eta^\prime}\,\theta_{\pi\eta'}) \ , \\
c_{s_4}^{\pi\eta'} & = \sqrt{2}c_{s_4}^{\pi\eta}\ ,\quad c_{s_4}^{\eta\eta} = \dfrac{1}{3}(5-8R_{K\pi})\sin\phi_{\eta\eta^\prime}\cos\phi_{\eta\eta^\prime}\ , \\ c_{s_4}^{\eta\eta'} & = \frac{2\sqrt{2}}{3}(4R_{K\pi}-1)\sin\phi_{\eta\eta^\prime}\cos\phi_{\eta\eta^\prime}\ , \\
c_{s_4}^{\eta'\eta'} &= \frac{4}{3}(1-R_{K\pi})\sin\phi_{\eta\eta^\prime}\cos\phi_{\eta\eta^\prime}\  , \\
c_{s_3}^{\pi} &= -4(\sin\phi_{\eta\eta^\prime}\theta_{\pi\eta}+\cos\phi_{\eta\eta^\prime}\theta_{\pi\eta'})\ , \quad c_{s_3}^{\eta} = 4\sqrt{3}\sin\phi_{\eta\eta^\prime}\cos\phi_{\eta\eta^\prime}\ , \\
c_{s_2} &= 4\left(1-\frac{1}{2R_{K\pi}-1}\right)\sin\phi_{\eta\eta^\prime}\cos\phi_{\eta\eta^\prime}\  .
\end{align}

For the $\eta a\to\pi^0a$
\begin{align}
c_{s_4}^{\pi\pi} &= \frac{4}{\sqrt3}(1-R_{K\pi})\epsilon\cos\phi_{\eta\eta^\prime}+\sin\phi_{\eta\eta^\prime}(\theta_{\pi\eta'}\cos\phi_{\eta\eta^\prime}-\theta_{\pi\eta}\sin\phi_{\eta\eta^\prime})\ , \\
c_{s_4}^{\pi\eta} &= \frac{2}{\sqrt3}\cos\phi_{\eta\eta^\prime}\ , \quad c_{s_4}^{\pi\eta'} = \sqrt{2}c_{s_4}^{\pi\eta}\ , \\
c_{s_4}^{\eta\eta} &= \frac{4}{3\sqrt3}(1-R_{K\pi})\epsilon\cos\phi_{\eta\eta^\prime}\nonumber\\&\hphantom{=}+\frac{1}{3}(5-8R_{K\pi})\sin\phi_{\eta\eta^\prime}(\theta_{\pi\eta'}\cos\phi_{\eta\eta^\prime}-\theta_{\pi\eta}\sin\phi_{\eta\eta^\prime})\ , \\
c_{s_4}^{\eta\eta'} &= \frac{8\sqrt{6}}{9}(1-R_{K\pi})\epsilon\cos\phi_{\eta\eta^\prime}\nonumber\\&\hphantom{=}-\frac{2\sqrt{2}}{3}(1-4R_{K\pi})\sin\phi_{\eta\eta^\prime}(\theta_{\pi\eta'}\cos\phi_{\eta\eta^\prime}-\theta_{\pi\eta}\sin\phi_{\eta\eta^\prime})\ , \\
c_{s_4}^{\eta'\eta'} &= \frac{8}{3\sqrt3}(1-R_{K\pi})\epsilon\cos\phi_{\eta\eta^\prime}\nonumber\\&\hphantom{=}+\frac{4}{3}(1-R_{K\pi})\sin\phi_{\eta\eta^\prime}(\theta_{\pi\eta'}\cos\phi_{\eta\eta^\prime}-\theta_{\pi\eta}\sin\phi_{\eta\eta^\prime})\ , \\
c_{s_3}^{\pi} &= 4\cos\phi_{\eta\eta^\prime} , \quad c_{s_3}^{\eta} = 4\sqrt{3}\sin\phi_{\eta\eta^\prime}(\theta_{\pi\eta'}\cos\phi_{\eta\eta^\prime}-\theta_{\pi\eta}\sin\phi_{\eta\eta^\prime})\ , \\
c_{s_2} &= -\frac{16}{\sqrt3}(1-R_{K\pi})\epsilon\cos\phi_{\eta\eta^\prime}\nonumber\\&\hphantom{=}-\frac{8(1-R_{K\pi})}{2R_{K\pi}-1}\sin\phi_{\eta\eta^\prime}(\theta_{\pi\eta'}\cos\phi_{\eta\eta^\prime}-\theta_{\pi\eta}\sin\phi_{\eta\eta^\prime})\ ,
\end{align}
with $\eta^\prime a\to\pi^0a$ being obtained from performing $\phi_{\eta\eta^\prime}\mapsto\phi_{\eta\eta^\prime}-\pi/2$.

\subsection{Coefficients for 3 and 4 ALP processes}
\label{appendix:3ALP}

For $\pi^0\to aaa$:
\begin{align}
c_{s_4}^{\pi\pi\pi} &= 1\ , \quad c_{s_4}^{\pi\eta\eta} = 1\ , \quad c_{s_4}^{\pi\eta\eta'} = 2\sqrt{2}\ , \quad c_{s_4}^{\pi\eta'\eta'} = 2\ , \\
c_{s_4}^{\pi\pi\eta} &= 4(1-R_{K\pi})\epsilon+\sqrt{3}n_\pi\ , \quad c_{s_4}^{\pi\pi\eta'} = \sqrt{2}c_{s_4}^{\pi\pi\eta}\ , \\
c_{s_4}^{\eta\eta\eta} &= \frac{4}{9}(1-R_{K\pi})\epsilon+\frac{1}{3\sqrt3}n_\pi-\frac{4\sqrt{6}}{9}(2R_{K\pi}-1)s_\pi\ , \\
c_{s_4}^{\eta\eta\eta'} &= \frac{4\sqrt{2}}{3}(1-R_{K\pi})\epsilon+\frac{\sqrt{6}}{3}n_\pi+\frac{4}{\sqrt3}(2R_{K\pi}-1)s_\pi\ , \\
c_{s_4}^{\eta\eta'\eta'} &= \frac{8}{3}(1-R_{K\pi})\epsilon+\frac{2}{\sqrt3}n_\pi-\frac{2\sqrt{6}}{3}(2R_{K\pi}-1)s_\pi\ , \\
c_{s_4}^{\eta'\eta'\eta'} &= \frac{8\sqrt{2}}{9}(1-R_{K\pi})\epsilon+\frac{2\sqrt{6}}{9}n_\pi+\frac{2}{3\sqrt3}(2R_{K\pi}-1)s_\pi\ , \\
c_{s_3}^{\pi\pi} &= 6n_\pi\ , \quad c_{s_3}^{\pi\eta} = 4\sqrt{3}\ , \quad c_{s_3}^{\pi\eta'} = \sqrt{2}c_{s_3}^{\pi\eta}\ , \\
c_{s_3}^{\eta\eta} &= 2n_\pi+4\sqrt{2}s_\pi\ , \quad c_{s_3}^{\eta\eta'} = 4\sqrt{2}n_\pi-8s_\pi\ , \quad c_{s_3}^{\eta'\eta'} = 4n_\pi+2\sqrt{2}s_\pi\ , \\
c_{s_2}^{\pi} &= 12\ , \\
c_{s_2}^{\eta} &= -16(1-R_{K\pi})\epsilon+4\sqrt{3}n_\pi-\frac{4\sqrt{6}}{2R_{K\pi}-1}s_\pi\ , \\
c_{s_2}^{\eta'} &= -16\sqrt{2}(1-R_{K\pi})\epsilon+4\sqrt{6}n_\pi+\frac{4\sqrt{3}}{2R_{K\pi}-1}s_\pi\ , \\
c_{s_1} &= -\frac{64\sqrt{3}}{3}(1-R_{K\pi})\epsilon+8n_\pi+\frac{4\sqrt{2}}{(2R_{K\pi}-1)^2}s_\pi\ .
\end{align}

For $\eta\to aaa$
\begin{align}
c_{s_4}^{\pi\pi\pi} &= \frac{4\sqrt{3}}{3}(1-R_{K\pi})\epsilon\cos\phi_{\eta\eta^\prime}-\theta_{\pi\eta}\ , \quad c_{s_4}^{\pi\eta\eta} = c_{s_4}^{\pi\pi\pi} \ , \quad c_{s_4}^{\pi\eta\eta'} = 2\sqrt{2}c_{s_4}^{\pi\pi\pi}\ , \\ c_{s_4}^{\pi\eta'\eta'} & = 2c_{s_4}^{\pi\pi\pi}\ ,\quad
c_{s_4}^{\pi\pi\eta} = \sqrt{3}\cos\phi_{\eta\eta^\prime}\ , \quad c_{s_4}^{\pi\pi\eta'} = \sqrt{2}\,c_{s_4}^{\pi\pi\eta}\ , \\
c_{s_4}^{\eta\eta\eta} &= \frac{\sqrt{3}}{9}\left[\cos\phi_{\eta\eta^\prime}+4\sqrt{2}(2R_{K\pi}-1)\sin\phi_{\eta\eta^\prime}\right]\ , \\
c_{s_4}^{\eta\eta\eta'} &= \frac{\sqrt{3}}{3}\left[\sqrt{2}\cos\phi_{\eta\eta^\prime}-4(2R_{K\pi}-1)\sin\phi_{\eta\eta^\prime}\right]\ , \\
c_{s_4}^{\eta\eta'\eta'} &= \frac{2\sqrt{3}}{3}\left[\cos\phi_{\eta\eta^\prime}+\sqrt{2}(2R_{K\pi}-1)\sin\phi_{\eta\eta^\prime}\right]\ , \\
c_{s_4}^{\eta'\eta'\eta'} &= \frac{2\sqrt{3}}{9}\left[\sqrt{2}\cos\phi_{\eta\eta^\prime}-(2R_{K\pi}-1)\sin\phi_{\eta\eta^\prime}\right]\ , \\
c_{s_3}^{\pi\pi} &= 6\cos\phi_{\eta\eta^\prime}\ , \quad c_{s_3}^{\pi\eta} = -4\sqrt{3}\theta_{\pi\eta}\ , \quad c_{s_3}^{\pi\eta'} = \sqrt{2}c_{s_3}^{\pi\eta}\ , \\
c_{s_3}^{\eta\eta} &= 2(\cos\phi_{\eta\eta^\prime}-2\sqrt{2}\sin\phi_{\eta\eta^\prime})\ , \quad c_{s_3}^{\eta\eta'} = 4(\sqrt{2}\cos\phi_{\eta\eta^\prime}+2\sin\phi_{\eta\eta^\prime})\ , \\ c_{s_3}^{\eta'\eta'} & = 2(2\cos\phi_{\eta\eta^\prime}-\sqrt{2}\sin\phi_{\eta\eta^\prime})\ , \quad
c_{s_2}^{\pi} = -16\sqrt{3}(1-R_{K\pi})\epsilon\cos\phi_{\eta\eta^\prime}-12\theta_{\pi\eta}\ , \\
c_{s_2}^{\eta} &= 4\sqrt{3}\left(\cos\phi_{\eta\eta^\prime}+\frac{\sqrt{2}}{2R_{K\pi}-1}\sin\phi_{\eta\eta^\prime}\right)\ , \\ c_{s_2}^{\eta'} & = 4\sqrt{3}\left(\sqrt{2}\cos\phi_{\eta\eta^\prime}-\frac{1}{2R_{K\pi}-1}\sin\phi_{\eta\eta^\prime}\right)\ , \\
c_{s_1} &= 8\cos\phi_{\eta\eta^\prime}-\frac{4\sqrt{2}}{(2R_{K\pi}-1)^2}\sin\phi_{\eta\eta^\prime}\ .
\end{align}
For $\eta^\prime\to aaa$, the substitution $\phi_{\eta\eta^\prime}\mapsto\phi_{\eta\eta^\prime}-\pi/2$ is all that is needed

For $aa\to aa$:
\begin{align}
c_{s_4}^{\pi\pi\pi\pi} &= 1\ , \quad c_{s_4}^{\pi\pi\eta\eta} = 2\ , \quad c_{s_4}^{\pi\pi\eta\eta'} = 4\sqrt{2}\ , \quad c_{s_4}^{\pi\pi\eta'\eta'} = 4\ , \\
c_{s_4}^{\pi\pi\pi\eta} &= \frac{16}{3}(1-R_{K\pi})\epsilon\ , \quad c_{s_4}^{\pi\pi\pi\eta'} = \sqrt{2}c_{s_4}^{\pi\pi\pi\eta}\ , \\
c_{s_4}^{\pi\eta\eta\eta} &= \frac{16}{9}(1-R_{K\pi})\epsilon\ , \quad c_{s_4}^{\pi\eta\eta\eta'} = \frac{16\sqrt{2}}{3}(1-R_{K\pi})\epsilon\ , \\
c_{s_4}^{\pi\eta\eta'\eta'} &= \frac{32}{3}(1-R_{K\pi})\epsilon\ , \quad c_{s_4}^{\pi\eta'\eta'\eta'} = \frac{32\sqrt{2}}{9}(1-R_{K\pi})\epsilon\ , \\
c_{s_4}^{\eta\eta\eta\eta} &= \frac{1}{9}(16R_{K\pi}-7)\ , \quad c_{s_4}^{\eta\eta\eta\eta'} = \frac{4\sqrt{2}}{9}(5-8R_{K\pi})\ , \quad c_{s_4}^{\eta\eta\eta'\eta'} = \frac{4}{3}(4R_{K\pi}-1)\ , \\
c_{s_4}^{\eta\eta'\eta'\eta'} &= \frac{16\sqrt{2}}{9}(1-R_{K\pi})\ , \quad c_{s_4}^{\eta'\eta'\eta'\eta'} = \frac{2}{9}(1+2R_{K\pi})\ , \\
c_{s_3}^{\pi\pi\eta} &= 8\sqrt{3}\ , \quad c_{s_3}^{\pi\pi\eta'} = \sqrt{2}c_{s_3}^{\pi\pi\eta}\ , \\
c_{s_3}^{\eta\eta\eta} &= -\frac{8\sqrt{3}}{3}\ , \quad c_{s_3}^{\eta\eta\eta'} = 8\sqrt{6}\ , \quad c_{s_3}^{\eta'\eta'\eta'} = \frac{8\sqrt{6}}{3}\ , \\
c_{s_2}^{\pi\pi} &= 24\ , \quad c_{s_2}^{\pi\eta} = -64(1-R_{K\pi})\epsilon\ , \quad c_{s_2}^{\pi\eta'} = \sqrt{2}c_{s_2}^{\pi\eta}\ , \\
c_{s_2}^{\eta\eta} &= 8+\frac{16}{2R_{K\pi}-1}\ , \\ c_{s_2}^{\eta\eta'} & = 16\sqrt{2}\left(1-\frac{1}{2R_{K\pi}-1}\right)\ , \quad c_{s_2}^{\eta'\eta'} = 16+\frac{8}{2R_{K\pi}-1}\ , \\
c_{s_1}^{\pi} &= -\frac{256\sqrt{3}}{3}(1-R_{K\pi})\epsilon\ , \\
c_{s_1}^{\eta} &= \frac{32\sqrt{3}}{3}\left(1-\frac{1}{(2R_{K\pi}-1)^2}\right)\ , \quad c_{s_1}^{\eta'} = \frac{16\sqrt{6}}{3}\left(2+\frac{1}{(2R_{K\pi}-1)^2}\right)\ , \\
c_{s_0} &= 16+\frac{8}{(2R_{K\pi}-1)^3}\ .
\end{align}



\bibliographystyle{JHEP}
\bibliography{Bibliography.bib}






\end{document}